\documentclass[aps,prb,reprint,superscriptaddress,nofootinbib]{revtex4-2}
\usepackage{amsmath,amssymb,amsfonts,mathtools,bm,graphicx,booktabs}
\usepackage[dvipsnames]{xcolor}
\usepackage{hyperref}
\hypersetup{breaklinks=true,colorlinks=true,linkcolor=blue,citecolor=blue,urlcolor=blue}
\newcommand{\eq}[1]{\begin{equation}#1\end{equation}}

\usepackage{amsthm}
\newtheorem{theorem}{Theorem}[section]
\newtheorem{lemma}[theorem]{Lemma}

\begin{document}

\title{Lieb-Schultz-Mattis-Oshikawa-Hastings anomalies in quasicrystalline quantum magnets}
\author{Yunchao Zhang} 
\affiliation{Department of Physics, Cornell University, Ithaca, New York 14853, USA}

\begin{abstract}
The presence of a projective symmetry charge in a unit cell obstructs the realization of a featureless ground state in crystalline systems due to the presence of a Lieb-Schultz-Mattis-Oshikawa-Hastings anomaly. What replaces the projective charge per unit cell in a quantum magnet without translation symmetry? We develop a microscopic framework for studying such anomalies in general quasicrystalline systems. The distribution of on-site projective representations of a global symmetry $G$ defines a pattern-equivariant cohomological obstruction $[q]\in\check H^d(\Omega;H^2(G,U(1)))$, where $\Omega$ is the continuous hull of a quasicrystal. In one dimension, for any given quasicrystalline system, $[q]=0$ is necessary and sufficient for symmetric gappability and the existence of a Hamiltonian with a featureless ground state. For $[q]\ne 0$, we show that the ground state must have gapless excitations or degenerate gapped vacua. In higher dimensions, $[q]=0$ is sufficient for a featureless ground state. Within a certain family of generalized valence bond states, a nonzero $[q]$ forces ground-state degeneracy on some member of the hull. Even when an individual quasicrystalline system has a featureless ground state of this type, that realization
is inherently unstable.
\end{abstract}

\maketitle
\section{Introduction}
The microscopic degrees of freedom of a quantum system provide strong constraints on its low-energy physics independently of its detailed microscopic interactions.
This is the central content of the celebrated Lieb-Schultz-Mattis-Oshikawa-Hastings (LSMOH) anomaly constraints \cite{lieb_ann_1961,oshikawa_prl_2000,hastings_prb_2004}, which in their familiar formulation for magnets,
state that a half-integer spin per primitive unit cell is incompatible with a \textit{featureless} ground state, i.e., one that is unique, symmetric, and gapped.
For more general internal symmetries, a nonzero projective symmetry charge within a unit cell leads to an identical obstruction.
These constraints are powerful as they are fundamentally nonperturbative and rely only on information intrinsic to the physical system, such as its symmetry and Hilbert space structure.

Recent years have seen increased study in the theory of anomalies, including in the context of 't Hooft anomalies \cite{thooft_nato_1980} in continuum quantum field theories \cite{witten_rmp_2016,cho_prb_2017,gaiotto_jhep_2017,wang_prx_2017,zou_prx_2021,cheng_scipost_2023,zhang_scipost_2026,zou_arxiv_2026} and lattice anomalies \cite{zaletel_prl_2015,watanabe_pnas_2015,po_prl_2017,else_prb_2020,ye_scipost_2022,seifnashri_scipost_2024,tu_prx_2026,shirley_prl_2026}, both of which strongly constrain the infrared physics.
In addition to providing constraints on possible ground states, the study of anomalies has led to valuable insight on the relationship between symmetry breaking, symmetry fractionalization in topologically ordered phases, and gaplessness in strongly interacting systems \cite{pollmann_prb_2010,chen_prb_2011,schuch_prb_2011,vishwanath_prx_2013,wang_prb_2014,po_prl_2017,cheng_prx_2016,jian_prb_2018,thorngren_prx_2018,metlitski_prb_2018,barkeshli_prb_2019,cordova_arxiv_2020,zou_prx_2021,else_prxfl_2021,ye_scipost_2022,ye_scipost_2023,zhang_scipost_2025}.
These viewpoints rely crucially on the presence of translation symmetry, whether as a prerequisite for defining a field theory or as a lattice symmetry that interacts in nontrivial ways with internal global symmetries.

However, there is a notable class of materials that do not possess translation symmetry: quasicrystals \cite{debruijn_imp_1981,shechtman_prl_1984,levine_prl_1984,levine_prb_1986,goldman_rmp_1993,jagannathan_rmp_2021}, first observed experimentally in Al-Mn alloys \cite{shechtman_prl_1984}.
Quasicrystalline systems lack unit cells, as their atomic structures are aperiodic, but they are not amorphous, as every possible quasicrystalline neighborhood recurs infinitely often with bounded separation.
This property of \textit{repetitivity}  \cite{lagarias_book_2003,baake_book_2013} represents the intermediate regime between exact translation symmetry and arbitrary spatial disorder.
Quasicrystalline systems have been studied both experimentally and theoretically in the context of localization \cite{kohmoto_prl_1983,kohmoto_prb_1987,roati_nat_2008,schreiber_sci_2015}, frustrated magnetism \cite{luck_jsp_1993,jagannathan_prb_2005,jagannathan_prb_2007,kim_prb_2024}, superconductivity \cite{sakai_prb_2017,kamiya_nat_2018,tokumoto_nat_2024}, and quantum criticality \cite{vidal_prl_1999,deguchi_nat_2012,crowley_prl_2018,khansili_prr_2025}.
Recent experiments have also highlighted the emergence of quasicrystals in graphene \cite{ahn_sci_2018,deng_acs_2020,pezzini_acs_2020}, particularly in the incommensurate moir\'e setting \cite{uri_nat_2023} where quasiperiodicity can be tunable through the number of layers and twist angle.
Furthermore, by understanding quasicrystals as projections of higher-dimensional periodic systems \cite{duneau_prl_1985,lagarias_cmp_1996}, progress has been made on understanding the nature of topological phases \cite{kraus_prl_2012,huang_prl_2018,varjas_prl_2019} in these systems.
These developments place repetitive aperiodic systems within the broader program of understanding how spatial structure influences quantum matter and also motivates treating repetitive aperiodicity as its own physical setting, rather than as a modification of a periodic lattice or as a proxy for random disorder.

In this work, we seek to clarify nonperturbative anomaly constraints on quasicrystalline systems using only their \textit{intrinsic} structure. The natural question is therefore not merely how to adapt the existing crystalline framework, but which ingredients of the LSMOH mechanism survive for quasicrystals. \emph{In other words, can the repetitivity of local atomic neighborhoods impose a sharp constraint on quantum ground states even when there is an absence of lattice symmetries?}

Such an extension requires specifying what spatial structure a Hamiltonian is required to respect. 
We require that local neighborhoods can determine the interactions throughout the structure, in that whenever sufficiently large atomic neighborhoods agree after translation, their interactions must agree as well. This property is termed \textit{pattern equivariance} \cite{kellendonk_jpa_2003,kellendonk_etds_2008}.

Topological constraints on quasicrystals have already been developed from a complementary perspective. Else \textit{et al.}\ constructed a framework for quasicrystalline many-body topology using phonon and phason parameters \cite{socolar_prb_1986,baake_jpa_1997}, including an LSMOH constraint on the mean density of a conserved $U(1)$ charge \cite{else_prx_2021}.
In our work, we instead ask about the projective symmetry representations carried by the individual microscopic sites \cite{else_prb_2014,else_prb_2020,ogata_tams_2021,ogata_comm_2021} for a general internal symmetry $G$. 
This formulation does not require a conserved $U(1)$ charge and includes, for example, moments with a projective time-reversal action.
It also retains the local arrangement of the microscopic Hilbert space rather than only its spatial average.
As we demonstrate, this can lead to two magnets with the same internal symmetry and density that differ in their obstructions to realizing a featureless ground state.

Pattern-equivariant cohomology provides a language for resolving this distinction \cite{sadun_ergodic_2007,walton_agt_2017}. 
For a particular quasicrystalline system, by considering a continuous hull $\Omega$ of translations of its atomic structure and local limits, we show that an obstruction to a featureless state can be formulated for a quasicrystal with global symmetry $G$ as
\begin{equation}
 [q]\in\check H^d(\Omega;A),
 \qquad A=H^2(G,U(1)),
 \label{eq:intro_obstruction}
\end{equation}
valued in the pattern-equivariant cohomology \cite{kellendonk_jpa_2003,sadun_ergodic_2007,walton_agt_2017,kelly_imrn_2020} of its repetitive tiling.
The hull $\Omega$ parametrizes a family of quasicrystals under local limits, but any physical quasicrystal only realizes a single element of $\Omega$.
This obstruction is intrinsic, defined independently of a Hamiltonian or any particular quantum state.
In the periodic limit, this class is exactly the total projective symmetry charge enclosed by unit cell.

Before proceeding, we give a brief outline of the rest of the paper and our main results. 
\begin{itemize}
    \item In Section~\ref{sec:setup}, we set up the definitions and mathematical framework relevant to our analysis.
    \item In Section~\ref{sec:lsmoh_1d}, we formulate a complete anomaly criterion in one dimension through Theorem~\ref{thm:LSMOH_1d}, which states that $[q]=0$ is a necessary and sufficient condition for the existence of featureless ground state.
 \item
 In Section~ \ref{sec:lsmoh_1d_conseq}, we show that a unique ground state in one dimension with
 $[q]\ne0$ admits gapless excitations. We also derive bounds on the energy and low-energy
 spectral weight of these excitations.
 When symmetric gapped vacua exist, we provide a lower bound on their degeneracy.
 The anomaly
 obstruction therefore constrains both gapless excitations and ground state degeneracy, as in periodic systems.
 \item In Section~\ref{sec:micro_beyond}, we compute these obstruction classes $[q]$ for a generalization class of quasicrystalline chains and compare our classification with those imposed by average filling constraints \cite{else_prx_2021}.
 \item In Sections~\ref{sec:lsmoh_higher_d_suff} and \ref{sec:lsmoh_higher_d_obs}, we describe the higher-dimensional generalizations of our framework. 
 We find that $[q]=0$ 
 is
sufficient for symmetric gappability on an individual
quasicrystal (Theorem~\ref{thm:LSMOH_d_sufficiency}) and is necessary and sufficient for hull-wide
symmetric gappability within a class of \textit{generalized
valence bond} states (Theorem~\ref{thm:lsmoh_hull_gappability}).
 \item For the restricted class of generalized valence bond states (defined in Eq.~\eqref{eq:gvb}), we show that $[q]=0$ is a necessary and sufficient criterion for a \textit{stable} featureless ground state (Theorem~\ref{thm:lsmoh_cluster_stability}).
 \item We conclude in Section~\ref{sec:conclusion}.
\end{itemize}
 Throughout most of the main text, we consider global symmetry group $G=SO(3)$ with a physical Hilbert space containing only spin-zero and $\frac{1}{2}$, but our results hold for any finite internal symmetry group or compact connected semisimple groups, including with antiunitary elements such as time reversal.

\section{Microscopic formulation of repetitive crystals}
\label{sec:setup}
We assume a microscopic ``repetitive'' crystal consists of an atomic structure, a finite-dimensional Hilbert space at each site, and an internal symmetry group $G$ acting on those spaces.
We allow general local interactions, and 
for the specific case of a quasicrystal, we impose that the interactions assign the same couplings to identical translated atomic neighborhoods.
This definition is more general than some formulations of quasicrystals, as we do not assume any particular cut-and-project construction or conditions on diffraction.

Recall that the familiar LSMOH anomaly rules out a featureless (meaning unique, symmetric, and gapped) ground state when each unit cell carries a nontrivial projective representation of the internal symmetry group.
Our first task is to define a quantity that replaces the total projective spin in a primitive unit cell. 
To do so, we will ask whether the projective representations carried by the atomic sites can be balanced by assigning charges to bonds according to a finite-neighborhood rule. 
The obstruction to doing so will be denoted by \([q]\).
Its implications for quantum ground states will be established in the subsequent sections.
\subsection{Atomic structures and repeated atomic neighborhoods}
Let \(\mathcal T\) denote a fixed decorated tiling of \(\mathbb R^d\), and let \(\Lambda_{\mathcal T}\) be its set of sites. 
The decoration \(\mathcal T\) includes all microscopic information of the quasicrystal, such as the atomic species hosted at each site and the on-site symmetry representation. 
To be fully general, a structural site may carry a one-dimensional spin-zero space; such a site remains part of the quasicrystalline structure even though it has no nontrivial spin degree of freedom.
An atomic neighborhood is
a radius-$R$ patch with a chosen origin, while a patch type is an equivalence
class of such neighborhoods under translations. 

We assume that $\mathcal{T}$ has \textit{finite local complexity}, in that any spatial neighborhood of any site can only realize one of finitely many distinct local patch types.
Furthermore, we assume \textit{repetitivity} \cite{baake_book_2013}, which states these patch types occur with bounded separation. 
The more precise form of these properties is outlined in Appendix~\ref{app:setup}.
We remark that repetitivity is a standard assumption for quasicrystalline models, while it is not true for a general aperiodic system.
It holds for the standard Fibonacci, Thue-Morse, Penrose, and Ammann–Beenker structures, and for the usual nonsingular cut-and-project constructions of quasicrystals.\footnote{Moreover, these examples often satisfy the stronger condition of \textit{linear} repetitivity; our framework needs only bounded repetition distances for each fixed patch, without a bound on how rapidly that distance grows with patch size.
}

As the formalism in this section applies to periodic crystal lattices as well, we use the general term repetitive crystal, only specializing to quasicrystals in Section~\ref{sec:lsmoh_1d}, when aperiodicity is specifically required.
\subsection{Internal symmetry and projective site charges}

At each site \(x\), let \(V_x\) be the physical Hilbert space. 
We assume the dimensions 
\eq{
\dim V_x
}
are uniformly bounded and each site comes with a fixed symmetry action, so that identical site neighborhoods identify not only the dimensions of the local spaces but also their symmetry representations.

We consider finite internal symmetry groups, possibly containing antiunitary elements, and compact connected semisimple groups. The symmetry group \(G\) is taken to be faithful on the local observable algebras. For example, for magnets, the central element of \(SU(2)\) acts as a scalar on a fixed spin multiplet, so the corresponding physical spin-rotation symmetry can be described by projective representations of \(SO(3)\).
The projective representations of $G$ can be labeled by the group cohomology \cite{brown_book_1982,chen_prb_2013}
\eq{
A=H^2(G,U(1)_{\epsilon}),
}
which is always abelian. In the above $\epsilon=\pm1$ labels whether $G$ is unitary or antiunitary, respectively. For ease of notation, we will drop this index.
From the group cohomology, we define the projective site charge residing at site $x$
\eq{q_x\in A}
as the projective class carried by the Hilbert space $V_x$.
We allow \(V_x\) to carry  several irreducible components, provided they all carry the same projective class.

For spin rotations $G=SO(3)$, $A=\mathbb Z_2$ and $q_x=2S_x\pmod 2,$ while for groups such as $G=PSU(N)=SU(N)/\mathbb Z_N$, $A=\mathbb Z_N$ and $q_x$ label the $N$-ality of the spin at $x$.

The addition law for charges follows directly from tensor products. The projective site charge for a finite set of sites \(D\) is
\eq{
q_D=\sum_{x\in D}q_x.}
We note a collection of sites projectively neutral when \(q_D=0\).\footnote{
While neutrality removes the projective obstruction to forming a symmetric state, it does not by itself guarantee that a particular finite collection contains a singlet under $G$. 
A single spin-one multiplet, for example, has \(q_D=0\) but contains no spin-zero vector; our later existence proof uses the actual physical representations, not only their classes.}

\subsection{Local interactions and ground states}
\begin{figure*}[!tbp]
\centering
\includegraphics[width=0.9\textwidth]{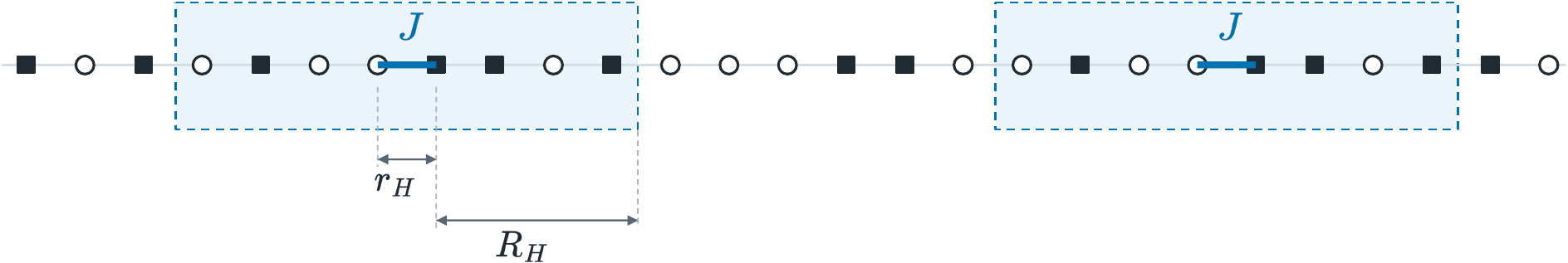}
\caption{Illustration of $r_H$ and $R_H$ for a repetitive quasicrystalline chain Hamiltonian. While $r_H$ is the more familiar interaction range, $R_H$ is the neighborhood range that determines the local couplings, $J$.}
\label{fig:pattern_eq}
\end{figure*}
We write the Hamiltonian formally as
\eq{
H_{\mathcal T}
=
\sum_{Z\subset\Lambda_{\mathcal T}}h_Z(\mathcal T),
\label{eq:ham_conditions}
}
where a local interaction assigns a Hermitian operator \(h_Z(\mathcal T)\) to each finite set of sites \(Z\subset\Lambda_{\mathcal T}\). 
In addition to $Z$ being finite, we also assume there is a finite physical interaction range \(r_H\),
\begin{equation}
h_Z(\mathcal T)=0
\qquad
\text{when }
\operatorname{diam}Z>r_H,
\end{equation}
and a uniform local bound
\eq{
\label{eq:norm_interaction}
\sup_{\mathcal T\in\Omega}
\sup_{x\in\Lambda_{\mathcal T}}
\sum_{Z\;:\;x\in Z}\|h_Z(\mathcal T)\|
<\infty,}
with every term invariant under $G$.

Generalizing the notion of translation symmetry, we impose the interactions must also be \textit{pattern-equivariant} \cite{kellendonk_jpa_2003,kellendonk_etds_2008}, meaning identical couplings get assigned to identical atomic neighborhoods.
More precisely, we impose that there is a finite recognition radius \(R_H\) independent of position such that the operator assigned to \(Z\) is determined by the atomic pattern within distance \(R_H\) of \(Z\). 
If two such neighborhoods agree after translation, the corresponding interaction operators must also agree.
In other words, the ``rules'' deciding $h_Z$ are only dependent on an $R_H$ neighborhood of $Z$.

There are therefore two distinct notions of locality:
\[
\begin{aligned}
r_H&:\ \text{how far apart the spins in one interaction can be},\\
R_H&:\ \text{the distance needed to resolve that interaction}.
\end{aligned}
\]
This is illustrated in Figure~\ref{fig:pattern_eq}.
The nearest-neighbor exchange can have a large $R_H$, since though he coupled spins remain close, deciding the exchange strength may require inspecting a much larger atomic neighborhood within the repetitive crystal.

For an infinite system, the sum defining \(H_{\mathcal{T}}\) need not be a bounded operator \cite{tasaki_book_2022}. Its commutator with a finite-support observable \(O\), however, is well defined:
\eq{
[H_{\mathcal{T}},O]
=
\sum_{Z:\,Z\cap\operatorname{supp}O\ne\varnothing}
[h_Z,O].
}
We define the state \(\omega\) to be a ground state when
\eq{
\omega\!\left(O^\dagger[H_{\mathcal{T}},O]\right)\ge 0
\label{eq:ground_state_definition}
}
for every finite-support operator \(O\).
When expanding \(O=1+\epsilon A\), this means ground states satisfy the stationarity condition
\eq{
\omega([H_{\mathcal{T}},A])=0,
\label{eq:ground_state_stationarity}
}
for any finite support $A$.
In a finite system with ground state \(|\Psi\rangle\) and energy \(E_0\), this is simply
\eq{
\langle\Psi|O^\dagger[H_{\mathcal{T}},O]|\Psi\rangle
=
\langle O\Psi|(H_{\mathcal{T}}-E_0)|O\Psi\rangle
\ge 0.
}
The condition that \(\omega\) has a positive local excitation gap \(\Delta\) is then
\eq{
\omega\!\left(O^\dagger[H_{\mathcal{T}},O]\right)
\ge
\Delta
\left[
\omega(O^\dagger O)-|\omega(O)|^2
\right]
\label{eq:gap_inequal}
}
for every finite-support \(O\).
The expression in brackets is the squared norm of the component of \(O|\Psi\rangle\) orthogonal to the vacuum, so the physical intuition is that every local excitation orthogonal to that vacuum costs at least \(\Delta\) per unit norm.

\subsection{Bond charges and screening}
\label{sec:cellular_subdivision}
With this formalism set up, the goal of constructing a featureless state
can be formulated as binding up projective symmetry charges in a pattern-equivariant, $G$-symmetric way, just like in the ordinary LSMOH framework for crystals.

\begin{figure*}[!htbp]
\centering
\includegraphics[width=\textwidth]{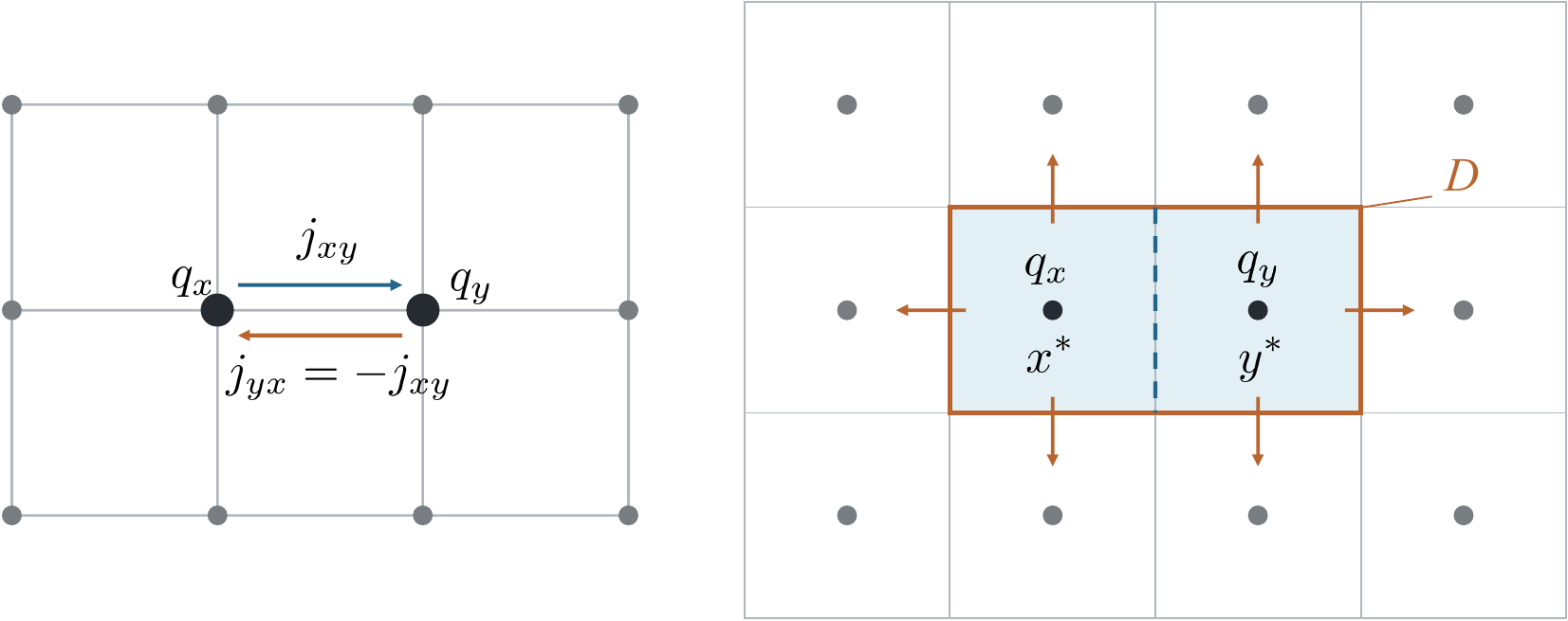}
\caption{Geometric picture of how site and bond charges (left panel) lead to corresponding cochains on dual cells (right figure) centered at the original sites.}
\label{fig:cochain}
\end{figure*}

To set up the microscopic charge-balancing problem,
choose a pattern-equivariant cellular subdivision of the tiling with bounded cells and bounded edge lengths. 
The sites $\{x\}$ are vertices of this subdivision. 
For each oriented edge \(xy\), we assign a bond charge
\eq{
j_{xy}\in A,
\qquad
j_{yx}=-j_{xy},}
as in Figure~\ref{fig:cochain}.
The assignment must be determined by a common finite neighborhood of the edge. Thus \(j\), like an allowed interaction, must be pattern-equivariant, and we see later that a consistent choice of $j$ gives us the desired featureless state.

The physical picture of the bond charge $j$ is to keep track of the cancellation of projective representations across a bond. Suppose a representation \(W\) of class \(a\) is assigned to one end of a bond and its dual \(W^*\), of class \(-a\), to the other. The pair has total class zero and admits the invariant identity tensor. In this bookkeeping, \(j_{xy}\) is the class assigned to the end at \(x\), while \(-j_{xy}\) is assigned to the end at \(y\).

At a site \(x\), tensoring all its bond charge representations gives total charge
\eq{
\sum_{y\sim x}j_{xy}.}
To match the projective class of the physical site, we require the screening equation
\eq{
q_x=\sum_{y\sim x}j_{xy}.
\label{eq:screening}
}
A charge assignment is \textit{locally screenable} when there exists a pattern-equivariant solution to Eq.~\eqref{eq:screening}.\footnote{While this construction is reminiscent of the auxiliary bond representations in the AKLT construction \cite{affleck_prl_1987}, the bond charges \(j_{xy}\) are merely bookkeeping variables and do not enforce any specific quantum ground state.}

For spin-zero and spin-\(\tfrac12\) sites, \(A=\mathbb Z_2\) and $j_{xy}$ can be satisfied by a chosen singlet covering, where each spin-\(\tfrac12\) has a single net bond charge and each spin-zero site has none.
The screening equation, Eq.~\eqref{eq:screening}, has an immediate boundary consequence.
Let \(D\) be a finite set of vertices. Summing the site equations gives
\eq{
\sum_{x\in D}q_x
=
\sum_{x\in D}\sum_{y\sim x}j_{xy}.}
If we separate edges lying entirely inside \(D\) from those crossing its boundary,
\begin{align}
    \sum_{x\in D}q_x
&=
\sum_{\{x,y\}\subset D}
\bigl(j_{xy}+j_{yx}\bigr)
+
\sum_{\substack{x\in D,\ y\notin D\\y\sim x}}
j_{xy}\nonumber\\
&=
\sum_{\substack{x\in D,\ y\notin D\\y\sim x}}
j_{xy},
\end{align}
then every internal edge cancels because \(j_{yx}=-j_{xy}\), and the total projective charge inside a region is determined entirely by the charges crossing its boundary. For \(SO(3)\), the number of half-integer spins in the region equals the boundary flux, modulo two.

The screening condition admits a natural cohomological formulation, which quantifies the obstruction to finding a suitable $j$ in a way that is independent of a particular drawing of the bonds.
To do this, let us associate each site (vertex) \(x\) with its \(d\)-dimensional dual cell \(x^*\) \cite{walton_agt_2017}. Neighboring dual cells meet along a \((d-1)\)-dimensional face, and we assign to \(x^*\) the charge
\eq{
q(x^*)=q_x}
We assign to the common face between \(x^*\) and \(y^*\) the bond charge \(j_{xy}\), using the orientation induced as an outward face of \(x^*\). Viewed from \(y^*\), the face has the opposite orientation, so its assigned charge is \(j_{yx}=-j_{xy}\).
This is illustrated in Figure~\ref{fig:cochain}.
This assignment of \(A\)-valued labels to oriented \(k\)-dimensional cells defines a \(k\)-cochain. 
Let \(C^k_{\mathrm{loc}}\) denote the assignments whose labels are pattern-equivariant, implying they can be locally determined from a common finite atomic neighborhood \cite{sadun_ergodic_2007,walton_agt_2017}.\footnote{Note this does not mean local in the sense of finite support, as we can have a cochain that assigns nonzero charge to infinitely many cells.}

The cellular coboundary operator \(\delta\) adds the labels on the oriented boundary of a cell. 
If $q\in C^d_{\mathrm{loc}}$ and $j\in C^{d-1}_{\mathrm{loc}}$ is the face assignment corresponding to oriented dual face, then Eq.~\eqref{eq:screening} can be rewritten as
\eq{q=\delta j}
There are no cells of dimension \(d+1\), so every degree-\(d\) cochain is closed. 
The only possible trivialization of $q$ is if $q$ is the coboundary of a degree-\((d-1)\) cochain.
Thus the obstruction to being locally screenable belongs to  \cite{sadun_book_2008}
\eq{
H^d_{\mathrm{loc}}
=
\frac{
C^d_{\mathrm{loc}}
}{
\delta C^{d-1}_{\mathrm{loc}}
}.}
The quotient declares two charge assignments equivalent if their difference is screenable and pattern-equivariant.
For the locally specified finite-local-complexity cellulations considered here, 
the pattern-equivariant cohomology is isomorphic to the \v{C}ech cohomology of the continuous hull of the repetitive tiling $\mathcal{T}$ \cite{sadun_ergodic_2007,walton_agt_2017},
\eq{
H^d_{\mathrm{loc}}
\cong
\check H^d(\Omega;A),\quad A=H^2(G,U(1))
}
We therefore have the structural obstruction
\begin{equation}
[q]\in\check H^d(\Omega;A),    
\end{equation}
where
$[q]=0$ if and only if 
there exists a pattern-equivariant bond charge $j$ with
$q_x=\sum_y j_{xy}$.

The hull $\Omega$ (defined in Appendix~\ref{app:hull}) is composed of the entire family of locally indistinguishable patterns generated by shifting the repetitive crystal across space and taking their limits.
Note that any given physical system only realizes a single element of $\Omega$.
The cohomology also builds in the equivalence relation represented by structural obstruction \([q]\). If two site-charge assignments differ by the divergence of a pattern-equivariant assignment of $j$, they define the same class. The distinction between them can be accounted for by pattern-equivariant transfers of projective charge.

\subsection{Cohomological obstruction in one dimension}
In one dimension, we can work out this construction in detail.
Represent the physical system chain by a two-sided sequence
\eq{
\xi=(\ldots,\xi_{-1}\mid \xi_0,\xi_1,\ldots),}
where the $\xi_i$ contain the structural and representation data needed to describe the chain.
The vertical bar marks a reference cut immediately before site \(0\).

Let \(T\) move the cut one site to the right:
\eq{
(T\xi)_n=\xi_{n+1}.
}
To calculate $\check H^1(\Omega;A)$, we introduce the symbolic hull \begin{equation}
X
=
\overline{
\{T^n\xi^{(0)}:n\in\mathbb Z\}
}.
\label{eq:symbolic_hull}
\end{equation}
$X$ is related to the continuous hull $\Omega$ and like $\Omega$, it is a way for formalizing repetitivity into an exact mathematical structure. For a concrete example in the case of the Fibonacci chain \cite{jagannathan_rmp_2021}, see Figure~\ref{fig:hull_recentering} and Appendix~\ref{app:hull}.
\begin{figure}[tbp]
    \centering    \resizebox{0.3\textwidth}{!}{
    $
    \begin{array}{r@{\quad}r@{\,}c@{\,}l@{\quad}l}
    \xi
    & \mathrm{LSLSLL}
    & | &
    \mathrm{SLSLLS}
    &
    \\[3pt]
    T^5\xi
    & \mathrm{LSLS}\underline{\mathrm{LL}}
    & | &
    \underline{\mathrm{SL}}\mathrm{LSLS}
    & 
    \\[3pt]
    T^8\xi
    & \mathrm{SL}\underline{\mathrm{LSLL}}
    & | &
    \underline{\mathrm{SLSL}}\mathrm{LS}
    & 
    \end{array}
    $}
    \caption{
    Three configurations in the symbolic Fibonacci hull,
    obtained by translating the reference origin along the same
    chain. 
    The underlined symbols indicate the neighborhoods
    that agree with the reference configuration $\xi$.
    In the local topology of $X$, nearness between configurations increases
    as their matching neighborhoods grow.
    }
    \label{fig:hull_recentering}
\end{figure}

Writing $q:X\longrightarrow A$
for the charge of the site immediately to the right of the marked cut, we see that on a particular chain, $q_n=q(T^n\xi)$.
Because \(A\) is assumed to be discrete and $X$ is compact, continuity of \(q\) implies that $q$ depends only on a finite-neighborhood.
More generally,
$C(X,A)$ is the collection of continuous functions
\eq{\{
f:X\to A\}}
for which there exists a finite $R$ such that $f(\eta)=f(\xi)$ whenever their radius-$R$ neighborhooods agree.

Now place a label \(b_n\in A\) at the cut immediately before site \(n\):
\eq{
\cdots\
\overset{b_n}{\big|}
\;(\xi_n,q_n)\;
\overset{b_{n+1}}{\big|}
\;(\xi_{n+1},q_{n+1})\;
\overset{b_{n+2}}{\big|}
\ \cdots .
}
Defining the cut charge $b$ as the nearest neighbor bond charge in one dimension,
\eq{
j_{n,n+1}=b_{n+1},
\qquad
j_{n,n-1}=-b_n,
}
the screening equation at site \(n\) becomes
\eq{
q_n
=
j_{n,n+1}+j_{n,n-1}
=
b_{n+1}-b_n.}
A pattern-equivariant cut assignment has the form $b_n=b(T^n\xi)$ for $b\in C(X,A)$,
so
\eq{q(\xi)=b(T\xi)-b(\xi)=\delta b.
}
The one-dimensional structural obstruction is consequently
\eq{
[q]\in
\frac{
C(X,A)
}{
\{b\circ T-b:\ b\in C(X,A)\}
}
\cong
\check H^1(\Omega;A).
\label{eq:1d_obstruct}
}
In higher dimensions, the symbolic hull construction yields\footnote{Generally, higher dimensional quasicrystals do not admit such an intuitive form for \([q]\) using the shift operator $T$ due to the lack of a natural \(\mathbb Z^d\) indexing of its physical sites.}
\eq{
[q]\in
\frac{
C^d_{\mathrm{loc}}(A)
}{
\{\delta C^{d-1}_{\mathrm{loc}}(A)\}
}
\cong
\check H^d(\Omega;A)
.
}
\begin{theorem}[Projectively neutral neighborhoods.]
\label{thm:1d_cut}
In one spatial dimension, $[q]=0$ if and only if beyond some finite inspection radius, matching neighborhoods always enclose zero total projective charge.
Equivalently, the site-charge assignment \(q\) admits a pattern-equivariant cut-charge assignment \(b\) satisfying \(q=b\circ T-b\).
\end{theorem}
\textit{Proof of  Theorem~\ref{thm:1d_cut}.} Suppose \([q]=0\). Then there exists a continuous function \(b:X\to A\) satisfying the screening equation, and by continuity and compactness of \(X\), there is a finite inspection radius \(R_b\) such that \(b_n\) is completely determined by the radius-\(R_b\) atomic neighborhood around cut \(n\).
If we consider any two cuts \(m<n\) whose atomic neighborhoods agree out to radius \(R_b\), $b_m=b_n$
and summing the screening equation over all sites between the two cuts gives
\begin{align}
\sum_{k=m}^{n-1}q_k
=\sum_{k=m}^{n-1}(b_{k+1}-b_k)
=0.
\end{align}
Thus, beyond the finite inspection radius \(R_b\), any two identical cut neighborhoods necessarily enclose zero total projective charge.
This proves the forward direction.

The converse also holds, meaning that
matching neighborhoods provide a complete characterization of the obstruction. Suppose there is a radius \(R_0\) such that any two cuts with identical radius-\(R_0\) neighborhoods enclose zero total charge.
Choose one occurring cut patch \(P\) of radius at least \(R_0\), and mark every occurrence of \(P\). Repetitivity gives an upper bound \(L_P\) on the separation of consecutive marks.

For each cut \(n\), let \(m(n)\le n\) be the most recent marked cut. Define
\begin{equation}
b_n
=
\sum_{k=m(n)}^{n-1}q_k,
\label{eq:partial_cumulative_q}
\end{equation}
with the empty sum equal to zero.
If \(n+1\) is not marked, the most recent mark does not change, and
\eq{b_{n+1}=b_n+q_n.}
If \(n+1\) is marked, the definition resets its label to zero. But the interval from the preceding mark to \(n+1\) has neutral charge, because its two endpoint patches are identical. Hence
\eq{
b_n+q_n
=
\sum_{k=m(n)}^{n}q_k
=
0
=
b_{n+1}.}
The same equation therefore holds in both cases:
\eq{
b_{n+1}-b_n=q_n\implies [q]=0.}
Finally, this assignment is pattern-equivariant. One need only look a bounded distance to the left to find the preceding occurrence of \(P\) (some distance $\le L_P$ away) and then read the charges in the bounded interval between it and the cut. \qed

Equivalently, if \([q]\ne0\), then for every inspection radius there are two matching cut neighborhoods whose intervening sites carry nonzero total charge. 
We can show that the class $[q]$ in Eq.~\eqref{eq:1d_obstruct} and Theorem~\ref{thm:1d_cut} reproduce exactly the familiar LSMOH anomaly index on a periodic spin chain.
For a periodic chain of period \(p\), there are exactly \(p\) distinct ways of viewing the chain from a cut, so the symbolic hull $X$ is finite
\eq{
X=\{\xi,T\xi,\ldots,T^{p-1}\xi\}.
}
A function \(b:X\to A\) is then simply a list of \(p\) numbers:
\eq{
b=(b_0,b_1,\ldots,b_{p-1})\implies C(X,A)\cong A^p.}
From the homomorphism
\begin{align}
\Sigma:A^p&\longrightarrow A,\\
(q_0,\ldots,q_{p-1})&\longmapsto
\sum_{r=0}^{p-1}q_r,
\end{align}
we see that from $\sum_{r=0}^{p-1}(\delta b)_r=0$,
so \(\operatorname{im}\delta=\ker\Sigma\), and as \(\Sigma\) is surjective, we have
\begin{align}
\check H^1(\Omega;A)
\cong\frac{A^p}{\ker\Sigma}
\cong A.
\end{align}
Under this isomorphism, the structural obstruction class is mapped to
\eq{
[q]\longleftrightarrow
\sum_{r=0}^{p-1}q_r.
\label{eq:q_qunit}
}
Thus, in a periodic chain, $[q]$ reduces to the familiar projective charge per primitive unit cell.

\begin{figure}[tbp]
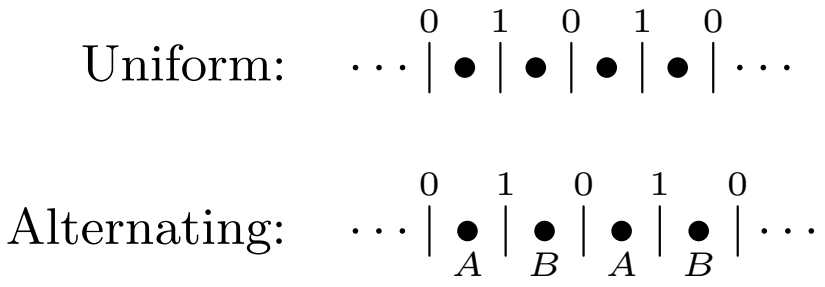

    \centering
    \resizebox{0.3\textwidth}{!}{$
    \begin{aligned}
    \text{Uniform:}\quad&
    \cdots
    \overset{0}{|}\bullet
    \overset{1}{|}\bullet
    \overset{0}{|}\bullet
    \overset{1}{|}\bullet
    \overset{0}{|}
    \cdots
    \\[8pt]
    \text{Alternating:}\quad&
    \cdots
    \overset{0}{|}
    \underset{A}{\bullet}
    \overset{1}{|}
    \underset{B}{\bullet}
    \overset{0}{|}
    \underset{A}{\bullet}
    \overset{1}{|}
    \underset{B}{\bullet}
    \overset{0}{|}
    \cdots
    \end{aligned}
    $}
    \caption{Schematic representation of the one-dimensional singlet dimer state along with the cut charges $b_n$, where only in the alternating chain is $b_n$ determinable from a local neighborhoood.
    This illustrates the familiar periodic example of pattern-equivariance.}
    \label{fig:uniform_alternating}
\end{figure}

This microscopic formulation gives a different physical perspective on the obstruction.
For an ordinary uniform spin-\(\tfrac12\) chain, the primitive period is one and \(q_n=1\in\mathbb Z_2\). 
To have a $G$-symmetric state, one can solve the screening equation on the chain by writing
\begin{equation}
b_n=n\pmod2,
\end{equation}
but this is not a pattern-equivariant assignment: every cut has the same environment, while the proposed labels alternate (see Figure~\ref{fig:uniform_alternating}).
In other words, even though the singlet covering pairs even and odd sites, locally at each cut, it is impossible to tell whether one is at an even or odd site.
In more familiar language, this state is not translation invariant.

If the physical structure instead distinguishes alternating \(A\) and \(B\) sites, then the alternating cut label is a pattern-equivariant assignment, and its total unit cell charge is
\begin{equation}
1+1=0\pmod2,
\end{equation}
so there is no obstruction to a featureless state.

\section{Complete quasicrystal LSMOH theorem in one dimension}
\label{sec:lsmoh_1d}
The construction above is entirely general:
the site charges \(q_n\), the screening equation, and the obstruction \([q]\) are defined without specifying a Hamiltonian or a quantum state. 
To establish symmetric gappability, we seek a physical quantity that can serve as a pattern-equivariant solution of the screening equation.
A natural candidate is the projective entanglement cut index of a symmetric gapped ground state. 

Consider a pure, symmetric, gapped state of the chain and divide the system at the cut immediately before site \(n\). The internal symmetry acts on the entanglement degrees of freedom associated with this cut, defining a projective representation class \cite{ogata_tams_2021,ogata_comm_2021}
\eq{
a_n\in A=H^2(G,U(1)),
}
which we will call the entanglement cut index. It
labels the projective representation of $G$ acting on the half space.
For a product state of spin-\(\tfrac12\) singlets, \(a_n\) is simply the parity of the number of singlets crossing the cut,
\eq{
\cdots
\underbrace{\bullet\!-\!\bullet}_{\text{singlet}}
\quad
\overset{a_n=0}{\Big|}
\quad
\underbrace{
\bullet\;
\overset{a_{n+1}=1}{\Big|}
\;\bullet
}_{\text{singlet}}
\quad
\overset{a_{n+2}=0}{\Big|}
\quad
\underbrace{\bullet\!-\!\bullet}_{\text{singlet}}
\cdots
}
The entanglement cut index satisfies $a_{n+1}-a_n=q_n$, \cite{ogata_comm_2021}
precisely the same form as the microscopic screening Eq.~\eqref{eq:screening}.
The central question is therefore whether uniqueness and a spectral gap force $a_n$ to be a pattern-equivariant assignment.
From the definitions, $[q]=0$ if and only if $a_n$ is pattern-equivariant.

However, what if there is a structural obstruction $[q]$?
Summing the entanglement cut index addition law between two cuts \(m<n\) gives
\eq{a_n-a_m=\sum_{k=m}^{n-1}q_k.}
If \([q]\ne0\), arbitrarily large identical atomic neighborhoods can enclose nonzero projective charge. The corresponding entanglement cut indices must therefore differ. On the other hand, uniqueness of the ground state suggests that increasingly accurate repetitions of a fixed atomic neighborhood should reproduce the same ground-state properties. 
The nontrivial step is to establish that a spectral gap allows the projective entanglement cut index to be compared under such repetitions. 
This will be the subject of this section, in which we establish that in one spatial dimension, vanishing of the structural obstruction is both necessary and sufficient for the existence of a unique symmetric gapped ground state.\footnote{
We note that when \([q]=0\), the microscopic screening assignment provides a convenient reference for describing the entanglement structure of different symmetric gapped states, as
$\nu=a_n-b_n\in A$
becomes independent of the cut position $n$.}
\subsection{Statement of the theorem and physical mechanism}
Consider an repetitive infinite one-dimensional magnet specified by a two-sided sequence
\eq{
\xi=(\ldots,\xi_{-1}\mid\xi_0,\xi_1,\ldots),}
and let \(X=\overline{
\{T^n\xi^{(0)}:n\in\mathbb Z\}
}\) denote its symbolic hull and \(T:X\to X\) the shift that moves the observation cut one site to the right.
Taking a suitable (i.e., local, $G$-symmetric, pattern-equivariant) Hamiltonian on as Eq.~\eqref{eq:ham_conditions}, 
we have:
\begin{theorem}[LSMOH anomaly in one dimension]
\label{thm:LSMOH_1d}
Fix an internal symmetry group $G$.
\begin{itemize}
    \item If \([q]\ne0\), no suitable Hamiltonian \(H_{\xi}\) on any individual chain \(\xi\in X\) can have a featureless ground state.
    \item If \([q]=0\) and the structure is aperiodic, there exists a suitable Hamiltonian \(H_{\xi}\) on the original physical Hilbert space with a featureless ground state that is short range entangled. The construction works throughout the hull, with a common positive gap.
\end{itemize}
Thus, for a repetitive quasicrystalline chain,
\eq{
[q]=0
\quad\Longleftrightarrow\quad
\text{symmetric gappability}.
}
\end{theorem}
The necessity statement also applies to periodic chains, where it reduces to the conventional LSMOH theorem. 
However, the proof of sufficiency uses aperiodicity to partition the chain into sufficiently large blocks without introducing additional spatial symmetry breaking.
We first establish two results used in the necessity part of the proof.
\begin{lemma}[Convergence of Accumulated Charge]
\label{lemm:cuts_lsmoh}
Define a reference cut at site $0$. Define the accumulated charge between cut \(0\) and cut \(n\) by
\eq{
Q_\xi(n)=
\begin{cases}
\displaystyle\sum_{k=0}^{n-1}q_k,
&n>0,\\[8pt]
0,&n=0,\\[4pt]
\displaystyle-\sum_{k=n}^{-1}q_k,
&n<0.
\end{cases}
\label{eq:lsmoh_cut_Q}
}
The minus sign for negative \(n\) accounts for the orientation of the interval. With this convention, $Q_\xi(n+1)-Q_\xi(n)=q_n$ for for every \(n\in\mathbb Z\).
If $[q]\ne0$, then there exist a sequence of cut positions $n_j$ such that
\eq{
T^{n_j}\xi\longrightarrow\xi,
\qquad
Q_\xi(n_j)\ne0.
}
\end{lemma}
The first condition states that the neighborhoods of cuts \(0\) and \(n_j\) match over increasingly large intervals, while the second states that these cuts enclose nonzero charge for $[q]\ne 0$. The proof of Lemma~\ref{lemm:cuts_lsmoh} is in Appendix~\ref{app:lemma_lsmoh_proofs}.

Now let \(\omega\) be a ground state, as defined in Eq.~\eqref{eq:ground_state_definition} of \(H_\xi\) on the original chain.
Viewing the chain from cut \(n\) changes the atomic configuration to \(T^n\xi\), and
we denote the corresponding translated ground state by \(\omega^{(n)}\).
More explicitly, let \(O\) be an observable supported on a finite set of sites near cut \(0\). 
Whenever the corresponding local Hilbert spaces are identified, let \(\tau_n O\) denote the translated observable near cut \(n\). 
Then
\eq{
\omega^{(n)}(O)=\omega(\tau_nO).}
The translated state is a ground state of the recentered Hamiltonian \(H_{T^n\xi}\), and in general,
\eq{
H_{T^n\xi}\ne H_\xi.
}
The two Hamiltonians describe the same physical system relative to different observation points.

Now suppose that there is a limiting sequence
\begin{equation}
T^{n_j}\xi\longrightarrow\xi.
\end{equation}
By definition of convergence in the symbolic hull, for every fixed finite interval, the atomic neighborhoods of cuts \(0\) and \(n_j\) eventually agree exactly on that interval.
Since the interactions are pattern-equivariant, the corresponding Hamiltonians must then agree on every fixed finite interval for sufficiently large \(j\).
\begin{lemma}[Ground state convergence]\label{lemm:omega_H}
If \(H_\xi\) has a unique infinite-volume ground state \(\omega\) in the sense of Eq.~\eqref{eq:ground_state_definition}, then
\eq{
\lim_{j\to\infty}\omega^{(n_j)}(O)=\omega(O)
}
for every finite-support observable \(O\).
\end{lemma}

The proof of Lemma~\ref{lemm:omega_H} is also in Appendix~\ref{app:lemma_lsmoh_proofs}.
Physically, Lemma~\ref{lemm:omega_H} shows that sufficiently large matching atomic neighborhoods must reproduce the same local ground-state physics.
This convergence requires uniqueness only on the origianl chain $\xi$, not throughout the hull, but does not require a spectral gap.

Recall that a pure symmetric gapped state has an entanglement cut index \(a_n\in A\) at cut \(n\). As \(a_n-a_0=Q_\xi(n)\), 
if \([q]\ne0\), Lemma~\ref{lemm:cuts_lsmoh} supplies matching neighborhoods for which
\eq{
a_{n_j}-a_0=Q_*\ne0.
\label{eq:an_qstar}
}
At the same time, ground-state uniqueness implies that all local observables near cut \(n_j\) converge to their values near cut \(0\).
We would obtain a contradiction if the entanglement cut index could be compared under this convergence.
However, the entanglement cut index is associated with an entire half-infinite subsystem, not a finite-support observable. Our remaining task is to establish that existence of a spectral gap gives us sufficient control to exclude Eq.~\eqref{eq:an_qstar}.
\subsection{Necessity of $[q]=0$ for a featureless state}
In this section we specialize to the case $G=SO(3)$ and introduce a unitary spin twist operator supported on the interval
\eq{
I_{n,L}=\{n,n+1,\ldots,n+L-1\},}
given by \cite{lieb_ann_1961,affleck_lmp_1986,tasaki_prl_2018,tasaki_book_2022}
\eq{
U_{n,L}
=
\exp\left[
\frac{2\pi i}{L}
\sum_{j=0}^{L-1}(L-j)S_{n+j}^z
\right].
\label{eq:twist_U}
}
The parameter \(L\) is the twist length, measured in numbers of sites, and the relative rotation between neighboring spins is everywhere of order \(L^{-1}\).

Nevertheless, the scalar phase produced by a \(2\pi\) rotation at the endpoint remembers whether the spin is integer or half-integer. We can use this fact to detect the accumulated charge between cuts.
For a finite-support unitary \(U\), define its excitation energy in the ground state \(\omega\) by
\eq{
e_\omega(U)
=
\omega\left(U^\dagger[H,U]\right).
}
The standard local-twist energy estimate (see \cite{lieb_ann_1961} and \cite{yamanaka_prl_1997,tasaki_jsp_2018,tasaki_book_2022} gives
\eq{
0\le e_\omega(U_{n,L})\le\frac{K}{L},
\label{eq:twist_U_gap}
}
where \(K\) is independent of \(n\) and \(L\), and the energy bound does not require translation symmetry.
If we suppose the ground state has a positive excitation gap \(\Delta\). Applying the gap inequality, Eq.~\eqref{eq:gap_inequal} to \(U_{n,L}\) gives
\begin{align}
    e_\omega(U_{n,L})
&\ge
\Delta\left[
1-|\omega(U_{n,L})|^2
\right]\\\implies |\omega(U_{n,L})|
&\ge
\sqrt{1-\frac{K}{L\Delta}}.
\end{align}
Using $SO(3)$ symmetry, we have $\omega(U_{n,L})\in\mathbb{R}$, so
\eq{
\omega(U_{n,L})
\in
[-1,-\eta_L]\cup[\eta_L,1],
\qquad
\eta_L=\sqrt{1-\frac{K}{L\Delta}}.}
For sufficiently large \(L\), the two intervals are disjoint, leading to a well defined twist sign
\eq{
s_n=\operatorname{sgn}\omega(U_{n,L})
\in\{+1,-1\}.
}
The sign is obtained from an observable supported on a finite interval. The gap guarantees that its expectation is bounded away from zero.

We now establish how the twist sign changes when the twist is moved across a physical site.
Consider the continuous family of operators
\eq{W_{n,L}(t)
=
U_{n,L}
\exp\left[
\frac{2\pi it}{L}
\sum_{j=1}^{L}S^z_{n+j}
\right],
\qquad 0\le t\le1.
\label{eq:twist_W}
}

At \(t=0\),
\(
W_{n,L}(0)=U_{n,L}\).
Increasing \(t\) increases the rotation angles on sites \(n+1,\ldots,n+L\) by \(2\pi t/L\), while at \(t=1\),
\begin{align}
W_{n,L}(1)
&=e^{2\pi iS_n^z}U_{n+1,L}
=(-1)^{q_n}U_{n+1,L}.
\label{eq:wnl_twist}
\end{align}
The extra sign is precisely the projective charge of the site crossed by the twist.
Throughout the interpolation, relative rotation angles remain of order \(L^{-1}\). Therefore, by similar methods, the same energy estimate applies uniformly in \(t\),
\eq{
e_\omega(W_{n,L}(t))\le\frac{K}{L}.
}
and the gap gives \(|\omega(W_{n,L}(t))|\ge\eta_L>0\)
It follows that \(f_n(t)=\omega(W_{n,L}(t))\) with constant sign between $t=0$ and $t=1$.
From Eq.~\eqref{eq:wnl_twist}, we see that \(s_{n+1}=(-1)^{q_n}s_n\), and defining a twist index \cite{nakamura_prl_2002,tasaki_prl_2018}
\eq{s_n=(-1)^{a_n^{\mathrm{tw}}},
\qquad a_n^{\mathrm{tw}}\in\mathbb Z_2,}
we obtain
\eq{
a_{n+1}^{\mathrm{tw}}-a_n^{\mathrm{tw}}=q_n.
}
The twist index \(a_n^{\mathrm{tw}}\) satisfies the same addition law as the entanglement cut index \(a_n\), but we will not identify them for now.
Summing between cuts yields 
\eq{
s_n=(-1)^{Q_\xi(n)}s_0,
\label{eq:sn_so}
}
where \(Q_{\xi}\) is defined as in Eq.~\eqref{eq:lsmoh_cut_Q}.
In other words, moving the twist across an odd number of half-integer spins reverses its sign.

\textit{Proof of necessity part of Theorem~\ref{thm:LSMOH_1d} for $G=SO(3)$.}
Suppose that \([q]\ne0\) but that \(H_\xi\) has a unique symmetric ground state with positive gap \(\Delta\).
By Lemma~\ref{lemm:cuts_lsmoh}, there exists a sequence of cuts satisfying
\eq{
T^{n_j}\xi\longrightarrow\xi,
\qquad
Q_\xi(n_j)=1\pmod2,}
so Eq.~\eqref{eq:sn_so} requires $s_{n_j}=-s_0$.
On the other hand, we can choose a sufficiently large but finite twist length \(L\) and hold it fixed.
For sufficiently large \(j\), the atomic neighborhoods of cuts \(0\) and \(n_j\) agree over the full twist interval. 
Hence \(U_{n_j,L}\) and \(U_{0,L}\) are corresponding translated observables.

By Lemma~\ref{lemm:omega_H},
\begin{align}
\omega(U_{n_j,L})
&=\omega^{(n_j)}(U_{0,L})\longrightarrow\omega(U_{0,L}).
\end{align}
Since the limiting expectation is bounded away from zero, the signs must eventually agree \(s_{n_j}=s_0\), which is a contradiction. We conclude
$[q]\ne0$ implies no unique symmetric gapped ground state can exist.
The contrapositive is the necessity condition. \qed

The order of limits is important, as the gap allows us to first choose the twist length \(L\), after which we consider increasingly large matching neighborhoods.
We generalize this to more general groups in Appendix~\ref{app:other_groups_necessity}.

\subsection{Sufficiency of $[q]=0$ for quasicrystalline featureless state}
We now establish the converse for a repetitive quasicrystalline chain.
Here, we assume aperiodicity.
If
\eq{
[q]=0,
}
then the screening equation, Eq.~\eqref{eq:screening} admits a pattern-equivariant solution,
\eq{
q=b\circ T-b,
\qquad b\in C(X,A),
}
or, on the physical chain, \(b_{n+1}-b_n=q_n.
\)
Our objective is to explicitly construct a featureless state on the original physical Hilbert spaces.

The basic idea is to partition the chain into bounded neutral blocks and choose a symmetric state within each block. We can then construct a Hamiltonian that selects the product of these states.
For spin-\(\tfrac12\) moments, the construction is particularly simple: neutrality requires an even number of half-spins, which can be paired into singlets.
For more general representations, however, neutrality alone does not guarantee that a finite block contains a singlet. We show that sufficiently large neutral blocks do contain one under our assumptions.\footnote{
We emphasize that our sufficiency result is established
on the prescribed microscopic Hilbert spaces, without
the addition of nonanomalous ancillary degrees of freedom.
This is a more stringent requirement than the sufficiency condition
obtained by allowing such additional degrees of freedom, as in the lattice
homotopy framework Ref.~\cite{else_prb_2020}.
Key to the construction is the assumption of aperiodicity, which allows us to select arbitrarily large blocks without breaking any spatial symmetry. 
For periodic chains, such blocking would generally break translation symmetry.
}
To begin,
we choose a pattern \(P\) centered at a reference cut.
We choose $P$ sufficiently large such that the cut charge \(b\) is constant each time \(P\) occurs 
we partition the chain into consecutive blocks
\eq{
B_i=\{m_i,m_i+1,\ldots,m_{i+1}-1\},}
where
\eq{
\cdots<m_{-1}<m_0<m_1<\cdots,
} marks the cuts.
By \([q]=0\), each block is neutral.
By repetitivity, there exists a finite upper bound \(L_P\) such that
\eq{
|B_i|\le L_P
}
Aperiodicity allows arbitrarily large block lengths.
\begin{lemma}
\label{lemm:blocks_sufficiency}
For any prescribed positive integer \(K\), the reference pattern $P$ can be chosen such that
\eq{
K\le |B_i|\le L_P.
}
\end{lemma}
\textit{Proof of Lemma~\ref{lemm:blocks_sufficiency}.}
Choose a reference configuration \(\xi_*\) and an arbitrary $K$. Since it is aperiodic,
\eq{
T^k\xi_*\ne\xi_*
}
for every \(1\le k<K\).
Consequently, for each such \(k\), there is some site \(j_k\) satisfying
\eq{
(\xi_*)_{j_k}\ne(\xi_*)_{j_k+k}.
}
Now we choose the reference pattern \(P\) to be a radius-$R$ neighborhood of $0\in\xi_*$ and choose $R$ large enough to include both sites \(j_k\) and \(j_k+k\) for every \(1\le k<K\).
Suppose two occurrences of \(P\) were separated by \(k<K\) sites, at positions \(m\) and \(m+k\).

Their matching neighborhoods would imply simultaneously that
\(
\xi_{m+j_k+k}=(\xi_*)_{j_k+k}\) and
\(\xi_{m+k+j_k}=(\xi_*)_{j_k}\), which is a contradiction.
Thus no two occurences of $P$ can be separated by fewer than \(K\) sites.
We may further enlarge \(P\) to ensure that the cut charge \(b\) is constant on its occurrences.
\qed

We now show that \(K\) can be chosen sufficiently large such that every block contains a symmetric state.
\begin{lemma}
\label{lemm:blocks_contain_rep}
    Every sufficiently large block contains every occurring on-site physical representation.
\end{lemma}
\textit{Proof of Lemma~\ref{lemm:blocks_contain_rep}.}
Let \(t\) label the finitely many distinct on-site symmetry representations \(V_t\) occurring in the chain, and let \(N_t(B)\) denote the number of sites carrying representation \(V_t\) within a block \(B\).
Since the on-site representations are specified by the tiling $\mathcal{T}$, repetitivity guarantees that every occurring representation appears with bounded separation. 
Consequently, there exists sufficiently large \(L_t<\infty\) such that every interval of length \(L_t\) contains at least one site carrying \(V_t\).
For a block of length \(\ell\),
\eq{
N_t(B)\ge
\left\lfloor\frac{\ell}{L_t}\right\rfloor
\label{eq:blocks_contain_rep}
}
Consequently, for sufficiently large blocks of size $B$,
\(
N_t(B)\ge c_t|B|\).\qed

With Lemma~\ref{lemm:blocks_contain_rep}, we now have an adequate supply of the physical representations required to form singlets.

\textit{Proof of sufficiency part of Theorem~\ref{thm:LSMOH_1d} for $G=SO(3)$.}
If $V_t$ only contains spin-zero and spin-$\frac{1}{2}$, the construction is immediate.
Consider first \(SO(3)\) symmetry, with spin-zero and spin-\(\tfrac12\) sites.
Since every block is neutral, each must contain an even number of half-spins.
Enumerating the spin-\(\frac{1}{2}\) sites by \(\{x_0,x_1\cdots\}\) within each block, we can simply pair consecutive half-spins:
\eq{
\overset{P}{\Big|}
\underbrace{\bullet\;\circ\;\circ\;\bullet}_{\text{singlet pair}}\dots
\underbrace{\bullet\;\circ\;\bullet}_{\text{singlet pair}}
\dots
\circ
\overset{P}{\Big|},
}
where \(\bullet\) denotes a half-spin and \(\circ\) a spin-zero site.
The corresponding block wavefunction is
\eq{
|\phi_B\rangle
=
\bigotimes_{j=1}^{M}
|s\rangle_{x_{2j-1},x_{2j}}.
}
Because the blocks have bounded lengths, every singlet has bounded length. The pairing is also pattern-equivariant because it is completely determined by the block partition and the ordering of the half-spins within each block.\footnote{More generally, since consecutive occurrences of the reference pattern \(P\) are separated by at most \(L_P\) sites, the two boundaries of the block containing any given site can be located by inspecting a neighborhood of radius at most \(R_H=L_P+R+1\), where \(R\) is the radius of \(P\). 
Then any singlet construction that works for each $B$ is pattern-equivariant by construction, as the interaction of any spin with its partner is determined entirely by a uniformly bounded atomic neighborhood of at most \(R_H\).}

If we allow general $SO(3)$ multiplets at each site,
\eq{
S_n\in
\left\{0,\frac12,1,\frac32,\ldots,S_{\max}\right\},
}
neutrality of each block requires \(\sum_{n\in B}S_n\in\mathbb Z\).
For a tensor product of spin multiplets, the additional condition for a spin singlet to be constructible is
\eq{
S_*=\max_{n\in B}S_n
\le
\frac{1}{2}\sum_{n\in B}S_n.
}
Because the individual spins are bounded,
\eq{
S_*\le S_{\max}.}
If any nonzero-spin site type occurs, repetitivity guarantees that the total sum of spin magnitudes increases at least linearly with block length.
Therefore, we can simply choose the minimum block length sufficiently large such that
\eq{
\sum_{n\in B}S_n\ge2S_{\max},}
in which case, there is a pattern-equivariant, singlet ground state obtained by forming a total spin singlet on each $B$. \qed

Interestingly, from Eq.~\eqref{eq:blocks_contain_rep}, large blocks $B$ will generically contain an exponentially large number of paired singlets.
The generalization of the above is straightforward for cases such as $PSU(N)$ fundamentals, as the condition for being able to form a featureless state reduces to picking blocks large enough such that the multiplicity of the fundamental representation in each block $B$ is a nonzero multiple of $N$.
We prove the same results for general groups in Appendix~\ref{app:other_groups_sufficiency}.
\subsubsection{Construction of gapped Hamiltonians}
From Lemma~\ref{lemm:blocks_contain_rep}, we can choose a normalized symmetric state
\eq{
|\phi_{B_i}\rangle\in V_{B_i},}
for each block $B_i$. As there are only finitely many types of blocks $B_i$, we can choose one symmetric state for each block type and use the same state whenever that type occurs. For $J>0$, we can
construct the local, symmetric, and pattern-equivariant Hamiltonian
\eq{
H=J\sum_iP_{B_i},
\quad 
P_{B_i}
=
\bm1-|\phi_{B_i}\rangle\langle\phi_{B_i}|.
\label{eq:ham_construct}
}

\begin{theorem}[Construction of featureless state]
\label{thm:ham_gs_props}
    The Hamiltonian in Eq.~\eqref{eq:ham_construct} has ground state
    \begin{equation}
|\Psi_0\rangle
=
\bigotimes_i|\phi_{B_i}\rangle.
    \end{equation}
    Furthermore, \(|\Psi_0\rangle\) is unique, gapped, and short-range entangled.
\end{theorem}
\textit{Proof of Theorem \ref{thm:ham_gs_props}.}
To show uniqueness, we can take another ground state $\eta$ and act with a quantum channel that replaces the block state,
\eq{
K_\alpha
=
|\phi_{B_i}\rangle\langle\alpha|,}
where \(\{|\alpha\rangle\}\) is an orthonormal basis of \(V_{B_i}\) for a fixed block $B_i$.
The ground state definition, Eq.~\eqref{eq:ground_state_definition} yields
\eq{
0
\le
\sum_\alpha
\eta\left(K_\alpha^\dagger[H,K_\alpha]\right)\implies
\eta(P_{B_i})=0.}
Thus, the reduced state on every block must be the pure state \(|\phi_{B_i}\rangle\).
The excitation gap follows immediately from Eq.~\eqref{eq:gap_inequal}.

As the block state \(|\phi_{B_i}\rangle\) belongs to a finite-dimensional Hilbert space of bounded spatial extent, it can be obtained from an on-site product state by a unitary acting within the block.
Since the blocks are disjoint, these unitaries can be applied simultaneously, so \(|\Psi_0\rangle\) is short-range entangled \cite{chen_prb_2010}.
This completes the sufficiency proof, that $[q]=0\implies$ symmetric gappability in one dimension.\qed

Lastly, we remark the constructed featureless state is stable under sufficiently weak symmetric perturbations of any fixed finite physical range $r_V$. 
Writing $V=\sum_Z V_Z$, we measure the perturbation strength by
\eq{
\|V\|_{\mathrm{loc}}=\sup_x\sum_{Z\ni x}\|V_Z\|.}
Regarding each block $B_i$ as a single effective site, the unperturbed Hamiltonian is a sum of independent on-site terms, each with a unique ground state and a common gap. 
As the perturbation couples only a bounded number of effective sites, its local interaction strength is at most $M|V|_{\mathrm{loc}}$, where $M=\sup_i|B_i|$. The stability and uniqueness theorems of Yarotsky~\cite{yarotsky_jmp_2004,yarotsky_jsp_2005} therefore guarantee that $H+V$ retains a unique ground state and a uniform positive gap whenever $|V|_{\mathrm{loc}}<\epsilon_*(r_V)$ for some $\epsilon_*(r_V)>0$.
\footnote{
A useful formulation of how this boundary consideration leads to
infinite-volume uniqueness is given in Definition~6 and
Theorem~7 of Ref.~\cite{henheik_lmp_2022}, which restates
Theorem~2 of Ref.~\cite{yarotsky_jsp_2005}.
}

\section{Physical Consequences of the LSMOH anomaly}
\label{sec:lsmoh_1d_conseq}
As $[q]\ne 0$ excludes a featureless ground state, we now ask what this obstruction requires of the actual magnet.
For the one-dimensional quasicrystal, 
we show constructively that given a unique ground state, excitations with arbitrarily small energy and low-energy spectral weight are present throughout the system.
If symmetric gapped ground states exist, there must be degenerate vacua.

Throughout this section, we retain the assumptions of Section~\ref{sec:lsmoh_1d}.  
We also recall the definition of the translated and accumulated charge (Eq.~\eqref{eq:lsmoh_cut_Q})
\eq{
q_n=q(T^n\xi)\in A,
\qquad
Q_\xi(n+1)-Q_\xi(n)=q_n.
}
\subsection{Gapless excitations in a unique ground state}
First take \(G=SO(3)\) and suppose that \(H_\xi\) has a unique ground state \(\omega\).
As it is $SO(3)$ invariant, we use use the twist operators $U_{n,L}$ and $W_{n,L}$ defined in Eqs.~\eqref{eq:twist_U} and \eqref{eq:twist_W} \cite{lieb_ann_1961,affleck_lmp_1986,yamanaka_prl_1997,tasaki_jsp_2018,tasaki_prl_2018,tasaki_book_2022}, respectively.

The local-twist estimate established in Eq.~\eqref{eq:twist_U_gap} gives, uniformly in \(n\) and \(t\),
\eq{
\omega\!\left(W_{n,L}(t)^\dagger[H_\xi,W_{n,L}(t)]\right)
\leq \frac{K}{L}.
}
In the above, we take  \(L\) is sufficiently large compared with the interaction range.
What is left is to prove orthogonality of the twisted state

In a spin invariant state, \(\omega(W_{n,L}(t))\) is real.
Defining the quantity
\eq{
f_{n,L}(t)
=
(-1)^{Q_\xi(n)}\omega(W_{n,L}(t)),
}
We observe that 
\eq{
f_{n,L}(1)=f_{n+1,L}(0),
}
so the expectation values form a continuous path.
By Lemma~\ref{lemm:cuts_lsmoh}, there are increasingly accurate repetitions of the reference neighborhood with
\eq{
T^{n_j}\xi\longrightarrow\xi,
\qquad
Q_\xi(n_j)=1\pmod2.}
Holding \(L\) fixed, Lemma~\ref{lemm:omega_H} of Sec. III then gives
\eq{
f_{n_j,L}(0)
=-\omega(U_{n_j,L})
\longrightarrow-\omega(U_{0,L}),}
while \(f_{0,L}(0)=\omega(U_{0,L})\).
If \(\omega(U_{0,L})=0\), then we are done.
Otherwise, a sufficiently accurate repetition at large enough $n_j$ makes \(f_{0,L}\) and \(f_{n_j,L}\) have opposite signs, so for each sufficiently large \(L\), there must be a position \(x_L\) and an interpolation parameter \(t_L\) such that
\eq{
\omega(W_{x_L,L}(t_L))=0,
\qquad
e_\omega(W_{x_L,L}(t_L))\leq\frac{K}{L}.
}

To interpret this statement, denote \(|\Psi_{\omega}\rangle\) the ground state vector (in the GNS sense \cite{ogata_book_2023}) of the infinite-volume Hamiltonian \(H_{\omega}\). Then, the state
\eq{
|\Phi_L\rangle=W_{x_L,L}(t_L)|\Psi_{\omega}\rangle} has
unit norm and satisfies
\eq{
\langle\Psi_{\omega}|\Phi_L\rangle=0,
\qquad
\langle\Phi_L|H_\omega|\Phi_L\rangle\leq\frac{K}{L}.
}
The excitation is the generalization of a spin wave, produced by an operation on a finite interval of the original infinite magnet.
This result can be extended to other connected groups.
For $PSU(N)$, similar arguments apply, in which we can glue the analogous twist operators by \(\zeta^{Q_{\xi}(n)}\), where $\zeta$ is an $N$-th root of unity, and derive the same contradiction. Instead of passing through zero, the twist would have to remain trapped in some separated neighborhoods of $\zeta$, contradicting Lemma~\ref{lemm:cuts_lsmoh}.
For a compact connected semisimple group, the Weyl orbit of a Cartan generator can detect a nontrivial central character.
Its finite orbit size replaces \(N\), and the same reasoning gives an \(O(L^{-1})\) bound.

The variational bound also controls low-energy spectral weight a specified finite-region operation creates. Specifically we can show (Appendix~\ref{app:spectral_weight_1d}) that an order one amount of spectral weight lies below an energy of order \(L^{-1}\), and such a weight can be accessed repeatedly through the system with the same local twist operator by repetitivity.

\subsection{Symmetric gapped vacua}
\label{subsec:sym_gapped_vac_1d}
Suppose $H_\xi$ admits a pure, possibly non-unique, symmetric ground state $\omega$
satisfying Eq.~\eqref{eq:gap_inequal} with $\Delta>0$.
Define the set of charges that can be enclosed between the reference cut and increasingly large matching neighborhoods,
\eq{E_\xi=\left\{e\in A:\ \exists\,n_j\in\mathbb Z,\quad T^{n_j}\xi\to\xi,\quad Q_\xi(n_j)=e\right\}.
}
From the properties of \(Q_{\xi}\) and the finiteness of \(A\), \(E_{\xi}\) is a subgroup of \(A\).
For any \(e\in E_\xi\), we can choose such a sequence of cuts \(n_j\). 
Denote \(\omega^{(n_j)}\) as the ground state translated so its origin is at $n_j$. By pattern-equivariance, the translated Hamiltonian eventually agrees exactly with the original one.
The density matrices on any fixed finite interval have a convergent subsequence, so choosing a subsequence consistently for all finite intervals gives a limiting symmetric state
\eq{
\omega^{(n_j)}\longrightarrow\omega_e
}
Importantly $\omega_e$ is  a ground state of the original Hamiltonian \(H_\xi\), as every local ground-state test involves only a finite region.
Therefore, for any finite-support operator \(O\),
\eq{
\omega_e\!\left(O^\dagger[H_\xi,O]\right)
\geq\Delta
\left[\omega_e(O^\dagger O)-|\omega_e(O)|^2\right]
}
The limiting state $\omega_e$ satisfies the same gap inequality
and is therefore pure \cite{deroeck_arxiv_2026}.
For general $G$, applying  Lemma~\ref{lemm:index_convergence}
to the convergent subsequence just chosen,\footnote{To be precise, Lemma~\ref{lemm:index_convergence} applies for finite groups $G$. For compact connected semisimple $G$, we can use instead the
finite-support twists of
Appendix~\ref{app:other_groups_necessity}.
A central character distinguishing $e$ from $e'$ places
the corresponding twist expectations in disjoint root
neighborhoods, which remain disjoint upon taking the local limits, so the number of distinct symmetric gapped
vacua is still at least $|E_\xi|$.
}
we obtain
\begin{equation}
 a_0(\omega_e)=a_0+e.
\end{equation}
Thus different $e$ give at least $|E|$ distinct ground states.
Following the same reasoning as Theorem~\ref{thm:1d_cut} with charges in \(A/E_{\xi}\), one can see 
\eq{
[q\bmod K]=0\ \text{in }\check H^1(\Omega;A/K)
\quad\Longleftrightarrow\quad E\subseteq K.
}
The double sided relationship means \(E\) is a property of the hull and not \(\xi\), so we can drop the \(\xi\) subscript.

For an effective finite unitary or compact connected semisimple symmetry, the lower bound of degeneracy \(|E|\) is attainable with an AKLT-like construction \cite{affleck_prl_1987} as follows: divide the chain into sufficiently large pattern-equivariant blocks with charges \(q_B\in E\) and use the results of Appendix~\ref{app:other_groups_sufficiency} to select within each physical block a subspace transforming as 
\eq{\bigoplus_{a\in E}W_a^*\otimes W_{a+q_B},} where \(W_a\) is a representative of projective charge \(a\).
Then we can construct
a commuting-projector Hamiltonian that enforces matching labels and singlet formation between adjacent blocks, so that choosing the label at one reference cut uniquely determines the entire ground-state configuration, yielding exactly \(|E|\) gapped vacua.
In this construction, a symmetry-invariant subspace of each physical block is identified with a tensor product of representation factors, whose partners lie in neighboring blocks. We refer to these states as \textit{generalized valence bond states}.
\section{Microscopic obstructions beyond the mean density}
\label{sec:micro_beyond}
For a translation invariant system, Eq.~\eqref{eq:q_qunit}, $[q]$ is simply the total projective charge in a primitive unit cell. 
For a quasicrystal, one can ask if the mean density can play the role of the projective charge per unit cell.

There are two closely related formulations of the LSMOH theorem in periodic systems (see \cite{cheng_scipost_2023} for a discussion).
One concerns the filling of a conserved charge, related to a Chern-Simons-like response \cite{else_prb_2020}, while the other concerns the microscopic projective representations carried by the physical sites, described by a generalized cohomology.
The two formulations of the LSMOH theorem diagnose distinct, though closely related, microscopic obstructions to a featureless state. The latter does not require a conserved $U(1)$ charge: for example, an odd number of Kramers doublets per primitive unit cell leads to an LSMOH obstruction in a magnet protected by time reversal alone. 
Conversely, a system of bosons with $U(1)$ symmetry at fractional filling can have an LSMOH obstruction even when all on-site symmetry representations are linear.

For an ordinary translation symmetric $SO(3)$-invariant magnet, the two formulations give equivalent constraints, as integer filling of the conserved charge $U(1)_{S_z}$ is equivalent to vanishing total projective charge per primitive unit cell \cite{oshikawa_prl_1997}.\footnote{Coupling in background fields \(\mathcal{A}_G\) for the global symmetries as is usually done for 't Hooft anomalies, the relation of the filling constraint to the projective charge is given by
\(
w_2(\mathcal A_{SO(3)})
\longrightarrow
c_1(\mathcal A_{U(1)_{S_z}})\pmod2.
\)}
A quasicrystalline generalization of the filling constraint was obtained by Else et al.~\cite{else_prx_2021}, which considered allowed average $U(1)$ charge densities of invertible gapped phases from considering their quantized topological responses.
The preceding sections have instead developed a microscopic generalization of the projective-representation formulation of the LSMOH theorem \cite{ogata_tams_2021,ogata_comm_2021,else_prb_2020}.

A natural question is whether the equivalence between these two formulations survives in quasicrystals. We show that this is in general not the case: the microscopic obstruction $[q]$ can retain information about the spatial arrangement of projective representations that is lost upon averaging the charge density. Furthermore, some of this information cannot be represented on the phonon-phason torus used in \cite{else_prx_2021} to parametrize families of quasicrystals and instead requires consideration of the continuous hull $\Omega$.
To highlight this distinction,
we walk through a calculation of $[q]$ for the general class of quasiperiodic chains obtained by an irrational circle rotation (this has been calculated before in a different context in the mathematical literature \cite{putnam_jot_1986}).
We also construct two magnets on the same atomic structure and density spin-$\frac{1}{2}$ moments, one of which admits a featureless state, while the other has an LSMOH anomaly.

\subsection{What does a filling constraint tell us?}
One way to describe a quasicrystal \cite{else_prx_2021} is through its elastic phonon and ``phason'' deformations, which describe ordinary elastic displacements and rearrangements of the quasiperiodic structure, respectively.
Ref.~\cite{else_prx_2021} used the phonon-phason torus \(\mathcal L^*\simeq\mathbb{T}^D\) \cite{socolar_prb_1986,baake_jpa_1997},
where $D$ is the rank of the reciprocal module, to parametrize families of invertible gapped ground states.

Through their generalized cohomology classification of topological phases, 
the specific sector of the classification describing the distribution of zero-dimensional invertible phases for a bosonic unitary symmetry $G$ is given by
\eq{
H^d(\mathbb T^D;h^0(BG)),
}
where $h^d(BG)$ is the classification of $d$-dimensional, $G$-symmetric invertible topological phases.
For $G=U(1)$, a zero-dimensional invertible phase is a unique state carrying an integer charge, so $h^0(BU(1))=\mathbb Z$.
Consequently, the quantized charge-response coefficients belong to
\eq{
H^d(\mathbb T^D;\mathbb Z).
}
By requiring that the mean charge density be reproduced by these quantized response coefficients, Ref.~\cite{else_prx_2021} obtained a generalization of the usual LSMOH filling constraint to quasicrystals.

To translate their framework to the projective symmetry formulation, we invoke the familiar anomaly-inflow viewpoint \cite{callan_npb_1985,chen_prb_2013,else_prb_2020}, in which a microscopic projective spin at the boundary of a \(d+1\) dimensional system can be supplied by the endpoint of a one-dimensional topological phase extending into the bulk.
Thus, applying the generalized cohomology decomposition of Ref.~\cite{else_prx_2021}, the correct group for comparison to our results is
\eq{
H^d(\mathbb T^D;h^1(BG))
\simeq H^d(\mathbb T^D;A).
}
For a periodic crystal, $D=d$, and $H^d(\mathbb T^d;A)\simeq A$ is precisely the usual total projective charge per primitive unit cell.

Whereas Ref.~\cite{else_prx_2021} considers topological
phases under deformations preserving the reciprocal
module,
our focus is on symmetric gappability for a prescribed microscopic structure. The two approaches therefore
address complementary questions, with our formulation
retaining additional microscopic information relevant
to the realization of featureless ground states.
\subsection{The torus parametrization vs. continuous hull}
Independently of the mean filling constraint, we can ask whether the phonon-phason torus contains sufficient information to describe microscopic projective-charge obstructions in quasicrystals.
The relevant comparison is then between
\eq{
H^d(\mathbb T^D;A)
\qquad\text{and}\qquad
\check H^d(\Omega;A).
}

If we 
assume that the continuous hull has a torus factor, we can define a map that assigns to a microscopic configuration its phonon–phason phases,
\eq{
\pi:\Omega\longrightarrow\mathbb T^D.}
The torus-sector projective charge is then given by the pullback
\eq{
\mathcal{T}_A
:=\operatorname{im}\!\left[
\pi^*:H^d(\mathbb T^D;A)
\longrightarrow\check H^d(\Omega;A)
\right].
}
The important observation is that $\pi$ need not be one-to-one: distinct microscopic configurations that differ by a local atomic rearrangement can correspond to the same point on the phonon-phason torus.
Such discontinuous rearrangements were already discussed in Ref.~\cite{else_prx_2021} in the context of identifying ground states related by local unitaries.
For the microscopic LSMOH problem, however, we must additionally ask whether these rearrangements preserve the total projective charge of the affected region.

In particular, $\mathcal T_A$ can be a proper subgroup of $\check H^d(\Omega;A)$.
The microscopic hull therefore allows us to identify additional LSMOH obstructions associated with the local atomic structure (see Appendix~\ref{app:hull_fib} for such an example for the Fibonacci chain).

\subsection{Quasicrystalline chains generated by an irrational rotation}
We briefly introduce a quasicrystalline chain construction \cite{morse_ajm_1940} which generalizes the Fibonacci chain \cite{jagannathan_rmp_2021}.
We start with a phase $t\in[0,1)$.
For a chosen initial phase \(t\), the physical chain is obtained by advancing along the circle by an irrational \(\alpha\notin\mathbb{Q}\) at each site\footnote{We assume without loss of generality that the physical encoding \(c(t)\) is nonconstant and has no nontrivial rotational period, such that the only $\delta$ for which \(c(t+\delta)=c(t)\) is $\delta=0\pmod 1$.
}
\eq{
T:t\longmapsto \{t+\alpha\},
\qquad
\xi_n(t)=c(\{t+n\alpha\}),}
where \(\{a\}=a-\lfloor a\rfloor\) denotes the fractional part. The index \(n\) labels the physical sites of the chain. Moving the observation cut from site \(0\) to site \(1\) thus advances the phase by \(\alpha\): \(T\xi(t)=\xi(\{t+\alpha\})\).
Each label $\xi$ completely specifies the data (atomic species, symmetry representation, etc.) of a site.
For example, for \(\alpha=(\sqrt5-1)/2\), we may assign the labels \(L\) and \(S\) according to
\eq{
c(t)=\begin{cases}
L,&0\le t<\alpha,\\
S,&\alpha\le t<1,
\end{cases}
}
which generates the ordinary Fibonacci chain.
The choice of initial $t$
parameterizes which Fibonacci chain we realize.
For the Fibonacci chain, approaching $t=0$ from opposite directions produces the local rearrangement $SL\leftrightarrow LS$ (Appendix~\ref{app:hull_fib}).
If $[q]=0$, such a rearrangement is enforced to conserve the projective charge.
\begin{lemma}[Limiting configurations conserve projective charge]
\label{lemm:proj_rearrangement}
    Suppose two configurations $\xi^+$ and $\xi^-$ in the symbolic hull $X$ agree outside a finite interval. If $[q]=0$, then any local rearrangement of projective charge must conserve the total projective charge.
\end{lemma}
\textit{Proof of Lemma~\ref{lemm:proj_rearrangement}.}
We make a pattern-equivariant cut-charge assignment $b$ with $q_n=b_{n+1}-b_n$. 
Choose cuts $m$ and $n$ far enough to either side of the interval such that their neighborhoods in both configurations agree. We
then obtain
\eq{
\sum_{k=m}^{n-1}q_k^-
=b_n^--b_m^-
=b_n^+-b_m^+
=\sum_{k=m}^{n-1}q_k^+.
}
Thus a pattern-equivariant screening assignment requires the local rearrangement to conserve total projective charge. \qed

When varying the $t$ for general $c$, several sites can cross endpoints of the encoding intervals at once, such as if two endpoints differ by $\mathbb{Z}\alpha$ modulo one.
We therefore count the charge changes of all these sites together.

We accordingly group the endpoints into $r$ distinct orbits, i.e., sets of phases related by an integer number of rotation steps, and we say that two boundaries belong to the same rotation orbit if their difference lies in \(\mathbb Z+\alpha\mathbb Z\). 
In such a case, the local rearrangements at these boundaries must be considered together. 
Shifting the phase origin to one boundary, and choosing one representative per orbit, we have
\eq{
O_i=\{\{\gamma_i+k\alpha\}:k\in\mathbb Z\},
\qquad \gamma_1=0.
}
For a nonsingular initial phase, the entire configuration \(\xi(t)\) is unambiguously specified. At a singular phase in \(\bigcup_i O_i\), however, we must retain the two limiting configurations \(\xi(t^+)\) and \(\xi(t^-)\), both of which belong to $\xi$'s symbolic hull \(X\).
The ordinary Fibonacci chain has two enpoints $0$ and $\alpha$, but only one endpoint orbit.
\subsubsection{Obstruction class $[q]$ for repetitive chains}
For simplicity, let us start with considering \(\mathbb{Z}\) valued cochains.
We denote the resulting group of classes by
\eq{
\mathcal{D}=\check H^1(\Omega;\mathbb Z)=
\frac{C(X,\mathbb Z)}{
\{b\circ T-b:\ b\in C(X,\mathbb Z)\}},
}
where \(C(X,\mathbb Z)\) consists of integer-valued functions determined by finite atomic neighborhoods.
Letting $f(t)$ and $g(t)$ be functions specifying the integer charge at a site with phase $t$, we find that $[f]=[g]$ if there is a finite-neighborhood integer cut charge \(b\) with
\eq{
f(t)-g(t)=b(Tt)-b(t).
}
On the physical chain, this reads \(f_n-g_n=b_{n+1}-b_n\).
The main property we use is that 
\eq{
[f\circ T]=[f],\quad [f\circ T^k]=[f]\quad(k\in\mathbb Z),
\label{eq:translation_class}}
which follows from their difference being a coboundary.
To find the generators of $\mathcal D$, we introduce the indicator of an interval of the phase circle,
\eq{
I_\beta(t)=\bm1_{[0,\beta)}(t)=
\begin{cases}
1,&0\le t<\beta,\\
0,&\beta\le t<1.
\end{cases}
}
\begin{theorem}[Calculating {$[q]$}]
\label{thm:q_form_1d}
We claim that the following \(r+1\) classes derived from the orbit $O_i$ generate all of \(\mathcal D\):
\eq{
u=[1],\quad v=[I_\alpha],\quad
e_i=[I_{\gamma_i}],\quad i=2,\ldots,r.}  
Furthermore, for general projective charges $A$, there is no torsion contribution from the universal coefficient theorem, so 
\eq{\label{eq:univ_coefficent}
\check H^1(\Omega;A)
\cong
\check H^1(\Omega;\mathbb Z)\otimes A\cong A^{r+1},
}
And we can write
\eq{
[q]=a\,u+b\,v+\sum_{i=2}^r c_i e_i,
\qquad a,b,c_i\in A.}
For the absence of an LSMOH obstruction $[q]$, $a$, $b$, and $c_i$ must all vanish.
\end{theorem}
We remark that similar results were obtained in a different context in \cite{putnam_jot_1986}.

\textit{Proof of Theorem~\ref{thm:q_form_1d}.}
The first class, \(u\), places one object on every site. The second class, \(v\), places one object in every cell with phase in \([0,\alpha)\). For the ordinary Fibonacci encoding, there are the $L$ sites.\footnote{Equivalently, \(v\) tracks when the phase wraps around the circle upon moving one site to the right. Such a wrap occurs when \(t\in[1-\alpha,1)\), and its class is \([I_\alpha\circ T]=[I_\alpha]\)} 
The remaining classes \(e_i\) count objects in an interval extending from the reference boundary at zero to a boundary representative \(\gamma_i\) that cannot be reached from zero by shifting a finite number of sites.

One can check that
\eq{
[I_{\{\gamma_i+k\alpha\}}]
=e_i+kv-\lfloor\gamma_i+k\alpha\rfloor u,
\quad k\in\mathbb Z,\quad e_1=0.
}
As every pattern-equivariant integer function $f$ is a constant plus a finite integer combination of interval indicators, the classes clearly span $\mathcal D$.
Therefore, we can write
\eq{
[f]=n_0u+n_1v+\sum_{i=2}^r m_i e_i,
\quad n_0,n_1,m_i\in\mathbb Z.
}
To show the classes are independent, we  define the total change in count associated with the endpoint orbit \(O_i\) by
\eq{
J_i(f)=\sum_{z\in O_i}\Delta_z f,
\qquad
\Delta_z f=f(z^+)-f(z^-).}
If \([f]=0\), then we write $f=b\circ T-b$ so that
\eq{
\begin{aligned}
J_i(f)
&=\sum_{z\in O_i}
\left(\Delta_{Tz}b-\Delta_z b\right)=0,
\end{aligned}
}
where the last equality follows because \(T\) simply permutes the points within \(O_i\).
On each of the generators, for $i>1$,
\eq{
\begin{aligned}
J_i(u)=0,\quad
J_i(v)=0,\quad
J_i(e_j)=-\delta_{ij}.
\end{aligned}
}
Indeed, the constant function has no discontinuities, while \(I_\alpha\) has discontinuities only at \(0\) and \(\alpha\), both belonging to \(O_1\). On the other hand, \(I_{\gamma_j}\) increases by one at \(0\) and decreases by one at \(\gamma_j\).

Suppose there exists an integer relation $n_0u+n_1v+\sum_{j=2}^r m_j e_j=0$.
Applying \(J_i\) to both sides gives $-m_i=0$,
so all the coefficients \(m_i\) must vanish.
The remaining relation is
\eq{
n_0u+n_1v=0,
}
so there exists an  integer-valued pattern-equivariant function \(b\) satisfying
\eq{
n_0+n_1 I_\alpha(t)=b(Tt)-b(t).
}
Integrating both sides of the above over $t$ yields
\eq{
n_0+n_1\alpha=0\implies n_0=n_1=0.}
Therefore, $\mathcal D$ is generated by $u$, $v$, and $e_i$.
A bit of algebra in Appendix~\ref{app:hom_alebgra} completes the proof for coefficients in $A$ instead of $\mathbb{Z}$.\qed

\subsection{Beyond the phonon-phason torus}
In the Appendix, Eq.~\eqref{eq:suspension}, we derive that the continuous hull $\Omega$ is obtained by including the position of the observation point between adjacent cuts. 
If we do not distinguish the two sides of each split phase, the effective parametrization gives a suspension of the ordinary circle rotation, which is exactly the phonon-phason two-torus,
\eq{
\mathbb{T}^2=\bigg\{(t,1)\sim(\{t+\alpha\},0)\bigg\}.
}
For the class of quasicrystalline chains we have considered, there only two winding generators, regardless of the number $r$ of different endpoint orbits. 
The two windings, evaluated on the microscopic hull, are precisely $u$ and $v$. 
Therefore the only part of $[q]$ representable on the phonon–phason torus is generated by $u$ and $v$,
and we have
\eq{
\frac{\check H^1(\Omega;A)}{\pi^*H^1(\mathbb T^2;A)}
\cong A^{r-1},
}
for the interval constructions we have considered.
In particular, for constructions whose endpoints belong to the same orbit $O$, such as the Fibonacci chain, $\pi^*$ is surjective and the phonon-phason torus encodes the same information as the continuous hull.
\subsection{Two magnets with the same density and different $[q]$}
\begin{figure*}[!htbp]
\centering
\includegraphics[width=0.8\textwidth]{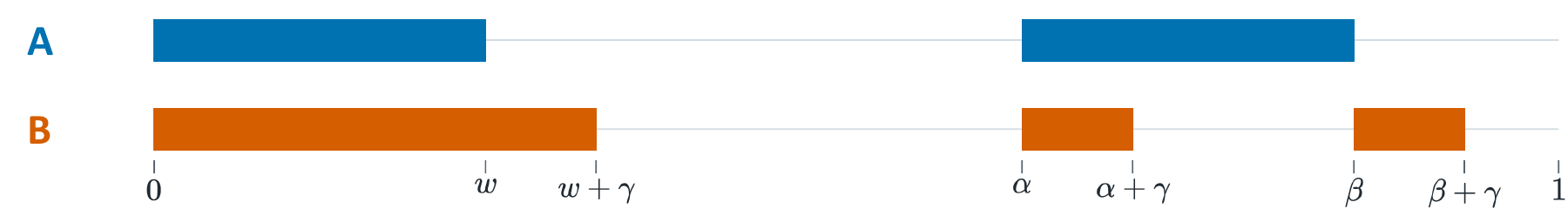}
\caption{Intervals defining the two quasicrystalline chains in Eq.~\eqref{eq:ce}}
\label{fig:ce}
\end{figure*}
For a concrete example of where the density fails, take $\alpha=(\sqrt5-1)/2$ and define
\eq{
w=2\alpha-1,\quad
\beta=\alpha+w=3\alpha-1,\quad
\gamma=w/3.}
This results in irrational $w\simeq0.236$, $\beta\simeq0.854$, and $\gamma\simeq0.079$. For a fixed nonsingular phase $\phi$, define $y_j=\{\phi+j\alpha\}$. Place an atom at the fractional coordinates
\eq{
x_j=j+\frac{y_j}{2}
\qquad\text{if }0\le y_j<\beta+\gamma,}
and on the same chain we also place a spin-$\tfrac12$ at atoms with phases belonging to the following intervals, and spin-zero otherwise
\eq{
\begin{aligned}
W_{\mathsf A}&=[0,w)\cup[\alpha,\beta),\\
W_{\mathsf B}&=[0,w+\gamma)\cup[\alpha,\alpha+\gamma)
\cup[\beta,\beta+\gamma),
\end{aligned}\label{eq:ce}
}
as shown in Figure~\ref{fig:ce}.
\begin{figure}[!tb]
\centering
\includegraphics[width=0.4\textwidth]{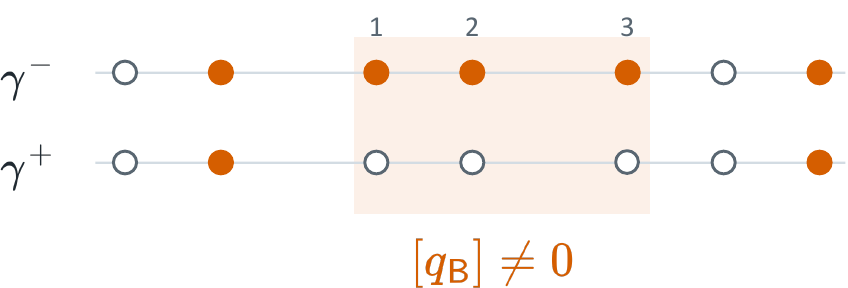}
\caption{Upon the initial phase approaching $\gamma$, there is a local change of spin parity for magnet $\mathsf{B}$.}
\label{fig:ce_2}
\end{figure}
The two intervals of magnet $\mathsf A$ have equal length and differ by one rotation step, while magnet $\mathsf B$ distributes the same total length among three intervals. 
Since the phases are sampled uniformly and $|x_j-j|<1/2$, the densities per unit physical length are simply the lengths of the intervals
\eq{
\rho_{\mathrm{mom}}^{\mathsf A}=2w,
\qquad
\rho_{\mathrm{mom}}^{\mathsf B}=w+3\gamma=2w.
}
Both assignments are pattern-equivariant on the uncolored atomic chain itself.

\begin{theorem}[Counterexample beyond the phonon-phason torus]
\label{thm:counterexample}
    There exists a featureless ground state for magnet \(\mathsf A\) and not for magnet \(\mathsf B\).
\end{theorem}
\textit{Proof of Theorem~\ref{thm:counterexample}.}
For magnet \(\mathsf A\), every spin $y_j\in[0,w)$, has a partner $y_{j+1}=y_j+\alpha\in[\alpha,\beta)$. We can choose the singlet projector Hamiltonian
\eq{
H_{\mathsf A}=J\sum_{j:\,y_j\in[0,w)}
\left(\bm S_{x_j}\cdot\bm S_{x_{j+1}}+\frac34\right),
\quad J>0,
}
which yields the featureless state.
This can also be seen from the integer charge count
\begin{equation}
    [f_{\mathsf A}]=[I_{w}]+[I_{\beta}]-[I_\alpha]
=-2u+4v,
\end{equation}
which is trivial in $\mathbb{Z}_2$. We
calculated the above term by term through repeated application of Eq.~\eqref{eq:translation_class}.
For example, to find the class of
$I_{w}=I_{\{2\alpha\}}$, we consider equality of
the interval $[0,\alpha)$ and its translated copy
$[\alpha,1)\cup[0,\{2\alpha\})$,
\begin{equation}
    I_{\alpha}+I_{\alpha}\circ T^{-1}=1+I_{2\alpha-1}\implies [I_w]=2v-u.
\end{equation}
For magnet $\mathsf B$, we find (defining \(e=[I_\gamma]\))
\begin{equation}
[f_{\mathsf B}]
=[I_{w+\gamma}]
+[I_{\alpha+\gamma}]-[I_\alpha]
+[I_{\beta+\gamma}]-[I_{\beta}]\\
=-u+2v+3e,
\end{equation} so $[q_{\mathsf B}]=u+e\ne 0$.
We can also see the obstruction of magnet \(\mathsf B\) directly, as all three upper endpoints of \(W_{\mathsf B}\) lie in the orbit of \(\gamma\) $(O_{\gamma})$, while its three lower endpoints lie in the orbit of zero. 
Therefore, as the initial phase increases through \(\gamma\), three spin-$\frac{1}{2}$ moments disappear (Figure~\ref{fig:ce_2}); the two limiting structures have an odd difference in their number of half-spins so by Lemma~\ref{lemm:proj_rearrangement} and Theorem~\ref{thm:LSMOH_1d}, there can be no featureless state for magnet $\mathsf{B}$.
\qed

\section{Sufficiency of $[q]=0$ for a featureless state in higher dimensions}
\label{sec:lsmoh_higher_d_suff}
In higher dimensions, the obstruction $[q]=0$ generalizes, as vanishing of $[q]$ is sufficient for symmetric gappability in arbitrary dimensions.
In subsequent sections, we reveal how the necessity proof does not generalize the same way.

In one dimension, $[q]=0$ could be leveraged to divide the chain into projectively neutral blocks, where singlets could be formed into a featureless state.
In higher dimensions, we cannot choose every block to be projectively neutral.
However, the screening equation, Eq.~\eqref{eq:screening} ensures that the nonzero charge of a block can be balanced by its bond charges to its neighbors. We first form singlets between these neighboring blocks, and then deal with the remaining spins inside each block.

\begin{theorem}[Sufficiency of {$[q]=0$} for featureless state in higher dimensions.]
\label{thm:LSMOH_d_sufficiency}
    Fix an internal symmetry group $G$.
    If a $G$-symmetric, repetitive, aperiodic crystal $\mathcal{T}$ has $[q]=0$, then there exists a suitable Hamiltonian with a featureless, short-range entangled ground state.
\end{theorem}
\subsection{Local neighborhoods in higher dimensions}
In one dimension, the repeated pattern $P$ determined both boundaries of a block. 
For an analogous local prescription in higher dimensions, let us fix $R$ sufficiently large.
We select a set of sites $\{z_B\}$, which we call the centers of the blocks $\{B\}$, such that
\eq{
\begin{aligned}
|z_B-z_C|&>R
&&\text{for distinct centers $B\ne C$},\\
\min_B|x-z_B|&\le R
&&\text{for every site }x.
\end{aligned}
}
Then, $x$ belongs to the block with the closest center.
This is nothing more than a Voronoi partition of the quasicrystal.
\begin{lemma}[Blocks in higher dimensions]
\label{lemm:d_blocks}
    The above partition can be chosen pattern-equivariantly for any fixed $R$. For sufficiently large $R$, 
    \begin{itemize}
        \item Each block contains all sites strictly within distance $R/2$ of its center, and all its sites are within distance $R$ of its center.
        \item Every occurring physical representation type $t$ appears at least $c_t|B|$ times in each block, where $c_t>0$ is independent of $R$ and $B$.
        \item The number of neighboring blocks (defined in the cellular subdivision Section~\ref{sec:cellular_subdivision} as having sites connected by an edge) is bounded by a constant $N_{\mathrm{nb}}$ independent of $R$.
    \end{itemize}
\end{lemma}
With these properties, we can
coarse-grain the microscopic screening equation into large, locally recognizable regions, and use the abundance of physical spins within each region to realize the required screening with actual singlets.
The third property is unique to higher dimensions because we also need to effectively screen the net charge between each pair of neighboring blocks. While a block may have a very large number of microscopic boundary edges,
Lemma~\ref{lemm:d_blocks} shows the number of representations required does not grow as we make the blocks larger.
The proof of Lemma~\ref{lemm:d_blocks} is in Appendix~\ref{app:proof_blocks_d}.
\subsection{Constructing a featureless ground state}
With $[q]=0$, we have a solution $j_{xy}$ to the screening equation, 
\eq{
q_x=\sum_{y\sim x}j_{xy}.
}
As before, define the projective charge of a block by
\eq{
q_B=\sum_{x\in B}q_x=\sum_{C\sim B}j_{BC},}
where we have 
defined the total bond charge between blocks $B$ and $C$,
\eq{
j_{BC}=\sum_{\substack{x\in B,\ y\in C\\y\sim x}}j_{xy}.
}
\textit{Proof of Theorem~\ref{thm:LSMOH_d_sufficiency} for $G=SO(3)$ and spin-zero and $\frac{1}{2}$ sites.}
We first take $SO(3)$, so that $A=\mathbb Z_2$ and $j_{BC}=0$ or $1$.

If $j_{BC}=1$, we take one half-spin from block $B$ and one from block $C$ and pair them into a singlet. For each block, by Lemma~\ref{lemm:d_blocks} we need to reserve at most $N_{\mathrm{nb}}$ half-spins in order to do this with all its neighbors.
Every sufficiently large block contains more than this number.
We can choose which half-spins to reserve and which neighbors to assign them to using a fixed spatial ordering relative to the block centers.

After forming these singlets, the parity of the remaining half-spins in block $B$ is
\eq{
q_B-\sum_{C\sim B}j_{BC}=0\pmod2,
}
which can be paired into singlets exactly as in Section~\ref{sec:lsmoh_1d}.
Since the block partition and the ordering of their sites are locally determined, the entire singlet covering is pattern-equivariant. 
Additionally, the blocks have bounded diameter $2R$ and neighboring block centers are separated by at most $2R+\ell$, where $\ell$ is the bound on microscopic edge lengths. All the singlets therefore have bounded length.

Let $\mathcal M$ denote this set of disjoint spin pairs. The Hamiltonian
\eq{
H=J\sum_{(x,y)\in\mathcal M}
\left(\bm{S}_x\cdot\bm{S}_y+\frac34\right),
\qquad J>0,
}
projects onto the product of singlets. The uniqueness, gap, and short-range entanglement follow by Theorem \ref{thm:ham_gs_props}. \qed

\begin{figure*}[!htbp]
\centering
\includegraphics[width=0.8\textwidth]{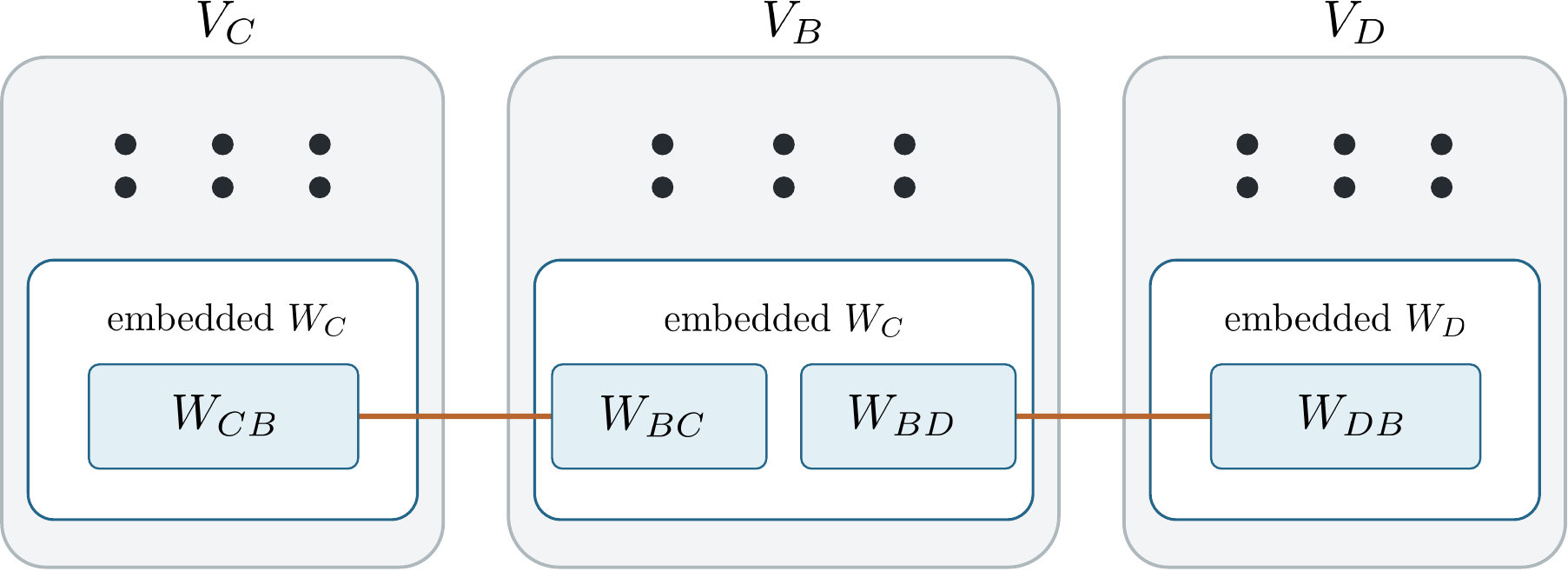}
\caption{The embedding and projection construction of the generalized valence bond states. The orange bonds represent the interblock singlets.}
\label{fig:gvb}
\end{figure*}

The proof for more general $G$ follows the same geometrical construction and is described in Appendix~\ref{app:other_groups_sufficiency_higherd}.
If we allow ancilla degrees of freedom, the generalization is immediate. Appendix~\ref{app:other_groups_sufficiency_higherd} proves the construction for AKLT-type generalized valence bond states as in Section~\ref{subsec:sym_gapped_vac_1d}.
More precisely, a \textit{generalized valence bond state} in higher dimensions is obtained by assigning finite-dimensional representation factors \(W_{BC}\) to bounded-length interblock bonds, placing the two factors associated with each bond in a normalized maximally entangled symmetric state, and embedding the full tensor product of the factors at each block into its physical Hilbert space.
Explicitly, we have the $G$-equivariant isometry
\eq{
\iota_B:W_B=\bigotimes_{C\sim B}W_{BC}\hookrightarrow V_B,
\qquad \iota_B^\dagger\iota_B=\bm 1.
}
and
\eq{
|\Psi\rangle
=
\left(\bigotimes_B\iota_B\right)
\bigotimes_{\{B,C\}}|\Omega_{BC}\rangle,
\label{eq:gvb}}
where \(W_{CB}\) is dual to \(W_{BC}\), and \(|\Omega_{BC}\rangle\) is the normalized invariant identity tensor.
This is shown graphically in Figure~\ref{fig:gvb}.
While the blocking is pattern-equivariant, the bond assignments and embeddings need not be as it is in the above construction for $[q]=0$.
Note that the singlet covering is a special case of the generalized valence bond state.

Conversely, given such pattern-equivariant state, we can define a screening assignment by sending one unit of bond charge for each bond in the cellular subdivision connecting the singlets.
This assignment is pattern-equivariant and adding all such assignments modulo two gives $q_x=\sum_y j_{xy}$. Thus,
$[q]=0\iff$
there is a featureless generalized valence bond ground state.

We remark that, just like in the one-dimensional case after Theorem~\ref{thm:ham_gs_props}, this construction also provides a stable featureless state under sufficiently weak symmetric perturbations $V$ of any fixed interaction range $r_V$. 
To see why, we can regard each singlet pair as a single local Hilbert-space factor, with a unique ground state separated from its triplet by $J$.
Then, we formulate a covering of square boxes over the quasicrystal, assigning each entire singlet pair to the box containing one of its endpoints, selected by a fixed convention.
Combining all pairs in a box gives an effective, finite-dimensional onsite Hamiltonian for each box, from which the same perturbation results of Yarotsky~\cite{yarotsky_jmp_2004,yarotsky_jsp_2005} apply and stability follows.
\section{LSMOH obstructions in higher dimensions}
\label{sec:lsmoh_higher_d_obs}
An important question is whether a featureless state necessitates the vanishing of the obstruction $[q]$ in higher dimensions.
We observe that a nonzero $[q]$ can coexist with a featureless ground state on a given sample, but it still gives very strict constraints on the ground states throughout its hull and on their stability under weak perturbations. 
We consider generalized valence bond states defined by Eq.~\eqref{eq:gvb}.
We first illustrate the obstruction using products of spin-\(\tfrac12\) singlets.

\subsection{\(\Omega\) in higher dimensions}
\label{sec:subsec_lsmoh_higher_d_obs}
Consider a quasicrystal $\mathcal{T}$ with $G=SO(3)$ hosting spin-zero and spin-$\tfrac12$ sites. 
Recall that while $[q]=0$ is equivalent to the existence of a pattern-equivariant covering by bounded singlet clusters,
an arbitrary gapped singlet product need not have such a covering. 

A featureless state of a translation-invariant
Hamiltonian inherits translation invariance.
For a pattern-equivariant Hamiltonian, surprisingly, this is not always true.
For the singlet-product state $\omega$ considered below,
we show that $[q]\ne0$ forces corresponding singlet
probabilities at different locations to differ by a
fixed amount, even when the surrounding atomic
neighborhoods match over arbitrarily large distances.

The key result in one dimension was Lemma~\ref{lemm:cuts_lsmoh}, which enforced if $[q]\ne0$, we could fix a reference cut at $0$ and find arbitrarily accurate repetitions of its atomic neighborhood enclosing nonzero total projective charge,
\eq{
T^{n_j}\xi\longrightarrow\xi,
\qquad Q_\xi(n_j)=Q_*\ne0.}
In higher dimensions, we still have
\eq{
\sum_{x\in D}q_x=\sum_{\substack{x\in D,\,y\notin D}}j_{xy},
}
but matching the atomic neighborhoods near two points does not control the charges along the boundary, which is now an extended object.
While repetitivity guarantees bounded separation between occurrences of a patch in the full space, patches can be arbitrarily far apart along a boundary (a codimension one slice), so there is no immediate generalization of the fixed-reference-cut argument.

We can nevertheless derive a constraint on the ground states throughout the hull $\Omega$.
Suppose that $[q]\ne 0$ and $H_{\mathcal T}$ has a unique symmetric ground state $\omega$ consisting of a product of bounded-length singlets.
By the Section~\ref{sec:lsmoh_higher_d_suff}, its singlet covering cannot be pattern-equivariant, so we can have two sites with arbitrarily large identical atomic neighborhoods, but whose singlet partners occupy different relative positions.
These can be distinguished with the singlet projector $P^{(0)}$.

Since the singlet lengths are bounded and the structure has finite local complexity, there are only finitely many possible relative positions of the partners. We can then choose sequences of states $\omega^{(x_j)}$ and $\omega^{(y_j)}$ with increasingly large matching neighborhoods such that the same translated $P^{(0)}$ distinguishes the two states at every $j$. From the compactness of the continuous hull $\Omega$, we have
\eq{\label{eq:subsequence_omega}
\begin{aligned}
\mathcal T-x_j&\longrightarrow\mathcal T',&
\omega^{(x_j)}&\longrightarrow\omega_+,\\
\mathcal T-y_j&\longrightarrow\mathcal T',&
\omega^{(y_j)}&\longrightarrow\omega_-,
\end{aligned}
\qquad \omega_+\ne\omega_-,
}
where $\mathcal{T}-x$ denotes the translated tiling $\mathcal{T}$ with origin $x$. 
However, both $\omega_{\pm}$ are ground states for $H_{\mathcal{T}'}$ as the gap inequality (Eq.~\eqref{eq:gap_inequal}) passes to both limits by similar arguments to \ref{lemm:omega_H}, so $\mathcal{T}'\ne\mathcal{T}$.
Compactness guarantees this process converges to some member of the hull $\mathcal{T}'\in \Omega$; in one dimension, that member was always the original tiling, $\mathcal{T}$.

The argument generalizes to general symmetry groups (see Appendix~\ref{app:other_groups_hull_limit}).
For its application to generalized valence bond states,
with projective bond classes replacing the identities of physical singlet partners, we can write \(j_{BC}=[W_{BC}]\), so
\eq{
q_B=\sum_{C\sim B}j_{BC},
\qquad j_{CB}=-j_{BC}.
}
Although the factorization of $W_{BC}$ is not unique, these classes are intrinsic to the physical state. 
Thus, if sufficiently large matching neighborhoods always had arbitrarily close local states,
their bond classes would agree and give a pattern-equivariant screening assignment (see Appendix~\ref{app:gvb_extension}). When \([q]\ne0\), this is impossible. The same compactness argument therefore produces two distinct ground states of a common limiting Hamiltonian.

Combining the above with Section~\ref{sec:lsmoh_higher_d_suff}'s results, we obtain the following two theorems:
\begin{theorem}[LSMOH obstruction for $\Omega$ in higher dimension]
\label{thm:lsmoh_hull}
    If a suitable Hamiltonian has a symmetric generalized valence bond ground state on $\mathcal{T}$ and $[q]\ne0$, the same Hamiltonian must have nonunique ground states on some member of the continuous hull of $\mathcal{T}$.
\end{theorem}
\begin{theorem}[Hull-wide symmetric gappability in higher dimensions]
\label{thm:lsmoh_hull_gappability}
    $[q]=0$ if and only if there exists a pattern-equivariant Hamiltonian realizing a generalized valence bond featureless ground state
    throughout the hull $\Omega$.
   Furthermore, if $[q]=0$, this state is short-range entangled.
\end{theorem}
Notably, Theorem~\ref{thm:lsmoh_hull} is weaker than the one-dimensional theorem, which is able to exclude a featureless ground state even on a single sample.
We remark the featureless state in Theorem~\ref{thm:lsmoh_hull_gappability} is precisely the construction in Section~\ref{sec:lsmoh_higher_d_suff}, in which physical blocks contain representation factors forming singlets with neighboring blocks.
Thus, for general $G$, $[q]=0$ guarantees a featureless short-range entangled ground state throughout the hull.

\subsection{A featureless ground state with $[q]\ne 0$}
We now exhibit how a pattern-equivariant Hamiltonian can select a singlet covering that is not itself pattern-equivariant.
Consider an open chain of \(2L\) spin-\(\tfrac12\) moments with Hamiltonian
\eq{
H_{2L}=J\left(
\sum_{j=1}^{2L-2}P^{(3/2)}_{j,j+1,j+2}
+
P^{(1)}_{1,2}
\right),
\quad J>0,
\label{eq:ham_pinned_mj}
}

where the first term is the Majumdar–Ghosh Hamiltonian \cite{majumdar_jmp_1969,majumdar_jmp2_1969} in its projector form, and the second penalizes a triplet on the first bond. The bulk terms allow two choices of dimerization:
\eq{
\begin{aligned}
\text{A:}\quad&
\underbrace{\bullet\!-\!\bullet}\,
\underbrace{\bullet\!-\!\bullet}\,
\underbrace{\bullet\!-\!\bullet}\,
\underbrace{\bullet\!-\!\bullet}
\\[6pt]
\text{B:}\quad&
\bullet\quad
\underbrace{\bullet\!-\!\bullet}\,
\underbrace{\bullet\!-\!\bullet}\,
\underbrace{\bullet\!-\!\bullet}
\quad\bullet
\end{aligned}
}
Although the dimerization throughout the chain is determined by an interaction at its endpoint, the ground state consists entirely of short singlets and remains gapped independently of the length of the chain.
\begin{lemma}\label{lemm:ham_pinned_mj}
    The Majumdar-Ghosh Hamiltonian with a boundary triplet coupling has a unique ground state with a uniform gap.
\end{lemma}
The proof of Lemma~\ref{lemm:ham_pinned_mj} is in Appendix~\ref{app:ham_pinned_mj}.
\begin{figure}[tbp]
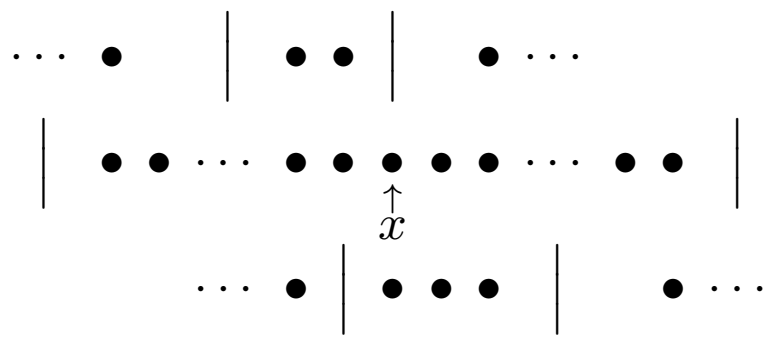

    \centering
    \resizebox{0.3\textwidth}{!}{\setlength{\arraycolsep}{2pt}
    $
    \begin{array}{ccccccccccccc}
    \cdots&\bullet&&\Big|&\bullet&\bullet&\Big|
    &&\bullet&\cdots&&&
    \\[6pt]
    \Big|&\bullet&\bullet&\cdots&
    \bullet&\bullet&
    \underset{\substack{\uparrow\\[0pt]\displaystyle{x}}}{\bullet}&
    \bullet&\bullet&\cdots&\bullet&\bullet&\Big|
    \\[6pt]
    &&&\cdots&\bullet&\Big|&\bullet&\bullet&\bullet&\Big|
    &&\bullet&\cdots
    \end{array}
    $
    }
    \caption{
    Schematic illustration of the distinction between
    spatial repetitivity in two dimensions and recurrence
    along one dimension (along an individual chain).
    Vertical bars denote the chosen pattern-equivariant
    endpoints of chains realizing $H_{2L}$ (Eq.~\ref{eq:ham_pinned_mj}), and there are no interchain interactions.
    Although the endpoint neighborhoods occur close to
    site $x$ in the plane, the endpoints of the chain
    containing $x$ can be arbitrarily far away as
    spatial repetitivity does not uniformly bound chain lengths.
    }
    \label{fig:transverse_repetitivity}
\end{figure}
If we suppose now that a repetitive crystal admits a pattern-equivariant prescription for organizing its half-spins into disjoint chains, each containing a finite even number of spins, then placing $H_{2L}$ on each chain gives a pattern-equivariant finite-range Hamiltonian with
a featureless ground state of bounded-length singlets.
If the chain lengths are uniformly bounded, the singlet covering is pattern-equivariant, as one can determine the singlet partner of each spin by going to the chain endpoint. 

In two dimensions, however, repetitivity only requires that the atomic pattern specifying the endpoints of consecutive chains recur with bounded separation in the plane, not along each individual chain. Arbitrarily long finite chains are therefore compatible with repetitivity, as seen in Figure~\ref{fig:transverse_repetitivity}, in which case putting $H_{2L}$ on each chain gives a ground state that is unique, symmetric, gapped, and composed entirely of bounded length singlets, even if $[q]\ne 0$.
Moreover, in a limiting member of the hull, such chains can become infinite and lose their pinning endpoints, allowing both dimerizations as ground states.
In forthcoming work \cite{yunchao_toappear}, we will present a concrete example of a featureless state with $[q]\ne0$ in the two dimensional Ammann-Beenker tiling.

\subsection{Stability of featureless generalized valence bond states}
\label{sec:gvb_stability}
Despite the possible realization of a featureless state for $[q]\ne 0$ in terms of these generalized valence bond states, we show such states are fine-tuned and not generally stable phases of matter.

We first illustrate this instability for the singlet covering, considering the two limiting singlet states $\omega_+$ and $\omega_-$ obtained in Section~\ref{sec:subsec_lsmoh_higher_d_obs}, Eq.~\eqref{eq:subsequence_omega}. 
For a suitably chosen bond, we have $\omega_+(P^{(0)}_{xy})\ne\omega_-(P^{(0)}_{xy})$, while both states are ground states of the same Hamiltonian $H_{\mathcal T'}$. 
We can favor $\omega_-$ by adding a small antiferromagnetic exchange to every pair forming a singlet in that state,
\eq{
H_{\mathcal T'}+t\sum_{\substack{(x,y)\text{ singlet pairs}\\\text{in }\omega_-}}(1-P^{(0)}_{xy}),\label{eq:h_weak_perturb}
}
The added energy vanishes in $\omega_-$, and it can be shown that for any $t>0$, $\omega_-$ is the unique ground state (See Appendix~\ref{app:ht_ground}).

To perturb the original sample $\mathcal{T}$ in the same way, 
recall the sequence of positions $x_j$
for which $\mathcal T-x_j\to\mathcal T'$ and
$\omega^{(x_j)}\to\omega_+$.

For fixed $t>0$, copy the interaction $t$
onto an increasingly large matching neighborhood around
$x_j$. Denote this finite-support perturbation by $V_{t,j}$
and a ground state of $H_{\mathcal T}+V_{t,j}$ by
$\omega_{t,j}$.
Upon recentering to $x_j$, the perturbed Hamiltonian
converges locally to Eq.~\eqref{eq:h_weak_perturb}.
Since Eq.~\eqref{eq:h_weak_perturb} on $\mathcal T'$ has a unique ground state $\omega_-$,
every local limit of $\omega_{t,j}^{(x_j)}$ must equal
$\omega_-$. Thus,
\begin{equation}
    \omega^{(x_j)}\longrightarrow\omega_+,
    \qquad
    \omega_{t,j}^{(x_j)}\longrightarrow\omega_-
\end{equation}
by Lemma~\ref{lemm:omega_H}.

In particular, for a sufficiently large region, the change in the singlet probability on our chosen bond approaches
\eq{
\left|\omega_-(P^{(0)}_{xy})-\omega_+(P^{(0)}_{xy})\right|>0,
\label{eq:cluster_finite_response} 
}
independent of $t$.
The site where the change occurs and the size of the perturbed region may depend on $t$, but the lengths and strengths of the added exchanges are uniformly bounded, which means this perturbation is genuinely weak in the sense of the norm in Eq.~\ref{eq:norm_interaction},
\eq{\|V\|_{\rm loc}=\sup_{x\in\Lambda_{\mathcal T}}\sum_{Z\ni x}\|V_Z\|.} 
The perturbation can also be made pattern-equivariant by copying the exchange to every occurrence of the chosen atomic neighborhood, in a way that none of the copies overlap.
These arguments hold for generalized valence bond states as well, as is shown in
Appendix~\ref{app:gvb_extension}.
Therefore, we have
\eq{
\underbrace{\left|
\omega_{t,j}(O_{x_j})-\omega(O_{x_j})
\right|}_{\text{Response on the original sample }\mathcal{T}}
\xrightarrow{j\to\infty}
\underbrace{\left|
\omega_-(O)-\omega_+(O)
\right|}_{\delta>0}.
}

Such a physical response is unusual for a gapped magnet.
In fact, in a stable featureless phase, adiabaticity ordinarily bounds the response of a local observable $O$ to a weak perturbation $V=\sum_Z V_Z$ by
\eq{
\left|\omega_{H+V}(O)-\omega_H(O)\right|
\le C_O\|V\|_{\rm loc}
\label{eq:cluster_response_bound}
}
where $C_O$ is independent of the volume of the perturbed region and the location of the observable. 
Although the finite local response holds for pattern-equivariant perturbations, 
we prove this stability condition in Appendix~\ref{app:adiabatic} by allowing finite support perturbations, which allows us to use the standard techniques from spectral theory.
Eq.~\eqref{eq:cluster_finite_response} contradicts this bound as $t\to0$. 

Thus, when $[q]\ne0$, there cannot be a
neighborhood of the original Hamiltonian in which ground-state
uniqueness and a common positive gap persist under all sufficiently
weak symmetric perturbations.

Conversely, when $[q]=0$, we can use the pattern-equivariant generalized
valence bond and stable parent Hamiltonian introduced in
Section~\ref{sec:lsmoh_higher_d_suff} (For general groups $G$, refer to
Appendix~\ref{app:other_groups_sufficiency_higherd}).
We thus obtain the following theorem:

\begin{theorem}[LSMOH obstruction to stability]
\label{thm:lsmoh_cluster_stability}
\phantom{.}
\begin{itemize}
    \item If $[q]\ne0$, a featureless generalized valence bond ground state cannot be stable under all sufficiently weak symmetric perturbations of fixed finite physical range.

    \item A stable featureless generalized valence bond ground state exists if
    and only if $[q]=0$.
\end{itemize}

Stability means that, for each fixed finite physical
interaction range, all sufficiently weak symmetric
perturbations, including position-dependent ones, preserve the ground state uniqueness and common positive gap.
The generalized valence bond form of the ground state is required only at the unperturbed Hamiltonian.
\end{theorem}

Therefore, $[q]=0$ guarantees a featureless short-range entangled ground state throughout the hull for general $G$.
Furthermore, the ground state can be a particularly simple product state of singlet clusters (analogous to the singlet covering in one dimension) exactly when all the projective charges can be screened by the physical spins.
Then, the charge carried by any collection of spins must belong to the subgroup of physical spins
\eq{
A_{\mathrm{phys}}
=
\langle q_x:x\in\Lambda_{\mathcal T}\rangle
\subseteq A.
}
We can then define the refined obstruction
\eq{
[q]_{\mathrm{phys}}\in
\check H^d(\Omega;A_{\mathrm{phys}}).
}
If $[q]_{\mathrm{phys}}=0$, then a stable featureless \textit{bounded singlet cluster }ground state exists.\footnote{The qualifications are necessary as the inclusion \(A_{\mathrm{phys}}\hookrightarrow A\) induces the map
\eq{
\check H^d(\Omega;A_{\mathrm{phys}})
\longrightarrow
\check H^d(\Omega;A),} so
$[q]=0$ does not imply $[q]_{\mathrm{phys}}=0$.} 
In particular, when $A_{\mathrm{phys}}=A$, then \eq{[q]=0\iff\exists\text{ stable, singlet cluster ground state,}} as is the case for magnets consisting of only spin-zero and spin-$\tfrac12$
    sites.
\subsection{Extensions to short-range entangled states}
Though we do not have a rigorous proof, we expect that the obstruction to hull-wide uniqueness established in Theorem~\ref{thm:lsmoh_hull} extends beyond generalized valence bond states to general symmetric short-range entangled ground states.
Physically, the microscopic projective charges in such a state should be screenable by the entanglement between nearby regions.
If the ground state is unique throughout the hull, its local quantum properties vary continuously with the atomic structure, as follows from Lemma~\ref{lemm:omega_H}, so 
we expect that, upon coarse graining, the projective charges carried by the entanglement degrees of freedom can be assigned in a pattern-equivariant manner.
This would require $[q]=0$, which is a contradiction. 
Establishing rigorously such a local description of the projective charges for an arbitrary SRE state, including states in nontrivial symmetry-protected topological phases, remains an open problem.

We similarly expect that the instability of featureless states with $[q]\ne0$ is not restricted to generalized valence bond states.
Suppose that a more general SRE ground state gives rise to two distinct symmetric ground states on a limiting member of the hull. 
The weak interactions used to select one of these states should have an analogue even when the state does not factorize into physical clusters, and 
these terms can be made symmetric by averaging over the internal symmetry, without requiring the preparation itself to preserve the symmetry. 
Provided the engineered interactions retain sufficient locality, the instability mechanism of the previous subsection should extend to these states, so we therefore conjecture that $[q]\ne0$ precludes a stable featureless SRE realization, even when an individual featureless SRE ground state exists.\footnote{
Note this does not preclude stable phases with intrinsic topological order, which may instead accommodate the LSMOH obstruction through fractionalized excitations.}

\section{Outlook}
\label{sec:conclusion}
In this work, 
we have developed a microscopic LSMOH framework in which the distribution of projective symmetry representations is constrained by repetitive atomic neighborhoods rather than by a primitive unit cell, through
the obstruction class
\eq{[q]\in\check H^d(\Omega;H^2(G,U(1))).}
Our work shows that the absence of translational symmetry does not remove LSMOH constraints, but actually makes their structure even richer, through the interactions of $[q]$ with the hull $\Omega$.
While the anomaly can forbid a featureless state on any particular quasicrystalline sample in one dimension, the strongest statements one can make in higher dimensions concern the entire quasicrystalline hull.

We highlight that in all dimensions, $[q]=0$ allows us to construct a featureless state that requires no ancilla physical degrees of freedom.
Key to this construction is the ability to take larger and larger pattern-equivariant neighborhoods that are guaranteed to enclose enough physical degrees of freedom to form symmetric singlets.

The example exhibited by Theorem~\ref{thm:counterexample} also reveals the microscopic nature of quasicrystalline anomalies.
Namely, redistributing particles among local neighborhoods, without changing the lattice sites or mean moment density, can change whether a featureless state is possible. 
Therefore, the hull $\Omega$ can retain projective-charge classes outside the sector
parametrized by phonon and phason excitations, so our work complements the quasicrystalline filling constraints of Ref.~\cite{else_prx_2021}.

In higher dimensions, the strongest results concern the existence of featureless states throughout the hull $\Omega$ when $[q]=0$, while for the class of generalized valence bond states we consider, the obstruction rules out a stable featureless realization when $[q]\ne0$.
The underlying mechanism is that increasingly large matching atomic neighborhoods can support locally distinguishable limiting ground states.
This construction is inherently fragile, as weak interactions can favor one of the limiting ground states and produce a finite local response incompatible with a featureless phase.
We explore this concretely in forthcoming work \cite{yunchao_toappear}, and we mention that recent work on stable gaps in periodic Hamiltonians \cite{li_arxiv_2026} may be applicable to anomalous quasicrystalline systems.

Several directions follow. Extending rigorously the higher-dimensional obstruction from exact generalized valence bond states to arbitrary symmetric short-range entangled ground states requires a local description of the projective charges carried.
While this description is available in one dimension through the entanglement cut index, it is unclear how to formulate it in higher dimensions.
It is also important to determine how a nonzero obstruction can be accommodated by intrinsically topologically ordered phases, gapless states, or states with even higher form symmetries \cite{gaiotto_jhep_2015,kobayashi_prb_2019}.
Moreover, our work has focused on kinematic and nonperturbative obstructions. While we have constructed concrete Hamiltonians, there is still much to explore regarding the dynamical implications of the LSMOH anomalies. For example, how do gapless excitations behave in higher dimensions? Are there more general constraints on spectral flow and adiabatic preparation? This is especially nontrivial as we have seen that anomalies in higher dimension quasicrystals can realize systems that are, in a sense, inherently fine-tuned.

Lastly, quasicrystals represent a relatively unexplored frontier in the field of quantum matter. It is even unclear how to fully generalize familiar systems such as the Landau Fermi liquid to quasicrystals, much less more modern phenomena such as symmetry fractionalization and emergent criticality.
We anticipate that the systematic exploration of these possibilities will offer not only a broader understanding of quasicrystalline matter, but also new organizing principles governing quantum matter more generally.

\vspace{0.7em}
\textit{Note added:} During the preparation of this manuscript, we became aware of an independent related work \cite{liu_arxiv_2026} on LSMOH constraints
in one-dimensional aperiodic systems with $U(1)$ symmetry. Although the exact formulations and assumptions differ, we obtain the same geometric criterion for quasicrystalline spin-$\frac{1}{2}$ chains.

\section*{Acknowledgments} 
Many thanks to Liujun Zou and Debanjan Chowdhury for useful discussions.
This work is supported by a grant from the Department of Energy (DE-SC0026112) under the Early Career Research Program awarded to Prof. Debanjan Chowdhury.
The author acknowledges the use of AI tools (ChatGPT) to aid in the manuscript writing and proofs.

\appendix
\section{Defining the quasicrystalline lattice and hull}
\label{app:setup}
Recall from the main text that we defined \(\mathcal T\) to be a fixed decorated tiling of \(\mathbb R^d\), with \(\Lambda_{\mathcal T}\) its set of sites. 
We work in a fixed laboratory frame and compare neighborhoods by translations. Consequently, an interaction may distinguish different bond directions. We do not impose any spatial rotation or reflection symmetry. 
Moreover,
we assume that the sites are uniformly discrete and relatively dense (forming a Delone set in $\mathbb{R}^d$ \cite{lagarias_book_2003}), which rules out arbitrarily crowded regions and arbitrarily large holes in the underlying repetitive structure.

For a site \(x\), we define
\eq{
\mathcal N_R(\mathcal T,x)
=
(\mathcal T-x)\big|_{B_R(0)}}
as its radius-\(R\) atomic neighborhood, translated so that \(x\) is at the origin. This neighborhood includes all the data of $\mathcal{T}$.
We will assume that for every finite \(R\), there are only finitely many possible neighborhoods \(\mathcal N_R(\mathcal T,x)\). 
Thus, at any fixed spatial resolution, the quasicrystal presents only finitely many distinct local environments.

Lastly, we also define repetitivity, which states that every finite neighborhood that occurs in the sample occurs throughout it with bounded separation. 
More precisely, for each allowed finite patch \(P\), there is a length \(L_P<\infty\) such that every ball of radius \(L_P\) contains an occurrence of \(P\). In practice, \(L_P\) may depend strongly on \(P\).
Repetitivity is much stronger than the geometric statement that a patch occurs infinitely often, as it prevents arbitrarily large regions from avoiding a particular allowed local environment.

To organize all the possible local environments, we introduce the continuous hull \cite{baake_book_2013}
\eq{
\Omega
=
\overline{
\left\{
\mathcal T-a:\ a\in\mathbb R^d
\right\}
},}
where the closure means we also regard limits of translations of repetitive structures to be part of $\Omega$.

Importantly, the
conditions on \(\mathcal{N}_R\) ensures $\Omega$ is compact, while repetitivity ensures that every \(\Omega\) member has the same collection of finite patches. 
To see the latter statement, consider a patch \(P\) with repetition length \(L_P\). 
Every translated sample contains \(P\) within distance \(L_P\) of the origin, so
when a sequence of translated samples converges on increasingly large balls, an occurrence of \(P\) remains in the limiting structure. Conversely, every \(P\) in a hull member occurs in the original sample by definition.

\section{The symbolic hull, continuous hull, and pattern-equivariant cohomology}
\label{app:hull}
\subsection{The symbolic hull}
To motivate the mathematical construction of the symbolic hull $X$ \cite{sadun_book_2008,baake_book_2013}, let us take the Fibonacci chain \cite{baake_ijc_2004,jagannathan_rmp_2021} as an example (the generalizations to higher dimension is straightforward), whose entire structure can be represented by a bi-infinite sequence
\eq{
\xi=(\ldots,\xi_{-2},\xi_{-1}
\mid\xi_0,\xi_1,\xi_2,\ldots),}
as in the main text.
The vertical bar denotes the reference cut, immediately before site \(0\).
Concretely, the Fibonacci chain pattern can be generated by the substitution rule
\eq{
L\longmapsto LS,
\qquad
S\longmapsto L,}
whose successive applications lead to
\eq{
\begin{aligned}
L&\longmapsto LS\\
&\longmapsto LSL\\
&\longmapsto LSLLS\\
&\longmapsto LSLLSLSL\\
&\longmapsto\cdots.
\end{aligned}
}
We consider a bi-infinite Fibonacci chain containing these patterns.
If we imagine an observer moving along the chain, inspecting the neighborhood around different cuts, although the physical chain remains unchanged, its description relative to the observer changes.
This motivates the definition of the shift operator \(T\) by
\eq{
(T\xi)_n=\xi_{n+1}.
}
By moving the reference cut to every possible position, we obtain the translation orbit of $\xi$,
\eq{
\mathcal O_\xi
=
\{T^n\xi:n\in\mathbb Z\},
}
which is infinite if and only if the chain is aperiodic.
In a metric where two configurations are close if they agree in a neighborhood around the reference cut, we define a convergent sequence by the local topology
\eq{
x^{(j)}\longrightarrow x
}
if and only if every fixed finite neighborhood of $x^{(j)}$
eventually agrees with that of $x$. 
This choice is particularly suitable for studying local Hamiltonians, as an interaction term supported near the reference cut cannot distinguish two structures that agree over a sufficiently large neighborhood. The symbolic hull $X$ as defined in Eq.~\eqref{eq:symbolic_hull} is simply the closure of \(O_{\xi}\).
One can see $X$ is compact and by repetitivity, \({O}_{\xi}\) is dense in $X$ for any $\xi\in X$.
\subsubsection{Symbolic hull for the Fibonacci chain}
\label{app:hull_fib}
For the Fibonacci chain, taking the closure produces something nontrivial.
Using equivalent construction of the Fibonacci chain, where for
\eq{
\alpha=\frac{\sqrt5-1}{2}=\frac{1}{\varphi}}
and a phase \(t\in\mathbb R/\mathbb Z\), we can define
\eq{
x_n(t)
=
\lfloor t+(n+1)\alpha\rfloor
-
\lfloor t+n\alpha\rfloor,
}
where \(1\) represents $L$ and \(0\) represents $S$.
Moving one site along the chain corresponds to advancing the phase:
\eq{
Tx(t)=x(t+\alpha).
}
Starting from a fixed phase \(t_0\), the translation orbit therefore samples the phases \(t_n=t_0+n\alpha\pmod1\).
As \(\alpha\) is irrational, these phases are dense on the circle.
However, the map from phases to atomic configurations is discontinuous at \(t=0\); approaching from opposite sides, the two limits satisfy
\eq{
\begin{aligned}
(x_{-1}(0^+),x_0(0^+))&=(1,0),\\
(x_{-1}(0^-),x_0(0^-))&=(0,1).
\end{aligned}}
All other symbols agree between these two limiting configurations.
Thus the two limiting structures differ by a local rearrangement,
\eq{
SL\quad\longleftrightarrow\quad LS.
}
A generic Fibonacci chain never visits the phase \(t=0\) exactly. Nevertheless, its translation orbit approaches this phase from both sides. Both limiting configurations must therefore be included in the symbolic hull $X$.
The same phenomenon occurs at every phase in the rotation orbit of the encoding discontinuity.
Therefore, the Fibonacci symbolic hull is not simply parametrized the phase circle. Certain points of that circle must be split into two distinct configurations to retain the microscopic atomic information. To be precise,for \(\mathcal D=\{n\alpha\bmod1:n\in\mathbb Z\}\), the actual symbolic hull of the Fibonacci chain is 
\eq{ X_{\mathrm{Fib}} = S^1\text{ split at every point of }\mathcal D. }
\subsection{The continuous hull}
Let \(\mathcal T\) denote the geometric tiling associated with \(\xi\). If we now allow the observer to move continuously along the physical chain, we obtain the continuous hull
\eq{
\Omega
=
\overline{\{\mathcal T-r:r\in\mathbb R\}},
}
where \(\mathcal T-r\) denotes the tiling translated so that the observer is now located at physical position \(r\).
The local topology \cite{sadun_ergodic_2007} is defined in that two structures are close if, after a small translation,
they agree exactly on a large neighborhood of the origin.
The symbolic hull \(X\subset\Omega\) can be regarded as configurations for which the origin lies exactly on a designated cut between adjacent tiles.

Suppose first that the tiles all have unit length. An element of the continuous hull can then be represented by a pair
\eq{
(x,s),\qquad x\in X,\quad 0\le s\le1.}

Here \(x\) specifies the symbolic configuration, while \(s\) specifies how far the observation point has moved from the reference cut toward the next cut.
from \((x,1)\sim(Tx,0),\)
we find
\eq{
\Omega\simeq
\frac{X\times[0,1]}
{(x,1)\sim(Tx,0)},
\label{eq:suspension}
}
which is the suspension of \((X,T)\). From the properties of the suspension and $X$, $\Omega$ is compact. For a periodic chain, $\Omega= S^1$, and
$[q]=0\iff q_{\mathrm{unit\;cell}}=0$ is the mathematical statement that $
\check H^1(S^1;A)=A$.
While in one dimension, one can formulate everything easily in terms of $X$, for higher dimensional quasicrystals such as the Ammann-Beenker or Penrose tilings, there is no obvious natural choice of site-to-site shifts acting on its vertex-centered configurations. $\Omega$ then is the natural structure used to describe the quasicrystal along with its local limits.
\section{Appendices for Section~\ref{sec:lsmoh_1d}}
\subsection{Proofs of Lemmas~\ref{lemm:cuts_lsmoh} and \ref{lemm:omega_H}}
\label{app:lemma_lsmoh_proofs}

\textit{Proof of Lemma~\ref{lemm:cuts_lsmoh}.}
Suppose for contradiction there existed a finite radius $R$ such that every occurrence of the radius-$R$ neighborhood of cut $0$ satisfies
\begin{equation}
    Q_{\xi}(n)=0.
\end{equation}
Denote this particular neighborhood by a patch \(P\) wherever it occurs, and denote its occurrences by
\eq{
\cdots<m_{-1}<m_0=0<m_1<m_2<\cdots.
}
By assumption, $Q_\xi(m_i)=0$
for every \(i\).

Consequently, the charge between any two consecutive markers is
\begin{align}
\sum_{k=m_i}^{m_{i+1}-1}q_k
&=
Q_\xi(m_{i+1})-Q_\xi(m_i)=0
\end{align}
We have therefore partitioned the chain into neutral blocks:
\eq{
\cdots
\overset{P}{\Big|}_{m_i}
\underbrace{\; q_{m_i},\ldots,q_{m_{i+1}-1}\;}_{q_{B_i}=0}
\overset{P}{\Big|}_{m_{i+1}}
\underbrace{\; q_{m_{i+1}}\cdots\quad q_{m_{i+2}-1}}_{q_{B_{i+1}}=0}
\overset{P}{\Big|}
\cdots
}
Repetitivity guarantees a finite upper bound on the separation between consecutive markers. We can therefore construct a pattern-equivariant cut-charge assignment,
\eq{
b_n=\sum_{k=m_i}^{n-1}q_k,
\qquad
m_i\le n<m_{i+1},
}
exactly as in Eq.~\eqref{eq:partial_cumulative_q}.

This satisfies \(b_{n+1}-b_n=q_n\)
which implies \([q]=0\), contradicting the assumption.
Thus, when \([q]\ne0\), matching neighborhoods enclosing nonzero charge must exist at arbitrarily large inspection radii, even when one of the cuts is fixed.

Furthermore, because \(A\) is finite, we can pass to a subsequence for which the accumulated charge is fixed:
\eq{
T^{n_j}\xi\longrightarrow\xi,
\qquad
Q_\xi(n_j)=Q_*\ne0.
}
This result is the replacement for translation by one primitive unit cell in the conventional LSM theorem. \qed

For a periodic chain of period \(p\), the reference environment is reproduced exactly by translation through \(p\) sites, and the corresponding accumulated charge is simply
\(Q_\xi(p)=\sum_{k=0}^{p-1}q_k\).
For an aperiodic chain, we instead must compare neighborhoods that match over increasingly large intervals.

\textit{Proof of Lemma~\ref{lemm:omega_H}.}
Recall that an infinite-volume state \(\omega\) is a ground state by definition if
\begin{equation}
\omega\left(O^\dagger[H_\xi,O]\right)\ge0
\end{equation}
for every finite-support observable \(O\).
Since \(\omega^{(n_j)}\) is a ground state of \(H_{T^{n_j}\xi}\), we have
\eq{
\omega^{(n_j)}
\left(O^\dagger[H_{T^{n_j}\xi},O]\right)\ge0.
\label{eq:omega_n_ge}
}
by definition.
Now although the Hamiltonian is an infinite sum, its commutator with \(O\) involves only interaction terms that intersect the support of \(O\):
\eq{
[H_\xi,O]
=
\sum_{Z:\,Z\cap\operatorname{supp}O\ne\varnothing}
[h_Z(\xi),O].
}
Because the interaction range and inspection radius are finite, this commutator is completely determined by an atomic neighborhood of finite size.
For sufficiently large \(j\), this neighborhood agrees in the two configurations. Hence
\eq{
    [H_{T^{n_j}\xi},O]=[H_\xi,O].}

Eq.~\eqref{eq:omega_n_ge} therefore becomes $\omega^{(n_j)}
\left(O^\dagger[H_\xi,O]\right)\ge0$.
Now taking a subsequence along which all finite-region reduced density matrices converge,\footnote{Such a subsequence exists because the local Hilbert spaces are finite dimensional.}
denote the limit state by \(\widetilde\omega\).
We can then write
\eq{
\widetilde\omega
\left(O^\dagger[H_\xi,O]\right)\ge0.}
Therefore, \(\widetilde\omega\) is a ground state of the original Hamiltonian \(H_\xi\).

By uniqueness,
\eq{
\widetilde\omega=\omega.
}
Since every convergent subsequence has the same limit, Lemma~\ref{lemm:omega_H} follows.\qed
\subsection{Necessity of \([q] = 0\) for general groups}
\label{app:other_groups_necessity}
\subsubsection{Extension to connected groups}
The $SO(3)$ argument generalizes to compact connected semisimple groups, as the two twist signs are replaced by a finite set of phases.
We outline the construction for $G=PSU(N)=SU(N)/\mathbb{Z}_N$ \cite{su_prl_2024}, in which case the site charges are valued in $A=\mathbb{Z}_N$.
Let \(\zeta=e^{2\pi i/N}\) and
introduce \(N\) traceless Hermitian generators in the defining representation of \(SU(N)\)
\eq{
Y_a=\frac1N\bm1-|a\rangle\langle a|,
\qquad a=1,\ldots,N,}
which satisfy the relations
\eq{
[Y_a,Y_b]=0,
\qquad
\sum_{a=1}^NY_a=0,
\qquad
e^{2\pi iY_a}=\zeta\bm1.
\label{eq:psun_comm}}
Using the corresponding generator \(Y_{a,n}\) in the physical representation at site \(n\), define the twist operator
\eq{
U^{(a)}_{n,L}
=
\exp\left[
\frac{2\pi i}{L}
\sum_{j=0}^{L-1}(L-j)Y_{a,n+j}
\right]}
Since the generators \(Y_a\) are related by a common symmetry rotation, all twist expectations are equal
\eq{
\omega(U^{(a)}_{n,L})=z_n.}
The gap inequality in Eq.~\eqref{eq:gap_inequal} yields 
\eq{
1-|z_n|^2\le\frac{K}{L\Delta}.}

Writing \(|\Psi\rangle\) for the ground-state vector, we have
\eq{\left\|
(U^{(a)}_{n,L}-z_n)|\Psi\rangle
\right\|
=
\sqrt{1-|z_n|^2}.}
Expanding the difference $U^{(1)}_{n,L}\cdots U^{(N)}_{n,L}-z_n^N$
one factor at a time, and applying the above, we obtain
\eq{
|1-z_n^N|
\le
N\sqrt{1-|z_n|^2}
\le
N\sqrt{\frac{K}{L\Delta}}.
}
For sufficiently large \(L\), \(z_n\) must therefore lie in a small neighborhood of one of the \(N\)th roots of unity.
We choose these neighborhoods to be mutually disjoint.
Denoting the root associated with \(z_n\) by \(\zeta^{r_n}\),
we introduce the displaced twists as we did for $SO(3)$
\eq{
W^{(a)}_{n,L}(t)
=
U^{(a)}_{n,L}
\exp\left[
\frac{2\pi it}{L}
\sum_{j=1}^{L}Y_{a,n+j}
\right].}
The corresponding endpoint relation is
\eq{
W^{(a)}_{n,L}(1)
=
\zeta^{q_n}U^{(a)}_{n+1,L}.}
The energy and root-separation estimates hold throughout the interpolation from $t=0$ to $t=1$. Consequently, the associated root cannot change during the interpolation, and we have
\eq{\zeta^{r_n}=\zeta^{q_n+r_{n+1}}\implies r_{n+1}-r_n=-q_n\pmod N.}
With a twist index defined $a_n^{\mathrm{tw}}=-r_n$, we recover
\eq{
a_{n+1}^{\mathrm{tw}}-a_n^{\mathrm{tw}}=q_n,
}
from which the rest of the proof is identical to the 
\(SO(3)\) case. 
Matching neighborhoods enclosing a fixed nonzero charge \(Q_*\) must have different twist indices, whereas ground-state uniqueness requires their finite-support twist expectations to converge to the same value.
This proves necessity for \(PSU(N)\).
\subsubsection{Compact connected semisimple groups}
Let \(G\) be a compact connected semisimple group \cite{hall_book_2015}, and let \(\widetilde G\) be its simply connected covering group.
In terms of the central subgroup $K_G=\ker(\widetilde G\to G)$,
the projective representation classes of \(G\) are given by
\eq{
A\cong\operatorname{Hom}(K_G,U(1)).}
A site charge \(q_n\) therefore determines a central character \(\chi_{q_n}\in U(1)\)
for every \(k\in K_G\).
A nonzero accumulated charge \(Q\in A\) means that there exists at least one central element \(k\) satisfying
\eq{
\chi_Q(k)\ne1.
}
It is therefore sufficient to construct a twist associated with each central element needed to distinguish the characters of \(K_G\).
Choose \(k\in K_G\). Since \(k\) belongs to a maximal torus, there exists a Hermitian generator \(Y\) in the corresponding Cartan subalgebra such that
\(
e^{2\pi iY}=k.\)
Let
\(
Y_1,\ldots,Y_M
\)
be the distinct generators in the Weyl orbit of \(Y\).
The Weyl group acts on the Cartan subalgebra by symmetry conjugation, so Consequently, the \(Y_a\) commute and are related to one another by conjugation within \(\widetilde G\).
Furthermore, because \(k\) is central,
\eq{
e^{2\pi iY_a}=k
}
for every \(a\).
Finally,
\eq{
\sum_{a=1}^{M}Y_a=0.
}
To see this, we observe that the sum of the Weyl orbit is invariant under the Weyl group. 
The vanishing sum follows because a semisimple Lie algebra has no nonzero Weyl-invariant Cartan vector.
Therefore, the generators $Y_a$ satisfy the same properties as the $PSU(N)$ generators in Eq.~\eqref{eq:psun_comm}.

Using these generators to construct \(M\) twists, symmetry again makes their expectations equal, while the gap inequality forces their common expectation to lie near an \(M\)-th root of unity.
Displacing the twist across site \(n\) contributes the central phase
\eq{
\chi_{q_n}(k).}
Consequently, displacing it across the interval between cuts \(0\) and \(n\) changes the associated root by the inverse of
\eq{
\prod_{j=0}^{n-1}\chi_{q_j}(k)
=
\chi_{Q_\xi(n)}(k),
}
and the rest of the argument follows as before.
\subsubsection{Finite groups}
For finite symmetry groups, a continuous symmetry twist is not generally available, so instead we work directly with the entanglement cut index.
Despite the more cumbersome proof, the physical argument is the same as before, as nonzero accumulated charge requires different entanglement indices at matching cuts. 
Our goal is to show that a gap makes the entanglement indices comparable under local convergence of the ground states.

Consider a symmetric gapped ground state and the cut at position \(n\).
A pure gapped ground state of a one-dimensional finite-range Hamiltonian satisfies the split property, in that its Hilbert-space representation factorizes across the cut \cite{matsui_comm_2001,matsui_rmp_2013,deroeck_arxiv_2026},
\eq{
\mathcal H_\omega
\simeq
\mathcal H_{\mathcal L}\otimes
\mathcal H_{\mathcal R}.
}
Let \(\mathcal A_{\mathcal L}\) and \(\mathcal A_{\mathcal R}\) denote the algebras of observables on the two half-chains. The restriction of the ground state to the right half-chain is denoted by
\eq{
\omega_{\mathcal R}
=
\omega|_{\mathcal A_{\mathcal R}}.
}
Although the full ground state is pure, its restriction to either half-chain is generally mixed due to entanglement across the cut.

The symmetry action on the right factor is implemented by projective operators \(W_g\) (which can be antiunitary),
\eq{
W_gW_h=c_{\mathcal R}(g,h)W_{gh},}
with action 
\eq{
W_g\pi_{\mathcal R}(O)W_g^{-1}
=
\pi_{\mathcal R}\bigl(\beta_g(O)\bigr)
}
on operators, where \(\pi_{\mathcal R}(O_{\mathcal R})\) denotes the representation of a right-half observable \(O_{\mathcal R}\) on \(\mathcal H_{\mathcal R}\).
The associated right entanglement cut index is the cohomology class
\eq{
a_n^{\mathcal R}=[c_{\mathcal R}]\in A.
}
From \cite{ogata_comm_2021}, it is established that 
\eq{
a_n^{\mathcal R}=-a_n,
\qquad
a_{n+1}^{\mathcal R}-a_n^{\mathcal R}=-q_n.
\label{eq:ent_index_finite}
}
The principal idea is that although the entanglement cut index belongs to an infinite subsystem, the effect of its symmetry action on an appropriate state can be reproduced by a unitary concentrated near the cut.

Using proposition 5.1 in \cite{deroeck_arxiv_2026}, there exists a unitary disentangler $D$ localized near the cut such that
\eq{
\omega(D^\dagger O D)
=
(\varphi_{\mathcal L}\otimes\varphi_{\mathcal R})(O),
}
where \(\varphi_{\mathcal L}\) and \(\varphi_{\mathcal R}\) are pure states on the two half-chains, defined by
\begin{align}
\pi(D)|\Psi\rangle&
=
|\Psi_{\mathcal L}\rangle
\otimes|\Psi_{\mathcal R}\rangle.\\
\varphi_{\mathcal L}(O_{\mathcal L})
&=
\langle\Psi_{\mathcal L}|
\pi_{\mathcal L}(O_{\mathcal L})
|\Psi_{\mathcal L}\rangle,\\
\varphi_{\mathcal R}(O_{\mathcal R})
&=
\langle\Psi_{\mathcal R}|
\pi_{\mathcal R}(O_{\mathcal R})
|\Psi_{\mathcal R}\rangle.
\end{align}
The right state \(\varphi_{\mathcal R}\) belongs to the same right-half Hilbert-space representation as the original state, so the projective symmetry class is maintained.
As above, let \(\beta_g\) denote the \(W_g\) symmetry action on the right-half observable algebra.
Because \(D\) is concentrated near the cut, the pure right state \(\varphi_{\mathcal R}\) agrees exponentially well, far from the cut, with right state \(\omega_{\mathcal R}\).
The original right state is symmetric, so \(\varphi_{\mathcal R}\) and its symmetry transform also agree exponentially well far from the cut.
More concretely, let $\mathcal R_r=\{r,r+1,\ldots\},$
and let \(\varphi_{\mathcal R,g}\) be the state obtained from \(\varphi_{\mathcal R}\) by \(g\). For self-adjoint observables, this transformed state is defined by
\eq{
\varphi_{\mathcal R,g}(O)
=
\varphi_{\mathcal R}(\beta_g^{-1}(O)),}
and we have
\eq{
\left\|
(\varphi_{\mathcal R,g}-\varphi_{\mathcal R})
|_{\mathcal R_r}
\right\|
\le Ce^{-\mu r},
}
with uniform constants over the cuts.
Therefore, though the auxiliary state \(\varphi_{\mathcal R}\) may not be symmetric, its symmetry violation is concentrated near the entanglement cut.

We now apply the half-chain version of Theorem 5.4 in \cite{deroeck_arxiv_2026}, while
their Lemma 6.1 supplies the required uniform bounds for the pure half-chain states.
From Theorem 5.4 in \cite{deroeck_arxiv_2026}, it follows that there exists a unitary \(B_g\) localized near the cut such that, after choosing the phase of \(W_g\),
\eq{
W_g|\Psi_{\mathcal R}\rangle
=
\pi_{\mathcal R}(B_g)|\Psi_{\mathcal R}\rangle.
\label{eq:w_pi_relation}
}
Here \(|\Psi_{\mathcal R}\rangle\) represents the pure right state.

In particular, from Lemma 3.1 in \cite{deroeck_arxiv_2026}, there exist finite-support approximations \(B_g^{(r)}\) (and same for $D^{(r)}$),
\eq{\displaystyle
    \cdots\ \bullet\,
    \overbrace{
        \bullet\,\bullet\;
        \Big|\;
        \underbrace{
            \bullet\,\bullet
        }_{B_g^{(r)}}
    }^{D^{(r)}}
    \,\bullet\ \cdots,}
that are unitary and supported within distance \(r\) of the cut, satisfying
\eq{
\|B_g-B_g^{(r)}\|
\le Ce^{-\mu r}.
}
The above statement holds for both unitary and antiunitary \(g\).\footnote{\(B_g\) is always unitary, even when \(W_g\) is antiunitary.}
We can now express the projective multiplier in terms of the localized operators \(B_g\).
\begin{lemma}\label{lemm:c_finite}
    We can express
    \eq{
c_{\mathcal R}(g,h)
=
\varphi_{\mathcal R}
\left(
B_{gh}^\dagger\beta_g(B_h)B_g
\right).
}
\end{lemma}
\textit{Proof of Lemma~\ref{lemm:c_finite}.}
Using Eq.~\eqref{eq:w_pi_relation}, we have 
\begin{align}
W_gW_h|\Psi_{\mathcal R}\rangle
&=
W_g\pi_{\mathcal R}(B_h)|\Psi_{\mathcal R}\rangle\\
&=
\pi_{\mathcal R}(\beta_g(B_h))
W_g|\Psi_{\mathcal R}\rangle\\
&=
\pi_{\mathcal R}(\beta_g(B_h)B_g)
|\Psi_{\mathcal R}\rangle.
\end{align}
On the other hand, we have $W_gW_h|\Psi_{\mathcal R}\rangle
=
c_{\mathcal R}(g,h)
\pi_{\mathcal R}(B_{gh})|\Psi_{\mathcal R}\rangle$. Comparing these
expressions and taking the expectation in the pure right state, we obtain the desired expression.\qed

Lemma~\ref{lemm:c_finite} is the analogue of the local twist expectation used for connected symmetry groups.
The multiplier of a symmetry action on an infinite half-chain is now expressed through operators concentrated near its boundary.
Unlike the twist operators, however, the operators \(B_g\) are state dependent, so our remaining step is to show that their uniform localization is sufficient to control the multiplier when the state converges locally.

\begin{lemma}
\label{lemm:index_convergence}
    Consider a sequence of cuts \(n_j\) whose atomic neighborhoods increasingly agree with that of cut \(0\),
\eq{
T^{n_j}\xi\longrightarrow\xi.}
Let \eq{\omega_j=\omega^{(n_j)}}
denote the ground states recentered at these cuts.

Suppose that
\begin{equation}
 \omega_j(O)\longrightarrow\eta(O)
\end{equation}
for every finite-support observable $O$, using the physical
Hilbert-space and symmetry identifications on matching
neighborhoods. Then $\eta$ is a pure symmetric ground state
of $H_\xi$ with the same lower gap bound, and
\begin{equation}
 a_0(\omega_j)=a_0(\eta)
 \qquad\text{for all sufficiently large }j.
\end{equation}
\end{lemma}
\textit{Proof of Lemma~\ref{lemm:index_convergence}.}
For each fixed local $O$, the recentered Hamiltonians eventually
have the same commutator with $O$ as $H_\xi$. Passing the common
gap inequality to the limit shows that $\eta$ is a symmetric
gapped ground state. This gap inequality also implies that the state is pure (see Section 2.3 of \cite{deroeck_arxiv_2026}).

Applying the preceding cutting and symmetry-localization
constructions to each $\omega_j$, we obtain $D_j$,
$\varphi_{\mathcal R,j}$, and $B_{g,j}$.
Because the states are recenterings of the same gapped state,
their localization estimates have common constants independent
of $j$.

For example,
\eq{
\|B_{g,j}-B_{g,j}^{(r)}\|
\le Ce^{-\mu r}.
}
For fixed \(r\), the approximations \(B_{g,j}^{(r)}\) belong to a common finite-dimensional operator algebra for sufficiently large \(j\), because the atomic neighborhoods eventually agree on their support.
They are uniformly bounded, so they have convergent subsequences.
By successively taking subsequences at increasing radii (one can see at large $j$ the $B_{g,j}^{(r)}$ form a Cauchy sequence in $r$), we obtain a limit \(B_g\) that is quasi-local. The uniform bound guarantees that these limits retain their localization and unitarity. The same argument applies to \(D^{(r)}_j\).

Since \(G\) is finite, the limiting subsequences can be chosen simultaneously for all \(g\).
The limiting cutting unitary \(D\) separates \(\eta\) into left and right states. 
One can check the local limit of the product states obtained using \(D_j\) remains a product across the cut. Since \(\eta\) is pure and \(D\) is unitary, the limiting factors are pure.
Denote the limiting right state by \(\varphi_{\mathcal R}\).
For each $j$, by Lemma~\ref{lemm:c_finite},
\eq{
c_j(g,h)
=
\varphi_{\mathcal R,j}
\left(
B_{gh,j}^\dagger
\beta_{g,j}(B_{h,j})
B_{g,j}
\right),
}
The local symmetry actions also agree on increasingly large neighborhoods. Therefore, passing to the limit,
\eq{
c_j(g,h)
\longrightarrow
\varphi_{\mathcal R}
\left(
B_{gh}^\dagger
\beta_g(B_h)
B_g
\right).
}
To verify that the limiting expression is actually the multiplier of the limiting state's actual symmetry implementation, we note that for every self-adjoint finite-support observable \(O\),
\eq{
\varphi_{\mathcal R,j}
(B_{g,j}^\dagger O B_{g,j})
=
\varphi_{\mathcal R,j}(\beta_{g,j}^{-1}(O)).
}
Taking the limit gives
\eq{
\varphi_{\mathcal R}
(B_g^\dagger O B_g)
=
\varphi_{\mathcal R}(\beta_g^{-1}(O)),
}
which, upon expanding the LHS and RHS, show that \(\pi_{\mathcal R}(B_g)|\Psi_{\mathcal R}\rangle\) represents the same transformed state as \(W_g|\Psi_{\mathcal R}\rangle\), so the two are the same state up to a phase.
Repeating the proof of Lemma~\ref{lemm:c_finite} shows that
\eq{
c_{\mathcal R}(g,h)
=
\varphi_{\mathcal R}
\left(
B_{gh}^\dagger\beta_g(B_h)B_g
\right)=\lim_{j\rightarrow \infty} c_j(g,h),
}
as desired. 
As $G$ is finite, from
\eq{
c'(g,h)=
\frac{\lambda(g)\lambda(h)^{\epsilon(g)}}
{\lambda(gh)}
c(g,h),
}
one can see convergence in $c_j(g,h)$ also implies equality of cohomology classes \([c_j]\rightarrow [c_{\mathcal{R}}]\), as if a sequence
of cocycles belonging to the same projective class
converges, its limiting cocycle must belong to that
same class.

If the asserted equality of cut indices in the limit failed,
there would be an infinite subsequence with a fixed class
different from that of $\eta$, from which applying the preceding diagonal subsequence argument would produce limiting cocycle representing exactly the class of $\eta$, a contradiction.
Thus, $a_0(\omega_j)=a_0(\eta)$ for all sufficiently large $j$.
\qed

We have thus established the desired conservation property: a sequence of recentered gapped ground states with a common entanglement cut index cannot converge locally to a pure symmetric gapped ground state with a different entanglement cut index.
From here on, using Eq.~\eqref{eq:ent_index_finite}, the necessity proof follows the same steps as in the cases already done for continuous groups: assume $[q]\ne 0$, find a limit where matching neighborhoods enclose a fixed $Q_*$, while ground-state uniqueness leads to the contradiction.\footnote{In the necessity proof, uniqueness is used only through
Lemma~\ref{lemm:omega_H} to establish $\omega_j\to\omega$.
Lemma~\ref{lemm:index_convergence}, which does not require uniqueness, can then be invoked with $\eta=\omega$.}

\subsection{Sufficiency of \([q] = 0\) for general groups}
\label{app:other_groups_sufficiency}
\subsubsection{General finite unitary groups}
Recall we denoted \(V_t\) as the physical Hilbert space of a site with symmetry representation \(t\), with dimension $d_t$.
For a block \(B\),
\eq{
V_B=\bigotimes_{n\in B}V_n,
\qquad
D_B=\dim V_B=\prod_{n\in B}d_n.}
From $[q]=0$, the tensor-product symmetry action has projective class
\eq{
q_B=\sum_{n\in B}q_n=0,}
which descends into an ordinary linear representation \(u_B(g)\) of \(G\).
Defining the projector onto its invariant subspace \cite{serre_book_1977},
\eq{
P_{\mathrm{inv}}
=
\frac{1}{|G|}
\sum_{g\in G}u_B(g),}
the singlet multiplicity within the representation $u_B(g)$ is
\eq{
\begin{aligned}
m_{\mathrm{inv}}(B)
=\operatorname{Tr}P_{\mathrm{inv}}
=
\frac{1}{|G|}
\sum_{g\in G}\operatorname{Tr}u_B(g).
\end{aligned}}
The identity element contributes \(\operatorname{Tr}u_B(e)=D_B\), while
for any nontrivial element \(g\), faithfulness of the symmetry means that at least one occurring physical representation \(u_t(g)\) is not proportional to the identity, leading to the strict bound
\eq{
\frac{|\operatorname{Tr}u_t(g)|}{d_t}<1.
}
Invoking repetitivity, Eq.~\eqref{eq:blocks_contain_rep}, this representation will occur at least $c_t|B|$ times for a block $B$, so\eq{
\frac{|\operatorname{Tr}u_B(g)|}{D_B}
\le
e^{-\kappa_g|B|},
}
for some \(\kappa>0\).
Since \(G\) is finite, we can choose a common constant \(\kappa>0\) for all nontrivial elements $g$.
We then obtain
\eq{
\begin{aligned}
m_{\mathrm{inv}}(B)
&=
\frac1{|G|}
\left[
D_B+
\sum_{g\ne e}\operatorname{Tr}u_B(g)
\right]\\
&\ge
\frac{D_B}{|G|}
\left[
1-(|G|-1)e^{-\kappa|B|}
\right].
\end{aligned}
}
For sufficiently large \(|B|\), the expression in brackets is positive, $m_{\mathrm{inv}}(B)>0$, and every sufficiently large neutral block contains a singlet, and we obtain the desired featureless state.
Physically, tensoring many physical representations together suppresses the normalized characters of nontrivial symmetry operations, leading to a nonzero invariant subspace.
The above also shows that large neutral blocks contain exponentially many singlet irreps, of the order of 
\begin{equation}
m_{\mathrm{inv}}(B)
\sim\frac{D_B}{|G|}.
\end{equation}
\subsubsection{Finite groups with antiunitary symmetries}
If $G$ contains antiunitary symmetries, we can take \(G_0\subset G\) the unitary subgroup.
The proof for unitary finite $G_0$ guarantees a space of block singlets
\eq{
\mathcal W_B
=
\{|\psi\rangle:u_B(g)|\psi\rangle=|\psi\rangle
\ \forall g\in G_0\}.
}
Now choose an antiunitary element \(s\in G\setminus G_0\).
Take any nonzero vector \(|v\rangle\in\mathcal W_B\); then at least one of \(|v\rangle+u_B(s)|v\rangle
\) or \(i(|v\rangle-u_B(s)|v\rangle)\) is a nonzero singlet under $G$.
\subsubsection{Compact connected semisimple groups}
In this section, we adapt some tools developed in asymptotic representation theory \cite{stolz_pams_2008} to physical blocks containing several different representations.
For compact connected semisimple \(G\), let \(\widetilde G\) be the simply connected covering group, with kernel
\eq{
K_G=\ker(\widetilde G\to G),
}
as before.

Every physical projective representation of \(G\) lifts to an ordinary representation of \(\widetilde G\).
The multiplicity of the singlet in a block \(B\) is obtained by averaging over \(\widetilde G\) under the Haar measure,
\eq{
m_{\mathrm{inv}}(B)
=
\int_{\widetilde G}d\widetilde g\,
\operatorname{Tr}u_B(\widetilde g).
\label{eq:haar_integral_minv}}
As before, 
\eq{\frac{|\operatorname{Tr}u_t(\widetilde g)|}{d_t}\le 1,
}
where equality occurs when \(u_t(\widetilde g)\) is a scalar.

Using faithfulness of $G$ and Eq.~\eqref{eq:blocks_contain_rep} as before, we have a uniform bound over all $\widetilde g$ outside a neighborhood of $K_G$
\eq{
\prod_t\left|\left(\frac{\operatorname{Tr}u_t(\widetilde g)}{d_t}\right)^{N_t(B)}
\right|
\le e^{-\kappa|B|}
\label{eq:u_t_bound_semisimple}
}
for large enough $B$.

Thus the integral in Eq.~\eqref{eq:haar_integral_minv} is dominated by neighborhoods of the central kernel. Writing \(u_t(e^Y)=e^{iX_t(Y)}\),
where \(X_t(Y)\) is a Hermitian matrix depending linearly on \(Y\), we have
\begin{align}
\frac{\operatorname{Tr}u_t(e^Y)}{d_t}
&=
1-\frac12\mathcal Q_t(Y)+O(|Y|^3),
\\
\mathcal Q_t(Y)
&=
\frac1{d_t}
\operatorname{Tr}\left[X_t(Y)^2\right]
\ge0,
\end{align}
where we used that \(\operatorname{Tr}X_t(Y)=0\) for a semisimple Lie algebra.
Taking the logarithm of the integrand in Eq.~\eqref{eq:haar_integral_minv} near the identity gives
\begin{align}
&\prod_t \left(\frac{\operatorname{Tr}u_t(e^Y)}{d_t}\right)^{N_t(B)}
=
\exp\left(
\sum_tN_t(B)\log \frac{\operatorname{Tr}u_t(e^Y)}{d_t}
\right)\nonumber\\
&=
\exp\left(
-\frac{|B|}{2}
\sum_tp_t(B)\mathcal Q_t(Y)
+
O(N|Y|^3)
\right),
\end{align}
where we have defined the fraction of sites carrying representation \(V_t\) by
$p_t={N_t(B)}/{|B|}$.
Faithfulness and repetitivity guarantee that \(\mathcal Q_B(Y)=\sum_t p_t\mathcal Q_t(Y)
\) is positive definite, uniformly over sufficiently large blocks.
Thus, there exist constants \(c_1,c_2>0\) independent of \(B\), such that
\eq{
c_1|Y|^2
\le
\mathcal Q_B(Y)
\le
c_2|Y|^2.
\label{eq:sandwich_Q}}
Introducing the rescaled variable $Y=|B|^{-1/2}y$, we see the integrand is concentrated near $|Y|\sim |B|^{-1/2}$, and the leading contribution to $m_{\mathrm{inv}}(B)$ from a fixed neighborhood of the identity is
\eq{
D_B|B|^{-d_G/2}
\left[
C_G
\int_{\mathbb R^{d_G}}
d^{d_G}y\,
e^{-\mathcal Q_B(y)/2}
+o(1)
\right],
}
where \(d_G=\dim(G)\) \(C_G>0\) is determined by the Haar measure near the identity.

The Gaussian integral is positive, and Eq.~\eqref{eq:sandwich_Q} guarantees that its value is uniformly bounded away from zero, over the allowed $B$.
The neighborhood of other central elements \(k\in K_G\) contribute with the same phase as the identity neighborhood, and the remaining part of the group integral is exponentially small in $|B|$ by Eq.~\eqref{eq:u_t_bound_semisimple}, leading to 
\eq{
\frac{m_{\mathrm{inv}}(B)}{D_B}
=
C_B|B|^{-
d_G/2}
+
o(|B|^{-d_G/2}),
}
which is positive for sufficiently large $B$.
Therefore, every sufficiently large neutral block contains a singlet. As $D_B$ (the total Hilbert space dimension of $B$) is exponentially large in $B$, large neutral blocks will contain many singlet irreps \(\sim D_B|B|^{-D_G/2}\), as we found for finite groups.
\subsubsection{Generalization to non-singlet irreducible representations}
The same character estimates establish a stronger result; replacing the trivial representation by any 
fixed irreducible representation $R$ (with the appropriate projective class) leads to a multiplicity of
\begin{equation}
m_R(B)=\int_{\widetilde G}d\widetilde g\,\overline{\chi_R(\widetilde g)}\,
\operatorname{Tr}u_B(\widetilde g),
\end{equation}
 leaving the asymptotic estimates unchanged apart from a dimension factor of $d_R$.
Consequently, sufficiently large blocks containing a positive lower fraction of every microscopic representation type can accommodate any prescribed finite-dimensional representation of the same projective class.

For a finite group containing antiunitary elements, we must also require the embedding of $R$ into the Hilbert space of the block $B$ to respect one antiunitary element $s\notin G_0$, which, together with the unitary subgroup $G_0$, generates $G$. By similar constructive arguments as in the finite group case, such an injective intertwiner always exists.
\section{Spectral weight of gapless excitations in one dimension}
\label{app:spectral_weight_1d}
For $[q]\ne0$ with a unique ground state,
fix \(L\) and the successful value \(t_L\) as derived in Section~\ref{sec:lsmoh_1d_conseq}, and use the same twist profile at other positions. Defining the centered operator,
\eq{
F_{x,L}
=
W_{x,L}(t_L)-\omega(W_{x,L}(t_L))\bm1,}
which has zero expectation value in the ground state. Its spectral measure is
\eq{
\mu_{x,L}(B)
=
\langle\Psi_\omega|
F_{x,L}^\dagger\,\bm1_B(H_\omega)\,F_{x,L}
|\Psi_\omega\rangle,
\quad B\subseteq[0,\infty),
}
which is simply the infinite-volume generalization
of the more familiar spectral weight
\eq{
\mu(B)
=
\sum_{\substack{m>0\\E_m-E_0\in B}}
|\langle m|F|0\rangle|^2.}
Here \(\bm1_B(H_\omega)\) projects onto excitation energies in \(B\).
The total weight and its first energy moment are
\eq{
\begin{aligned}
v_{x,L}
&\equiv\mu_{x,L}([0,\infty))
=1-|\omega(W_{x,L}(t_L))|^2,\\
\int_0^\infty\varepsilon\,d\mu_{x,L}(\varepsilon)
&=
\langle\Psi_\omega|
F^\dagger\,H_{\omega}\,F
|\Psi_\omega\rangle\\
&=e_\omega(W_{x,L}(t_L))
\leq\frac{K}{L}.
\end{aligned}
}
For any cutoff \(\varepsilon_*>0\), 
Markov's inequality applied to the integral above leads to 
\eq{\mu_{x,L}((\varepsilon_*,\infty))
\leq\frac{K}{L\varepsilon_*},
}
in which case
at a position where \(|\omega(W_{x,L}(t_L))|<1/2\), the total weight exceeds \(3/4\). Taking \(\varepsilon_*=2K/L\) therefore yields
\eq{
\mu_{x,L}\!\left((0,2K/L]\right)\geq\frac14,
}
which is order one,
as desired.
\section{Proof of \(\check H^d(\Omega;A)=\check H^d(\Omega;\mathbb{Z})\otimes A\)}
\label{app:hom_alebgra}
Define $\mathcal D=\check H^1(\Omega;\mathbb{Z})$.
Now to show Eq.~\eqref{eq:univ_coefficent}, we first note that 
\eq{
C(X,\mathbb Z)\otimes_{} A
\cong C(X,A),
}
which can be seen from the map 
\eq{f\otimes a\longmapsto
\bigl[\xi\mapsto f(\xi)a\bigr].
\label{eq:chaincomplex_fmap}}
From the definition of $\mathcal{D}$ as the top degree cohomology, we also have the exact sequence
\eq{
C(X,\mathbb Z)
\xrightarrow{\delta}
C(X,\mathbb Z)
\longrightarrow
\mathcal D
\longrightarrow0.}
As the tensor product is right exact \cite{weibel_book_1994},
\eq{
\begin{aligned}
C(X,\mathbb Z)\otimes A
\xrightarrow{\delta\otimes 1}
C(X,\mathbb Z)\otimes A
\longrightarrow
\mathcal D\otimes A
\longrightarrow0\\
\implies
C(X,A)
\xrightarrow{\delta}
C(X,A)
\longrightarrow
\mathcal D\otimes A
\longrightarrow0.
\end{aligned}
}
Therefore,
\eq{
\frac{C(X,A)}
{\delta C(X,A)}
\cong
\mathcal D\otimes A,}
as desired.
The extension to general dimensions is clear if we just establish 
\eq{
C^k_{\mathrm{loc}}(\mathbb Z)\otimes A
\cong
C^k_{\mathrm{loc}}(A).
}
To see this, recall that every pattern-equivariant assignment is completely determined by atomic neighborhoods of some finite radius \(R\).
By finite local complexity, there are only finitely many distinct neighborhoods of oriented \(k\)-cells at this radius, given by patches
\eq{
P_1,P_2,\ldots,P_{N_k(R)}.
}
By definition, a cochain assigns an integer to every $k$-cell, so
\eq{
C^k_R(\mathbb Z)
\cong
\mathbb Z^{N_k(R)},\quad C^k_R(A)
\cong
A^{N_k(R)}
}
with the same map as defined in Eq.~\eqref{eq:chaincomplex_fmap}.
Taking the direct limit over $R$ and using that tensor products commute with direct limits \cite{weibel_book_1994}, we obtain the general formula
\eq{
[q]\in
\mathcal D_d\otimes H^2(G,U(1)),\quad
\mathcal D_d=\check H^d(\Omega;\mathbb Z),
}
which is especially useful given the integer-valued cohomologies computed in the mathematical literature \cite{gahler_agt_2013}.
\section{Block partitions in higher dimensions}
\label{app:proof_blocks_d}
\textit{Proof of Lemma~\ref{lemm:d_blocks}.}
Writing the radius $R$-neighborhood of $x$ as \(\mathcal N_{R}(x)\),
for any fixed separation scale \(R\), we want to first show that there is an inspection radius \(R_0\) such that
\eq{
0<|x-y|\le R
\quad\Longrightarrow\quad
\mathcal N_{R_0}(x)\ne\mathcal N_{R_0}(y).}
First, consider a particular displacement vector
\eq{
\bm v=y-x.}
As our crystal is aperiodic, for every nonzero \(\bm v\), there must be somewhere in the crystal where translation by \(\bm v\) fails to reproduce the atomic structure.
Let \(P_{\bm v}\) be a finite patch containing this mismatch.
By repetitivity, this particular patch occurs throughout the crystal with bounded separation.
Consequently, there exists a finite distance \(L_{\bm v}\) for every $x$, occurrence of this mismatch patch occurs within \(L_{\bm v}\).

Consequently, two sites \(x\) and \(x+\bm v\) cannot have identical neighborhoods of a sufficiently large radius, there is a sufficiently large inspection radius \(R_{\bm v}\) such that
\eq{
\mathcal N_{R_{\bm v}}(x)
\ne
\mathcal N_{R_{\bm v}}(x+\bm v)
}
whenever \(x\) and \(x+\bm v\) are sites.
However, finite local complexity guarantees that there are only finitely many possible displacement vectors between sites separated by at most \(R\), so the set
\eq{\mathcal V_R
=
\left\{
y-x:
\quad 0<|y-x|\le R
\right\}.
}
is finite, we can simply choose
\eq{
R_0=\max_{\bm v\in\mathcal V_R}R_{\bm v},
}
as desired. The physical intuition is identical to the one-dimensional case, in that aperiodicity supplies a way to distinguish nearby sites, while repetitivity ensures we can distinguish them without looking arbitrarily far.

Given $R_0$, we now classify every site according to its radius-\(R_0\) atomic neighborhood. To do so, we first label the finitely many neighborhood types $ P_1,P_2,\ldots,P_K$ and
assign a different color to each type.
This allows us to select centers without ambiguity, as we can first select every site of color $1$ as a center.
Next, we consider every site of color $2$, selecting it as a center if it is not within distance \(R\) of any previously selected center.
Continuing until all \(K\) colors have been considered, we observe 
that any two centers are separated by more than $R$, while
every site is sufficiently close to a center (a site is not selected as a center only when a previously selected center already existed within distance \(R\)).

This selection of centers is pattern-equivariant, as the color $1$ was determined by inspection of an $R_0$-neighborhood, while color $2$ required an $(R_0+R)$-neighborhood, etc., so determining the entire set of centers only requires inspecting an
\eq{
R_{\mathrm{center}}=R_0+(K-1)R}
neighborhood.

Lastly, we can now define the Voronoi partition of blocks
\eq{
B=
\left\{
x:
z_B\text{ is the closest selected center to }x
\right\}.
}
If several centers are equidistant from $x$, we choose
the one whose displacement vector $z_B-x$ is smallest in a fixed laboratory frame with ordered coordinates.
This is manifestly pattern-equivariant and satisfies the first condition of Lemma~\ref{lemm:d_blocks}.
For the second condition, observe there exists a distance \(L_t\) such that every ball of radius \(L_t\) contains at least one site of type \(t\) by repetitivity, so for sufficiently large \(R\), we can fit a number of disjoint radius-\(L_t\) balls inside this interior proportional to
\eq{
\left(\frac{R}{L_t}\right)^d.}
As each small ball contains at least one site of type \(t\), the number of representation types $t$ in each block is given by
\eq{
N_t(B)\ge c_t'R^d,}
where \(c_t'>0\) is independent of the block and of \(R\). Meanwhile, we have $|B|\le CR^d$, implies $N_t(B)\ge c_t|B|$, as desired.

To prove the last condition of Lemma~\ref{lemm:d_blocks}, let $\ell$ bound the edge lengths of the cellular subdivision introduced in Section~\ref{sec:cellular_subdivision} (this bound exists by finite local complexity). If two blocks are neighbors (joined by an edge), their centers are separated by at most $2R+\ell$. 
The balls of radius $R/2$ centered on these neighboring centers are disjoint, and all lie in a ball of radius $5R/2+\ell$ about the original center.
With N neighboring blocks, the $N$ disjoint small balls lie inside the larger ball and comparing volumes give the uniform, albeit a little crude, bound
\eq{
\begin{aligned}
N&\cdot\operatorname{Vol}(B_{R/2})
\le
\operatorname{Vol}(B_{5R/2+\ell})
\\
&\implies N\le \left(5+2\frac{\ell}{R}\right)^d\le 7^d.    
\end{aligned}
}
if we take $R\ge \ell$.
\section{Sufficiency of $[q]=0$ for general groups in higher dimensions}
\label{app:other_groups_sufficiency_higherd}
For general symmetry groups, we are generally not be able to realize the interblock bond charges using individual physical spins. 
Instead, we employ the generalized valence bond state construction in Eq.~\eqref{eq:gvb}, 
assigning auxiliary representations to the ends of each interblock bond.
The screening equation ensures that the tensor product of these auxiliary representations carries the same projective charge as the physical block. 
Unlike in the conventional AKLT Hamiltonian, in which the auxiliary space is projected onto the physical Hilbert space, we embed the entire auxiliary Hilbert space into the physical one given sufficiently large blocks.

\textit{Proof of Theorem~\ref{thm:LSMOH_d_sufficiency} for general groups.}
For each possible bond charge $a\in A$, choose a finite-dimensional projective representation $W_a$ of class $a$. 
On the bond between $B$ and its neighbor $C$, we assign a representation $W_{BC}$ of class $j_{BC}$ at the $B$ end and its dual $W_{CB}=W_{BC}^*$ at the $C$ end. As these two representations have opposite projective charges and can form a singlet, it remains to ensure that block $B$ contain the tensor product representation
\eq{
W_B=\bigotimes_{C\sim B}W_{BC}.
}
Since $A$ is finite and the number of neighboring
blocks is uniformly bounded by $N_{\mathrm{nb}}$,
the chosen representations $W_B$ are independent of the block scale $R$.
From Appendix~\ref{app:other_groups_sufficiency} (and Lemma~\ref{lemm:d_blocks}), we can choose $R$ sufficiently large that every physical block contains the required representation $W_B$.
Let $\Pi_B$ be the projector onto the chosen subspace of block $B$ and let $S_{BC}$ project onto the singlet of the two corresponding bond representations,
For $J>0$ and $M>J\max(1,N_{\mathrm{nb}})$, take
\eq{
H=M\sum_B(\bm{1}-\Pi_B)
+J\sum_{\langle B,C\rangle}(\Pi_B\Pi_C-S_{BC})}
is a suitable gapped Hamiltonian.\qed

The stability mechanism is the same as for the singlet
construction in Section~\ref{sec:lsmoh_higher_d_suff}.
Within the chosen block
subspaces, the parent Hamiltonian $H$ is a sum of independent
singlet-projector terms.
The local change of basis $\mathcal{U}$ defined in
Lemma~\ref{lemm:gvb_selection} maps the generalized valence bond state to a product state
over
physical blocks $| 0_B\rangle$,
\begin{equation}
 \mathcal U^\dagger H\mathcal U
 \geq c\sum_B\bigl(\bm{1}-|0_B\rangle\langle0_B|\bigr),
 \quad
 c=\min\!\left\{\frac{M}{N_{\mathrm{nb}}+1},\frac J2\right\}>0.
\end{equation}
The change of basis makes the ground state a product, but it does not
remove all interactions.
For stability
under a general weak perturbation, we therefore apply results
for the full interacting parent.

Continuing, there is a uniform positive energy cost per block in a basis
state orthogonal to its chosen $|0_B\rangle$. Since $\mathcal U$
has bounded depth and range, a perturbation of fixed range
remains finite-range after this change of basis, with local strength
bounded by a fixed multiple of $\|V\|_{\rm loc}$.

The local conditions for gap stability can also be checked directly
on $H$. Its restriction to a region that is a finite union of blocks is a sum of
commuting projectors, with a gap above its zero-energy subspace of
at least $\min(M,J)$. 
Every internal bond is fixed to its chosen
singlet, so only factors on the boundary bonds of this union remain free.
These boundary factors do not change the reduced state sufficiently
far inside the region.
Consequently, all these ground states have exactly the same reduced density
matrix on any union of blocks in the interior of this finite region.
Then, we can apply Theorems 2.7-2.8 in \cite{nachtergaele_lmp_2024}, from which we have the corresponding stable infinite-volume gap.

We offer a physical argument for the separate question of uniqueness. Observe that for any finite region, a choice of the state at the boundary can affect a distant interior observable only through
a connected sequence of local perturbations.
This is true as the circuit $\mathcal U$ changes the perturbation range
by only a fixed amount and its local strength by at most a fixed
factor. 
In the $\mathcal{U}$-transformed basis the unperturbed state is a product state, and
transmitting a boundary dependence to a distant interior observable
requires a connected sequence of local perturbations. 
Each additional step
involves weak couplings and intermediate bulk excitations with a
nonzero energy cost, which means that perturbatively, the infinite-volume
ground state remains unique.
The boundary is used here only as a tool for comparing possible
infinite-volume ground states \cite{yarotsky_jsp_2005,henheik_lmp_2022}; if different exterior states cannot
produce different local expectations arbitrarily far inside a region,
then any two infinite-volume ground states agree on every local
observable and hence coincide.

\section{Appendices for Section~\ref{sec:lsmoh_higher_d_obs}}

\subsection{$[q]\ne 0\implies$ Distinct limiting ground states for singlet clusters of general groups}
\label{app:other_groups_hull_limit}
To generalize Section~\ref{sec:subsec_lsmoh_higher_d_obs} beyond dimers,
suppose that $\omega$ is a product of disjoint singlet clusters and that sufficiently large matching atomic neighborhoods always give arbitrarily close reduced density matrices on any fixed-size neighborhood, uniformly in position. 
We construct a pattern-equivariant screening assignment and hence show that $[q]=0$.

The intuition is that unlike dimers, partitioning into clusters is generally not unique.
For example, four spins in the state
$|\psi\rangle
=
|s\rangle_{12}\otimes|s\rangle_{34}$
could be described as two separate dimers
\eq{
\{1,2\},\qquad \{3,4\},
}
or as one four-spin cluster,
\eq{
\{1,2,3,4\}.
}
The wave function is exactly the same, and we find for general $G$-singlet clusters that two matching atomic neighborhoods with different cluster assignments can still lead to the same quantum state by pattern-equivariance.

To begin, fix a measurement neighborhood large enough to contain the entire cluster of its central site. For each type of sufficiently large atomic neighborhood with radius $R$, choose one representative occurrence and mark the cluster containing its central site.

At every other occurrence of the same neighborhood, we mark the corresponding sites at the same relative positions. Denote the resulting set of sites at $x$ by $S_x$. These sets are pattern-equivariantly specified, contain their central sites, and have uniformly bounded diameter. 
At the representative occurrence, the marked cluster is a pure singlet cluster.
At every other occurrence, the reduced densities matrices and still by arbitrarily close to pure for sufficeintly large $R$ by the assumptions on $\omega$.
Since the Hilbert-space dimensions of the marked sets are uniformly bounded by $R$, their entropies $S(S_x)$ can be made uniformly as small as desired by the continuity of the von Neumann entropy \cite{audenaert_jpa_2007}.

Crucially, the marked sets can overlap.
To obtain a partition from these sets, place two sites in the same block if they belong to exactly the same collection of marked sets. The block of $x$ is contained in $S_x$ and is determined by the marked sets that intersect $S_x$. 
The number of such sets is uniformly bounded, so the partition is pattern-equivariant with bounded blocks.

For any two finite sets of sites $D,F$, strong subadditivity \cite{lieb_jmp_1973} and weak monotonicity of entropy imply
\eq{
S(D\cap F)\le S(D)+S(F),\quad
S(D\setminus F)\le S(D)+S(F)}

As each new block is obtained from $S_x$ by successively intersecting with, or subtracting, the finitely many other selected sets, the above implies we can choose the measurement neighborhood large enough so the entropy of each block in the partition in less than $\ln 2$, in which case
every block must be projectively neutral.\footnote{A symmetric reduced density matrix on a projectively nonneutral block cannot have a nondegenerate eigenvalue, as that would lead to a one-dimensional invariant subspace. Therefore, a nonneutral block has entropy is at least $\log 2$.} 
This procedure of refining of overlapping marked sets into
    disjoint blocks can be illustrated schematically:
\eq{
    \begin{gathered}
    \overbrace{
        \bullet\,\bullet
        \qquad
        \bullet\,\bullet
    }^{D}
    \qquad
    \bullet\,\bullet
    \\[5pt]
    \bullet\,\bullet
    \qquad
    \overbrace{
        \bullet\,\bullet
        \qquad
        \bullet\,\bullet
    }^{F}
    \\[5pt]
    \Downarrow
    \\[5pt]
    \underbrace{
        \bullet\,\bullet
    }_{D\setminus F}
    \qquad
    \underbrace{
        \bullet\,\bullet
    }_{D\cap F}
    \qquad
    \underbrace{
        \bullet\,\bullet
    }_{F\setminus D}
    \end{gathered}}
Then, the results of Section~\ref{sec:lsmoh_higher_d_suff} imply $[q]=0$.

By contraposition, if $[q]\ne0$, there must be arbitrarily large matching neighborhoods whose reduced states in a fixed-size region differ by a finite amount. 
Taking subsequences as in Eq.~\eqref{eq:subsequence_omega} then gives distinct symmetric ground states $\omega_+$ and $\omega_-$ of the same limiting Hamiltonian. 
\subsection{Proof of Lemma~\ref{lemm:ham_pinned_mj}}
\label{app:ham_pinned_mj}
Let $P$ project onto the ground-state space of the first term, the open triple-projector sum, whose uniform gap is $\delta>0$ \cite{nachtergaele_cmp_1996}, and let $Q=1-P^{(1)}_{1,2}$ project onto the singlet on the first bond. 
For $L\ge2$, the bulk ground-state space is spanned by the first dimerization $|D_L\rangle$ (configuration $A$ above) and the shifted dimer states ($B$) with arbitrary end-spin states. 
Every normalized shifted state has triplet probability $3/4$ on the first bond. 

Taking a shifted dimer state, we then subtract its component $|D_L\rangle$, which keeps the triplet probability of the endpoint at least $3/4$.
On the complement of $|D_L\rangle$, this gives $\|QP\|\le1/2$, leading to the inequality \cite{halmos_tams_1969} $\|P+Q\|\le 1+\|QP\|\le3/2$.
We can then obtain
\eq{
\begin{aligned}
\frac{H_{2L}}{J}&\ge\delta(1-P)+(1-Q)\\
&\ge\min(\delta,1)(2-P-Q)\\
&\ge\frac12\min(\delta,1)
\bigl(\bm{1}-|D_L\rangle\langle D_L|\bigr).
\end{aligned}
}
This shows both a uniform gap and uniqueness. \qed
\subsection{Ground state uniqueness under weak singlet cluster projections}
\label{app:ht_ground}
The uniqueness for the ground state of Eq.~\eqref{eq:h_weak_perturb}
\eq{H_{\mathcal T'}+t\sum_{\substack{(x,y)\text{ singlet pairs}\\\text{in }\omega_-}}(1-P^{(0)}_{xy}),
}
can be shown for a general product of bounded singlet clusters.
\begin{lemma}
\label{lemm:h_weak_perturb}
Regroup the physical sites into the clusters of $\omega_-$, and denote the state on cluster $i$ by $|0_i\rangle$. 
Defining $P_i=1-|0_i\rangle\langle0_i|$, if $\omega_-$ is a ground state of $H_{\mathcal{T}'}$, then it is also the unique ground state of $H_t=H_{\mathcal{T}'}+t\sum_iP_i$ for $t>0$.
\end{lemma}
\textit{Proof of Lemma~\ref{lemm:h_weak_perturb}.}
The added terms have gap $t$ in $\omega_-$, so it is immediate that $\omega_-$ is a ground state.
We must also exclude all other infinite-volume ground states, even those with defects of zero density.

Expanding each cluster in a basis of the ground state $|0_i\rangle$ and excited state or ``defects'' $|a\rangle$, by stationarity Eq.~\eqref{eq:ground_state_stationarity}, 
the full Hamiltonian cannot contain any nonzero term consisting solely of defect creation operators and identities.
Therefore, the only terms in $H_{\mathcal{T}'}$ can be regrouped into interactions $h_Z$ satisfying
\eq{
h_Z=Q_Zh_ZQ_Z,}
where $Q_Z=1-\prod_{i\in Z}(1-P_i)$ projects onto configurations containing at least one defect in \(Z\).
We can obtain
\eq{
-\|h_Z\|\sum_{i\in Z}P_i
\leq h_Z
\leq
\|h_Z\|\sum_{i\in Z}P_i.
}
If \(\rho\) is any other state of $H_{\mathcal{T}'}$, we can define $p_i=\rho(P_i)$, which is just the probability that cluster \(i\) has a defect.
We then have
\eq{
|\rho(h_Z)|
\leq
\|h_Z\|\sum_{i\in Z}p_i.
\label{eq:bound_boundary_bonds}
}
To show a contradiction, let us fix an arbitrary ground state $\eta$ of $H_{t}$.
We choose region $D$ of whole clusters and replace the interior of $\omega_-$ in $D$ by the marginal of $\eta$.
In density matrix form, the original $\omega_-$ state becomes $\operatorname{Tr}_{D^c}\rho^\eta\otimes\omega_-\big|_{D^c}$.
We can also replace the interior of $\eta$ by the product state (discarding $\eta$'s original state inside \(D\), leaving the reduced state in $D^c$ unchanged).
Neither operation can lower the energy of its respective Hamiltonian by Eq.~\eqref{eq:ground_state_definition}, and we obtain the bounds
\eq{\begin{aligned}
0&\leq
\eta(H_{\mathcal{T}'}|_D)-\omega_-(H_{\mathcal{T}'}|_D)
+
\Delta E_{\partial D}^{(1)},\\
0&\leq
\omega_-(H_{\mathcal{T}'}|_D)-\eta(H_{\mathcal{T}'}|_D)
-t\sum_{i\in D}p_i
+\Delta E_{\partial D}^{(2)}.
\end{aligned}}
for the two engineered configurations, respectively, where $\Delta E$ denotes the energy gained from interactions crossing the boundary.
Summing over all interactions with support $Z$ crossing the boundary, Eq.~\eqref{eq:bound_boundary_bonds} leads to
\eq{
t\sum_{i\in D}p_i
\leq
C\sum_{i\in\partial_\ell D}p_i,
}
where $\partial_\ell D$ is a fixed-range neighborhood containing $\partial D$.

Suppose there is one cluster with a nonzero defect probability. Consider progressively larger neighborhoods $B_R$ surrounding it, and define
\eq{
F(R)=\sum_{i\in B_R}p_i,}
from which
\eq{
tF(R-\ell)
\leq
C\left(F(R+\ell)-F(R-\ell)\right).}
Whenever we increase the radius of the neighborhood, the accumulated defect probability increases,
\eq{
F(R+2n\ell)
\geq
\left(1+\frac{t}{C}\right)^nF(R).}
If \(F(R)>0\), the total defect probability must grow exponentially,
But the number of such clusters available polynomially with its radius, and \(p_i\leq1\), so $F(R)\lesssim R^d$.
This is a contradiction. Therefore, for all $i$, $p_i=0$,
and
\eq{\eta=\omega_-}
as desired.\qed

We remark that related methods of comparing the energy at the boundary to the interior and locally replacing part of the state were used in
Ref.~\cite{bachmann_quantum_2022}.

\subsection{From finite local response to spectral instability}
\label{app:adiabatic}
Appendix~\ref{app:ht_ground} and Eq.~\eqref{eq:cluster_finite_response} shows that arbitrarily weak finite-support perturbations can produce a finite change in a local observable. We now show this is incompatible with a stable gap.

Suppose that all sufficiently weak symmetric perturbations of a fixed physical range, including position-dependent ones, preserve uniqueness and a common positive gap $\Delta>0$. Take a finite-support interaction and consider the interpolating Hamiltonians $H_s=H+s\sum_ZV_Z$, $0\le s\le1$. The assumed stability applies throughout this interpolation since $\|sV\|_{\rm loc}\le\|V\|_{\rm loc}$.

Let $K_0$ be the Hamiltonian in the GNS representation of the original ground state \cite{ogata_book_2023,nachtergaele_lmp_2024}. Since $V$ has finite support, it is a bounded operator on this Hilbert space, and $K_s=K_0+sV$ implements the dynamics of $H_s$ (see Eqs. (3.28-9) in Ref.~\cite{nachtergaele_lmp_2024}).\footnote{
\(H_s\) is a formal infinite sum, rather than a well-defined operator on a Hilbert space.
To apply standard quantum-mechanical perturbation theory, we use the GNS Hilbert space, where the dynamics of \(H_s\) are generated by \(K_s=K_0+sV\).
}
We turn on \(V\) slowly, as its total operator norm \(\|V\|\) may not be small when \(\|V\|_{\rm loc}\) is small. Suppose \(K_s\) has a nondegenerate lowest eigenvalue \(E_s\) and an excitation gap of at least \(\Delta\). For $|\delta s||V|<\Delta/4$, the spectrum of the perturbed operator satisfies
\eq{
\begin{aligned}
\operatorname{spec}(K_{s+\delta s})\subseteq
\left[E_s-\frac{\Delta}{4},E_s+\frac{\Delta}{4}\right]\\
\cup\left[E_s+\frac{3\Delta}{4},\infty\right).
\end{aligned}
}
By isolated-eigenvalue perturbation theory \cite{kato_book_1995}, the spectral projection onto the first interval remains rank one. Its normalized eigenvector $|\Psi_{s+\delta s}\rangle$ therefore defines a ground state of $H_{s+\delta s}$, since for any finite-support operator $O$,
\eq{
\begin{aligned}
\omega_{s+\delta s}\left(O^\dagger[H_{s+\delta s},O]\right)
&=\langle O\Psi_{s+\delta s}|(K_{s+\delta s}-E_{s+\delta s})|O\Psi_{s+\delta s}\rangle\\\
&\ge0.
\end{aligned}
}
By our stability assumption this is the unique ground state. The original state is pure, so its GNS representation is irreducible \cite{ogata_book_2023}, and 
GNS Hilbert space of the new ground state is the same as that of the original ground state.
Thus,
$K_{s+\delta s}-E_{s+\delta s}$ is its GNS Hamiltonian, and the local gap inequality (Eq.~\eqref{eq:gap_inequal}) implies a gap of at least $\Delta$ (Eq.~(2.22) of Ref.~\cite{nachtergaele_lmp_2024}). Repeating this argument establishes a uniformly gapped path throughout \(0\leq s\leq1\).

We now show that $V$ predominantly changes the ground state locally near the interaction terms (essentially locality of quasi-adiabatic continuation \cite{lieb_cmp_1972,hastings_prb_2005,bachmann_cmp_2012}).
By Theorem 6.3 in \cite{nachtergaele_jmp_2019}, the evolution of the ground-state expectation of a finite-support observable is generated by the spectral flow,
\eq{
\left|\frac{d}{ds}\omega_s(O)\right|
\le \sum_Z\bigl\|[O,\mathcal K_s(V_Z)]\bigr\|,\label{eq:spectral_flow}
}
where $\mathcal K_s$ is a special time-filtered Heisenberg evolution of $V$.
We use directly Lemma 6.11 and Proposition 6.13 in \cite{nachtergaele_jmp_2019} to find
\begin{align}
\left\|[O,\mathcal K_s(V_Z)]\right\|
\le c_O\|V_Z\|\,f\left(\operatorname{dist}(\operatorname{supp}O,Z)\right),    
\end{align}
where $f$ decreases faster than any power law and the constants are uniform in $s$ for fixed gap, interaction range, and local interaction bounds. 
Therefore, the sum over $Z$ in Eq.~\eqref{eq:spectral_flow} is bounded by $C_O\|V\|_{\rm loc}$, as\eq{
\begin{aligned}
\left|\frac{d}{ds}\omega_s(O)\right|
&\leq
c_O\sum_Z
\|V_Z\|f(d(Z,\operatorname{supp}O))
\\
&\leq
c_O\|V\|_{\rm loc}
\sum_x
f(d(x,\operatorname{supp}O)).
\end{aligned}
}
where $x\in Z$ is the closest to \(\operatorname{supp}O\).
As \(f(r)\) decreases faster than any inverse power, the sum converges uniformly in the location of $O$.
Integrating over $s$ gives the desired result,
\eq{
|\omega_{H+V}(O)-\omega_H(O)|\le C_O\|V\|_{\rm loc},}
where $C_O$ is independent of the perturbation support volume and the position of $O$, for fixed physical range of the interaction.
This contradicts Eq.~\eqref{eq:cluster_finite_response}, which gives a strictly positive response independent of $\|V\|_{\rm loc}$ as the latter tends to zero.
Hence, there is no neighborhood of $H$ in which uniqueness and a common positive gap persist under all sufficiently weak symmetric perturbations, even if we test only finite-support perturbations.

\subsection{Extensions of non-convergence and instability to generalized valence bond states}
\label{app:gvb_extension}
Suppose \([q]\ne0\), so
there must therefore be arbitrarily large matching atomic neighborhoods containing corresponding bonds with different classes,
\eq{
j_{BC}^{(+)}=a,\qquad
j_{BC}^{(-)}=b,\qquad a\ne b.
}
Lemma~\ref{lemm:gvb_local_charge} shows that differences in $j$ imply differences in the physical quantum states, playing an analogous role to the entanglement cut index in higher dimensions.
\begin{lemma}[Local determination of bond classes]
    For symmetric generalized valence bond states and uniform bounds on bond length and block dimension, the projective class \(j_{BC}\) is determined by the reduced density matrix on \(B\cup C\). 
    For matching neighborhoods,
    the projective class is closed under local limits and there is a uniform \(\varepsilon_*>0\) such that two allowed local reduced density matrices with different bond classes have trace-norm distance at least \(\varepsilon_*\).
\label{lemm:gvb_local_charge}
\end{lemma}
\textit{Proof of Lemma~\ref{lemm:gvb_local_charge}.}
Write \(\Pi_B=\iota_B\iota_B^\dagger\) and since
the bonds maximally entangled,
\eq{
\rho_B=\frac{\Pi_B}{\operatorname{rank}\Pi_B}.
}
In this factorization, \(\rho_{BC}\) is the pure projector onto \(|\Omega_{BC}\rangle\), tensored with normalized identities on the remaining factors. 
Consequently its operator coefficients on \(B\), $
A_{\mu\nu}
=
\operatorname{Tr}_{C}
[
(\bm{1}_B\otimes|\nu\rangle\langle\mu|)\rho_{BC}]$ span the algebra
\eq{
\begin{aligned}
\operatorname{span}
&\left\{
\operatorname{Tr}_{V_C}
\bigl[(\bm{1}\otimes X)\rho_{BC}\bigr]:
X\in\operatorname{End}(V_C)
\right\}\\
&=
\iota_B
\left(
\operatorname{End}(W_{BC})
\otimes\bm{1}_{\mathrm{rest}}
\right)
\iota_B^\dagger.
\end{aligned}
}
On this selected subspace, \(\Pi_B\) is the identity, so the algebra is intrinsically determined by the physical reduced state, independently of the choice of our basis.

The physical symmetry acting on block $B$ preserves this algebra and its induced symmetry action is defined up to a phase.
Therefore, its action is implemented projectively with class \([j_{BC}]\). Therefore two descriptions of the same local density matrix, from differently chosen tensor product bases, cannot assign different classes to this bond.

To show the limit convergence, fix the local charge $a$ and define
\eq{
\mathcal S_a} to be the set of $\rho_{BC}$ that arises from an allowed generalized valence bond state description with \(j_{BC}=a\).
The preceding argument establishes
\(
\mathcal S_a\cap\mathcal S_b=\varnothing\) if $a\ne b$. Now we want to show \(\mathcal S_a\) includes all of its limiting points.
However, there are only finitely many representations at each site, with bounded dimension, and after fixing all of these discrete choices, the equivariant isometries $\iota$ form a closed subset of the compact space of isometries.
The sets of local density matrices associated
with different $j_{BC}$ are therefore disjoint compact sets. Therefore, all the \(\mathcal{S}_a\)
are compact and
\eq{
\varepsilon_*=
\min_{\substack{\text{matching local types}\\a\ne b}}
\operatorname{dist}(\mathcal S_a,\mathcal S_b)>0.
}
The convergence to $j_{BC}$, from finite local complexity,
is uniform over $a$.
Finally, one can also find the limiting embeddings remain isometric and equivariant and so are valid generalized valence bond states. \qed

Next, we generalize the stability argument in Section~\ref{sec:gvb_stability}. For $[q]\ne 0$, we construct states $
\omega_+\ne\omega_-,
$.
For the state $\omega_-$, let \(\Pi_B^-\) project onto its embedded block subspace, and let \(\widehat S_{BC}^-\) be the bond singlet projector embedded into \(V_B\otimes V_C\). Set
\eq{
K_-=
M\sum_B(\bm{1}-\Pi_B^-)
+
J\sum_{\{B,C\}}
\left(\Pi_B^-\Pi_C^--\widehat S_{BC}^-\right),
}
for $M>2JN_{\mathrm{nb}}$.
\(J>0\) and \(N_{\mathrm{nb}}\ge1\) bounds the number of bonds incident on a block. 
These terms are symmetric, positive, and of bounded physical range. 
The following Lemma~\ref{lemm:gvb_selection} shows that \(H_{\mathcal T'}+tK_-\) has the unique ground state \(\omega_-\) for every \(t>0\). 
The copying argument in Section~\ref{sec:gvb_stability} then follows through unchanged, leading to a bounded-support Hermitian observable \(O\) satisfying \(\omega_+(O)\ne\omega_-(O)\) and a local, weak perturbation destabilizing the ground state.
\begin{lemma}[Weak selection of a generalized valence-bond state]
\label{lemm:gvb_selection}
Let $\omega$ be a symmetric generalized valence-bond ground state
of a finite-range Hamiltonian $H$ with a uniform local interaction
bound. Using the construction of
Appendix~\ref{app:other_groups_sufficiency_higherd}, define
\begin{equation}
 K=M\sum_B(\bm{1}-\Pi_B)
   +J\sum_{\{B,C\}}
       \bigl(\Pi_B\Pi_C-\widehat S_{BC}\bigr),
 \qquad M,J>0.
 \label{eq:gvb_selection_parent}
\end{equation}
Here $\Pi_B=\iota_B\iota_B^\dagger$, and $\widehat S_{BC}$
is the projector onto the chosen bond singlet, tensored with
the identity on the other bond factors and embedded into the
physical blocks.
Then $K$ is symmetric and finite-range, and $H+tK$ has the
unique infinite-volume ground state $\omega$ for every $t>0$.
\end{lemma}
\textit{Proof of Lemma~\ref{lemm:gvb_selection}.} 
Each summand of $K$
is positive, symmetric, and annihilates $\omega$. The geometric
and dimension bounds make its physical range and local
interaction norm uniformly bounded.

For each bond representation choose an orthonormal basis and denote
one of its vectors by $|0_{BC}\rangle$. Choose a unitary on
$W_{BC}\otimes W_{CB}$ satisfying
\begin{equation}
 u_{BC}(|0_{BC}\rangle\otimes|0_{CB}\rangle)
   =|\Omega_{BC}\rangle.
\end{equation}
Within the chosen physical subspaces,
$u_{BC}$ acts only on the two indicated factors, and these physical unitaries preserve every
$\Pi_B$. 
They commute on different bonds, and since the number
of neighboring blocks is bounded, they can be applied in a uniformly
bounded number of layers of disjoint two-block unitaries.
Writing their product as $\mathcal U$, we obtain
\begin{equation}
 \mathcal U^\dagger|\Psi\rangle
   =\bigotimes_B|0_B\rangle,
 \qquad
 |0_B\rangle=
 \iota_B\!\left(\bigotimes_{C\sim B}|0_{BC}\rangle\right).
 \label{eq:gvb_selection_disentangler}
\end{equation}
For the infinite system, this circuit specifies an invertible local
change of observables and states. 

Set
\begin{equation}
 \begin{aligned}
 R_B&=\bm{1}-\Pi_B,\\
 P_B&=\bm{1}-|0_B\rangle\langle0_B|,\\
 Q'_{BC}&=\mathcal U^\dagger
              (\Pi_B\Pi_C-\widehat{S}_{BC})\mathcal U.
 \end{aligned}
\end{equation}
$R_B$ projects outside the chosen representation subspace,
whereas $P_B$ projects onto all block states orthogonal to
$|0_B\rangle$, as in Lemma~\ref{lemm:h_weak_perturb}.
The transformed interaction is
\begin{equation}
 K'=\mathcal U^\dagger K\mathcal U
   =M\sum_BR_B+J\sum_{\{B,C\}}Q'_{BC}.
\end{equation}
Inside the chosen subspaces, $Q'_{BC}$ projects onto states
orthogonal to $|0_{BC}\rangle\otimes|0_{CB}\rangle$ on the two
bond factors. It vanishes when either block lies outside its
chosen subspace. 
We note that these operators and the $P_B$ are diagonal in
a common product basis, obtained by completing the chosen basis
of each embedded $W_B$ to a basis of $V_B$. 
Defining
\begin{equation}
 T_B=R_B+\sum_{C\sim B}(R_C+Q'_{BC}),
\end{equation}
we see that
\begin{equation}
 P_B\leq T_B
 \label{eq:gvb_selection_local_count}
\end{equation}
by considering a vector in the common product basis for
which $P_B=1$. 
Either $R_B=1$, or the block lies in its chosen
subspace and at least one factor $W_{BC}$ is orthogonal to
$|0_{BC}\rangle$. In the latter case, either $R_C=1$, or both
blocks lie in their chosen subspaces and $Q'_{BC}=1$. Thus
$T_B\geq1$ on every such basis vector. On vectors with $P_B=0$
the inequality follows from $T_B\geq0$.
Then, it follows that
\begin{equation}
 \sum_BP_B\leq
 (N_{\mathrm{nb}}+1)\sum_BR_B
 +2\sum_{\{B,C\}}Q'_{BC}.
\end{equation}
Choose
\begin{equation}
 c=\min\!\left\{\frac{M}{N_{\mathrm{nb}}+1},\frac J2\right\}>0.
 \label{eq:gvb_selection_c}
\end{equation}
Then $K'=c\sum_BP_B+L$, where $L$ can be written as a sum of
nonnegative finite-range terms. If $d_B$ is the
number of neighbors of $B$,
\begin{align}
 L={}&c\sum_B(T_B-P_B)
   +\sum_B[M-c(1+d_B)]R_B \nonumber\\
   &+(J-2c)\sum_{\{B,C\}}Q'_{BC}.
 \label{eq:gvb_selection_positive_remainder}
\end{align}
Each term on the right has only nonnegative eigenvalues and
annihilates $\bigotimes_B|0_B\rangle$, the product state
is a ground state of $L$.

It is also a ground state of
$H'=\mathcal U^\dagger H\mathcal U$, and hence of $H'+tL$.
Consequently,
\begin{equation}
 \mathcal U^\dagger(H+tK)\mathcal U
   =(H'+tL)+tc\sum_BP_B.
\end{equation}
For each fixed $t$, $H'+tL$ is finite-range with a uniform local
interaction bound. Lemma~\ref{lemm:h_weak_perturb} shows that the product state is
the unique infinite-volume ground state of $\mathcal U^\dagger(H+tK)\mathcal U$, from which the inverse change of basis proves uniqueness of $\omega$ for $H+tK$. \qed

\bibliography{refs}
\end{document}